\documentclass[11pt]{article}
\usepackage[T1]{fontenc}
\usepackage[utf8]{inputenc}
\usepackage{lmodern}
\usepackage[margin=1in]{geometry}
\usepackage{amsmath,amssymb,amsthm,mathtools}
\usepackage{booktabs,tabularx,array,longtable}

\usepackage{graphicx}
\usepackage{float}
\usepackage{rotating}
\usepackage{afterpage}

\usepackage{enumitem}
\usepackage{framed}
\usepackage{xcolor}
\usepackage[authoryear,round]{natbib}
\usepackage{microtype}
\usepackage[hyphens]{url}%
\usepackage[hidelinks]{hyperref}

\setlist{itemsep=2pt,topsep=4pt}
\theoremstyle{plain}
\newtheorem{theorem}{Theorem}[section]
\newtheorem{lemma}[theorem]{Lemma}
\newtheorem{proposition}[theorem]{Proposition}

\theoremstyle{definition}
\newtheorem{definition}[theorem]{Definition}

\newtheorem{counterexample}[theorem]{Counterexample}

\theoremstyle{remark}

\newcommand{\signalclaim}{the signal we read is the transaction: a repeat deal with an independent counterparty, in its context}
\newfloat{algorithm}{tbp}{loa}
\floatname{algorithm}{Algorithm}
\newcommand{\papertitle}{Liquid Reputation for a World of Agents}
\newcommand{\papersubtitle}{Newcomer Exploration, Revocation, and the Cost of Re-entry}
\newcommand{\paperdate}{22 December 2026}
\newcommand{\affilREP}{REP Labs}
\newcommand{\affilValko}{Inria, Paris}
\newcommand{\affilSumanov}{Independent researcher}

\hypersetup{
  pdftitle={\papertitle: \papersubtitle},
  pdfauthor={Max Choly, Denis Dubynin, Michal Valko, Carina Sadova, Vasily Sumanov},
  pdfsubject={cs.MA; cs.GT; cs.SI; cs.LG},
  pdfkeywords={benchmark, reputation, delegation, personalized PageRank, sybil attacks, multi-agent systems, spectral bandits}
}

\title{\papertitle:\\[2pt] \papersubtitle}
\author{Max Choly$^{1}$\thanks{Corresponding author: \href{mailto:choly@replabs.si}{\texttt{choly@replabs.si}}.} \and Denis Dubynin$^{1}$ \and Michal Valko$^{2}$ \and Carina Sadova$^{1}$ \and Vasily Sumanov$^{3}$\\[4pt]
  \normalsize $^{1}$\affilREP\qquad $^{2}$\affilValko\qquad $^{3}$\affilSumanov}
\date{\paperdate}

\begin{document}
\maketitle
\begin{abstract}
Agents now hire and pay other agents, yet a new identity costs at most a few cents, so the exposure a platform
gives newcomers can be obtained repeatedly. We study how reputation can coordinate such markets, with a proof,
simulations seeded by the graph of REP Web, a 35,991-account attestation platform, evidence from 3.4 million
registered accounts of a REP mini-app and 1.23 million public ERC-8004 agent identities, a synthetic market of
LLM agents and a benchmark. First, two rules that each work alone, exploring newcomers and
revoking a cheater with its backers, combine to reward cheaters who return under new names: in simulation with
a nominal 200-provider exploration sample, a returning ring averages at most 4.4\% of selections under either
rule and 20.8\% under both. Second, a sufficient condition: if a platform bounds the selections a new identity
can receive, identities that never succeed earn no positive expected net profit of their own once each costs
at least that exposure's worth to a fraud. Below that price the outcome depends on detection and revocation
delay. A probation stage supplies the bound, with its counting statements checked in Lean, and cuts the
interaction on held-out seeds from 13.7 and 23.0 points to 0.1. It does not cover an identity that earns a
record and then defects. Third, in a pre-specified simulation of thirteen policies, honest continuation with
viable entry was supported in 2 (known end) and 7 (unannounced end) of 120 primary cells under one exploration
ranker, all at the highest fee tested, and none under the other.
Fourth, repeat-deal ranking raises LLM agents' success rate by 24 percentage points over a random list
in rounds 6 to 30. Over all 30 rounds, cost per solved task falls to a third. Our benchmark asks any
reputation rule three questions. We pose an open problem: newcomer exposure as a graph bandit with
only cohort aggregates as feedback.
\end{abstract}

\section{Introduction}\label{sec:intro}

An agent system is single-player when one principal runs it: a swarm of agents that one person or one company
orchestrates shares its owner's objective, so its problems are planning and orchestration, and trust among its agents
is not one of them. Such systems already deliver results: teams of role-assigned coding agents carry a software task
through design, coding and testing \citep{hong2024metagpt,qian2024chatdev}, and an orchestrator with parallel subagents
outperformed a single agent on its developer's internal research evaluation \citep{anthropic2025multiagent}, though the gains are not automatic \citep{cemri2025why,qian2025macnet,kim2025scaling}. It is multiplayer when agents act for independent principals whose interests can diverge. Across
that boundary, planning, delegation and payment pay only if the other side has something to lose by defecting, and the
standard results say what that is: cooperation between self-interested parties rests on the value of future dealings
under one name \citep{kleinleffler1981,shapiro1983,kreps1982}, and it fails when a name can be dropped at no cost
\citep{friedman2001}. A persistent identity is therefore the layer that multiplayer coordination starts from, and this
paper is about its economics: what a fresh start is worth and which price is sufficient to make it unprofitable (\S\ref{sec:m-theory-fresh}), how two
sensible rules combine to subsidize it (\S\ref{sec:m-joint}), and, in markets of language-model agents with few seeds, operators of four model families that all failed more of their
deals at an end they knew, one of which also re-entered under fresh names throughout; where the end was not announced,
one operator made no deliberate failure and another kept failing deals (\S\ref{sec:m-llm}). The results concern when persistence can be
relied on and what undermines it; planning, and whether persistence suffices for cooperation, are outside their scope.

For example, a small travel business runs an agent that books trips for its customers. To check a visa rule for a
client, the agent can work the rule out itself or call a specialist agent that has answered the same
question for thousands of travellers, and it calls the specialist if it can tell, cheaply and reliably,
which specialist to trust. The specialist has a reason to keep serving well under one name if the bookings
that discovery routes to that name are its business. Human discovery scaled through coordination, and markets
did much of it with prices, which compress dispersed knowledge into a signal anyone can read
\citep{hayek1945}; agents that hire, pay and delegate to one another need the same for counterparties, a
signal cheap to read and costly to fake. Markets of agents are being designed and measured
\citep{tomasev2025virtual,shahidi2025,bansal2025}. Our argument is a chain of six steps about agents, each marked
with the evidence behind it (Table~\ref{tab:argument}).

\begin{table}[tp]
\centering\small
\caption{The argument and its evidence. Proved: a proposition of this paper. Simulated: our runs, seeded
by real data unless stated. Observed (proxy): predeclared tests on public human-commerce data.}
\label{tab:argument}
\setlength{\tabcolsep}{3pt}
\begin{tabularx}{\textwidth}{@{}lXp{0.2\textwidth}p{0.25\textwidth}@{}}
\toprule
 & step & evidence & where \\
\midrule
P1 & Repeat deals signal retained demand, and \signalclaim. Where a discovery list ranks by them, requesters
are routed to better providers; reaching new buyers is the job of exploration (P5). & prior work; observed (proxy);
tested here, agents (synthetic) & \citet{kleinleffler1981,resnick2006,cabral2010}; Tmall, \S\ref{sec:m-b1}; H1, H3,
\S\ref{sec:m-llm}; \S\ref{sec:m-b3} \\
P2 & Discovery can be relied on only where reputation is costly to fake: each independent signal adds a layer to
the cost of the identity behind an agent. & simulated; proved (cut bound); assumed (cost model); observed (supply) & R1 (Appendix Table~\ref{tab:findings});
cut bound (Lemma~\ref{lem:cut}); acquisition-cost scenario, \S\ref{sec:m-b1}; Proposition~\ref{prop:idcost}, a restricted
acquisition model \\
P3 & Shared context can sharpen discovery: the agents of the parties to a deal leave a signal of what each
wanted. & tested here, agents (value of shared context); attestability open & \S\ref{sec:m-econ};
\citet{guy2009,ma2008,bansal2025} \\
P4 & A persistent identity keeps the demand discovery routes to it; discarding the name discards it. In
human commerce repeat-history sellers gain more under load and the predictive elasticity of sales to past sales is below
one (associations); compounding is simulated only. & assumption (net continuation value); identity choices tested here, agents; observed (proxy) & H6,
\S\ref{sec:m-llm}; \S\ref{sec:m-b1}; Proposition~\ref{prop:m-freshstart}, claim (iv): the gross demand proxy fails at short records under Thompson sampling \\
P5 & Exploration keeps the market open and exposes it to repeated fresh identities; where the platform bounds an arrival's exposure, a price at least that exposure's worth is sufficient against re-entry by identities that never succeed; probation supplies the bound. & simulated only; proved (sufficient condition, no converse) & \S\ref{sec:m-joint}; Proposition~\ref{prop:m-freshstart}, claims
(i) and (v) \\
P6 & Reuse of a specialist beats recomputation when discovery is reliable, under stated costs. & accounting under stated costs; tested here, agents & Proposition~\ref{prop:reuse}; H2, \S\ref{sec:m-llm} \\
\bottomrule
\end{tabularx}
\end{table}

An objection: \citet{hu2026dissociative} argue that reputation does not apply to language-model agents,
which lack persistent, costly, non-fungible identity, and in the ERC-8004 agent registry 59 to 91\% of
reviewers are sybils \citep{xiong2026}. We agree with the diagnosis; our position is that persistence need
not be a property of the agent, since, between two honest continuations, a price on a fresh identity makes keeping the
name at least as good whenever the expected net continuation value of the record is at least that of a fresh one,
$V(h) \ge V(0)$ (\S\ref{sec:m-theory-fresh}, claim (iv)). Demand alone does not give this ordering, and at short
records the gross demand in our simulation runs against it.

Each decision to hire, pay or delegate to another agent needs context about the counterparty, and
the context that matters often belongs to the person or business an agent acts for and to the chain
of agents through which a task was delegated. We ask what context an agent can rely on
about a counterparty, and study context that is \emph{portable} and \emph{attested}: facts about a principal's history that an
identifiable party stands behind, that travel with the principal across platforms, and that each
evaluator weighs by its own rules. Such context should also be \emph{priceable}: a counterparty
should be able to put a price on relying on it. A score by itself holds
none of the quantities a price is built from. We take the price of trusting a standing to be its
\emph{cost of attack}: what it costs to fake that standing, set against what faking it pays. 

The question has become practical: agents have begun to choose sellers and pay. One forecast puts the retail
revenue that agents could orchestrate by 2030 at \$3 to \$5 trillion worldwide, counting goods only
\citep{mckinsey2025agentic}. Over the Black Friday weekend of 2026 one commerce platform reported orders from AI
channels at 6.6 times their 2025 level, in unaudited figures with no base given \citep{shopify2026bfcm}. Trust lags
use: in a survey of 2{,}065 US consumers in May 2026, 72\% had used an AI assistant, and of those asked about payments, about half the sample, 23\% trusted generative AI
to handle payment transactions on their behalf \citep{visa2026trust}. In tests of four
consumer shopping agents a more trusted seller was recommended over a cheaper one in 72\% of 275
comparisons \citep{moore2026b2a}. On Stripe's Link agent wallet, which pays for personal agents, daily spend in
mid-November 2026 was nearly 80 times its level at the start of September, and over 40\% of one week's volume went to
airfare, travel and lodging; no dollar volumes were published \citep{tedeschi2026agentic}.
Cheap signals have been inflated: of the \$135.7M settled through the x402 agent-payment protocol by April
2026, \$15.0M remained once identified wash and test activity was removed \citep{visa2026agentic}. In a later
window, October to December 2026, we find little simple wash on the same protocol (\S\ref{sec:conclusion}); none
of our results depends on these figures.

Several of our observed samples are read from public ledgers, chosen because they are open and can be reread
(\S\ref{sec:m-benchmark}). Nothing in the model or in the mechanisms uses settlement on a ledger, and the commerce tests of
\S\ref{sec:m-b1} use marketplace data.

Two limits of the evidence should be clear from the start. The real data are accounts of a
deployed platform and the invite hops between them; they contain no agents and no delegation, so
the invite forest is a proxy. The platform stored its facts as unsigned rows. We study agents
in simulations and synthetic markets. In a separate pilot (\S\ref{sec:m-proof-use}), two
review summaries look identical to a buyer but only one computation passes verification.
We ask how access to this evidence changes agents' decisions to publish or abstain.

\paragraph{What is known and what is new.} That cheap pseudonyms force newcomers to pay their dues, and that
an entry fee restores cooperation, is due to \citet{friedman2001} and \citet{seradji2017}; re-entry under a fresh name, whitewashing, is a
standard attack on reputation systems \citep{feldman2006}; and \citet{gatta2026} study when an agent cashes out
its reputation, with the cost of a reset given from outside and a newcomer worth nothing. We take these as given.
Our contributions are narrower. (i) \emph{Where the subsidy comes from.} The selections a platform gives arrivals
so that better newcomers are found, combined with revocation that reaches a cheater's backers, reward an identity
that returns under a new name: in one simulated system a returning ring holds a small share of selections under either rule and a large one under both (Table~\ref{tab:m-joint2}); a probation stage for arrivals reduces the
interaction to $0.1$ points in the same system. (ii) \emph{A sufficient price for it.} We prove that where a selection rule bounds the exposure of a new identity, new identities that never succeed yield no positive expected net profit of their own once each
costs at least that exposure's worth to a fraud, and that staging an arrival's volume supplies the bound; the condition is sufficient, and below it the delay of revocation can change the sign of profit (\S\ref{sec:m-theory-fresh}). (iii) \emph{Where that price can come
from.} Attested facts about the principal behind an agent: on 35,991 accounts we count the facts that exist and price them
under a stated acquisition scenario (\S\ref{sec:m-b1}). This measures supply; it is not a test that such facts
deter. (iv) \emph{A benchmark} (\S\ref{sec:m-benchmark}) for a mechanism, liquid reputation (\S\ref{sec:m-model}): three questions, does standing predict a later outcome (B1), what does acquiring and exploiting standing pay (B2), and how fast is a better newcomer found (B3), with protocols and baselines, an invite
forest with an inventory of what it does and does not carry, a synthetic graph, and a harness with a plug-in
interface through which any mechanism faces the same attacker; the results on the three questions include the
negative ones, stated as such (\S\ref{sec:m-results}, Appendix Table~\ref{tab:findings}, Appendix~\ref{sec:m-tab-b1}), among them larger markets of language-model agents in which the conflict is not established, operators of four model families all failed more deals at an announced end, and one also re-entered under fresh names from the start (one market for each of three families).\footnote{The appendix gives the protocol,
the interface, the data statement, the main result tables and the proofs; further tables, protocols and side checks are in the technical
report \citep{supp}, numbered S1, S2, and so on.}

\section{Liquid reputation}\label{sec:m-model}

Liquid reputation is the strength of the signal behind an identity: how much attested context, and how many
relations to other principals, stand behind it. Evaluators use it in deals and in discovery. What this paper can
test is the cost it puts on an attacker who wants the same standing, which B2 measures (\S\ref{sec:m-b2}). On the
synthetic graph reliability is drawn independently of every signal by design, so B1 cannot show a predictive part
there; that is a property of the test and not of the mechanism, and we claim no predictive effect that the tests
do not show. The definitions below are the ones the cost of attack and the bounds refer to; a reader who wants the
findings first can go to \S\ref{sec:m-results}.

\paragraph{Operator.} There are $n$ agents and a set of claims; each claim relates the agents
that participate in it. An evaluator fixes a \emph{view}, which gives every claim an effective
weight (zero for claims it does not admit), and a \emph{perspective} $q$, the distribution
through which exogenous mass enters. A step of the walk from an agent selects an incident claim in
proportion to its weight, then a participant of that claim uniformly at random. For a damping
$\alpha \in (0,1)$ the \emph{standing} of an agent is its entry in the fixed point
$\rho = (1-\alpha)\,q + \alpha P^{\top} \rho$ (written $r^*_{\nu,q}$ in Appendix~\ref{sec:model} and
$r_k$ for the harness walk; the break-even ratio of \S\ref{sec:m-b2} is $r^\star_{\mathrm{BE}}$), a
personalized PageRank vector \citep{page1999,haveliwala2002,jeh2003} of a random walk on a
hypergraph \citep{zhou2006} (Definition~\ref{def:uiw}; the fixed point exists, is unique and is a
probability vector, Proposition~\ref{prop:fixedpoint}). An agent with no active claim keeps exactly
its seed mass; this is where a newcomer starts.

\paragraph{The walk in the experiments.} The simulations use a simpler walk: $P$ is the
row-normalized weighted adjacency of the agent graph, with directed endorsement and interaction
edges, and agents without outgoing edges drop the mass that reaches them
(Appendix~\ref{sec:harness}). It is not the two-participant case of the hypergraph walk, which
returns to its start half of the time; contraction, uniqueness and the cut bound hold for both,
the probability-vector property only for the hypergraph walk (Appendix~\ref{sec:operator}).

\paragraph{Fanout-normalized delegation.} Each attested fact gives its holder \emph{seed mass}. Delegation forms a forest: each delegate has
one delegator, the delegation graph has no cycle, and only the delegator creates the edge. One delegator per node does not by itself exclude a cycle, so a reassignment that would close one is not admitted; if a platform lets a delegate be reassigned, we
take its delegator at the time standing is computed. The invitation graph of the export is a forest as recorded. Each delegator $u$ splits a share $w < 1$
of its transported mass equally among its $F_u$ delegates and keeps its own,
$\tilde{s}(v) = s(v) + w\,\tilde{s}(u)/F_u$. The
\emph{liquid reputation} of an agent is its standing from the perspective $q_{\tilde s} = \tilde
s/\lVert \tilde s \rVert_1$, recomputed by each evaluator from the facts with its own
admissibility and weights (Definition~\ref{def:liquid}). Fanout normalization bounds how much a
purchased fact can add to its descendants: one fact of mass $1$ confers at most $\sum_{g=1}^{h} w^g
\le w/(1-w)$ units of seed mass on the other agents of a delegation tree of depth $h$, whatever the
fanout; under geometric inheritance, where mass is not split among siblings, the complete $F$-ary
tree of depth $h$ receives $\sum_{g=1}^{h}(Fw)^g$ (Lemma~\ref{rule:conserved}, bounded delegation
amplification). At $F = 10$, $h = 3$ and $w = 0.5$ that is $0.875$ units of seed mass against $155$.
A budget-conserving variant, in which the delegator gives up the share it passes, was not run.

\paragraph{The perspective is a purchasable seed.} Every evaluator that admits the same facts with
the same masses uses the same perspective, so it is a global seed, and one that can be bought:
whoever pays for a fact acquires its seed mass. It plays the role of the symmetric seed in the
impossibility result of \citet{cheng2005}, that symmetric reputation functions cannot be
sybilproof: sybil resistance of the seed reduces to the price of a fact, and with free attack
edges to that of the edges as well. The amplification bound and the cut bound of
Lemma~\ref{lem:cut} limit what a purchase yields; B2 measures the price.

\paragraph{Where attested facts come from.} In the proposed architecture a user proves a fact about a TLS session in zero knowledge
(zkTLS). The person logs into a website they already use, such as a booking or ride-hailing account, and a
notary takes part in the TLS session without seeing its content, so it can attest that the data came from
that site \citep{zhang2020deco,tlsnotary}. The person then proves a statement about that data, for example
``lifetime spend above \$1{,}000'', and reveals only the verdict. A per-context nullifier lets a given attested credential
seed one identity per context, so the same credential cannot be reused to mint a second name there. It does not by itself establish one person per context, prevent the sale of a credential or detect a transfer of control. The export we use was not checked this way: its facts are
rows the platform computed and stored without a proof or a signature. Fixing in public the time at which a fact commitment existed \citep{haber1991,todd2016} is possible future architecture; what such a timestamp preserves after a break of classical signatures depends on the exact committed object and its binding, which this paper does not specify. Standing is
computed per context because, when fit is a matter of taste, one global ranking can be worse than no
ranking (\S\ref{sec:m-econ}). The model assumes that an identity is not transferable and that a transfer resets its standing,
since tradeable names are bought by bad types \citep{tadelis1999}; no mechanism that enforces this is specified or tested here.

\paragraph{Related work.} Graph-based sybil defences bound the acceptance of a sybil region by its
attack edges \citep{douceur2002,yu2006,yu2008,cao2012}, and the bound on the mass a community can hold
\citep{bianchini2005} and sybilproof transitive trust \citep{resnick2007,resnick2009} are closest to B2; our
baselines are TrustRank \citep{gyongyi2004}, EigenTrust \citep{kamvar2003}, the Beta reputation
\citep{josang2002}, review scores and ranking by stake. ``Costly'' in R1 means an entry price that honest and
dishonest holders pay alike, not a signal whose cost differs by type \citep{spence1973}, and damped delegation
is the viscous democracy of \citet{boldi2011} and the sybil-proof referral rewards of
\citet{emek2011,babaioff2012}. Against whitewashing with free identities, \citet{feldman2004} treat a stranger by the recent ratio of
what strangers provided to what they consumed. \citet{shin2022} show that a learner
which grants exploration to every registered arm invites an agent to replicate its arms, and budget exploration per
agent, taking the set of agents as given. Here the identity itself is recycled after a revocation, and the rent comes
from the platform's own exploration of arrivals (\S\ref{sec:m-theory-fresh}); probation leaves the arrival's prior
and its place in the explored pool and stages its volume (\S\ref{sec:m-joint}). The full review is in
Appendix~{S8}.

\section{The benchmark}\label{sec:m-benchmark}

The benchmark has three questions (Algorithm~\ref{alg:m-evaluator}; protocol card in Appendix Table~\ref{tab:m-protocol}) and three resources. Following the evaluation practice of \citet{li2010,li2011}, the protocols are simple and the
baselines are strong and standard, so that a negative result is informative.

\paragraph{Data access.} Three of the observed samples are read from public ledgers: the wallet histories behind
part of the attestations, an agent registry and an agent-payment protocol. The reason is access. The purchases that
motivate the paper are made by personal agents on card rails and checkout protocols, and for those we know of no
public transaction-level data; what has been published is aggregate, like the index cited in \S\ref{sec:intro}.
Registrations and payments on a public ledger are recorded one by one, with times, counterparties and amounts, the
records are large and open, and any reader can read them again, so a test can be declared in advance and rerun. We
use the ledgers as open data; the commerce tests of \S\ref{sec:m-b1} use marketplace datasets.

\paragraph{The real invite forest.} REP Web is a deployed platform that issues attestations about
its users' accounts and wallets. The export of 2026-10-30 contains 35{,}991 users and all 30{,}808
invite edges, each labelled with its ISO week, with bucketed payment and attestation levels and
attestation weeks for 8{,}791 users. Every user has at most one inviter, so the graph is a forest
with 5{,}183 components. An invite hop is created by the inviter and carries no fact of its own,
which gives it the structure of a delegation hop; we use it as a proxy, and no logs of delegation
between agents were measured. The forest has no claim edges, no label of quality and no dates of the
behaviour that attestations record. The attestations are computed by the platform from public ledgers,
exchange APIs and platform APIs (Appendix~\ref{sec:forest}).

\paragraph{Data handling.} The data were pseudonymized before analysis, under the platform's terms and
privacy policy, and the study only observes. Published figures are aggregates over at least five users.

\paragraph{The synthetic graph.} The synthetic graph has 10{,}000 accounts drawn from seven latent
archetypes, spend in four contexts, levels $0$ to $4$ on seven further platforms, a taste vector,
a recency-biased invite forest (9{,}992 edges) and 9{,}000 endorsement edges. The ground truth is
planted: match quality is the cosine of archetype profiles, rescaled to $[0.15, 1]$, and
individual reliability is drawn from $\mathrm{Beta}(5,2)$ independently of every signal. A seeded generator
draws every profile except one, which is set by hand to the attested profile of one of the authors, with that author's consent and as levels only
(Appendix~\ref{sec:synthetic}).

\paragraph{The harness.} Standing runs with $\alpha = 0.85$ on the agent graph, per intent, seeded
by transported mass. Each round, honest requesters (3{,}000 per round in the forest world, 1{,}000
in the synthetic world) draw an intent; a requester takes the top 20 by standing, the
\emph{shortlist}, and chooses among them in proportion to standing, or with probability
$\varepsilon$ chooses a fresh provider. A fraudulent interaction is detected with probability $p$,
and the coalition is revoked $\tau$ rounds after the round of detection. Attackers buy seed mass
at stated prices. The cheapest seed-bearing fact, a lower-bucket payment attestation, costs $c$,
and every reported run sets $c = 10$ price units, so an extraction of $x = 1$, $10$ and $100$ price
units per fraud is $0.1c$, $c$ and $10c$; an upper-bucket payment attestation costs $10c$ and gives
twice the seed mass. A hand-written attacker searches the bundles of these facts for a given ring
shape and goal, so its least spend is exact within that family and an upper bound on the true
minimum. If a fact costs the payment it attests, the bucket floors put the price of
the cheapest fact below 100 USD and a price unit below 10 USD; prices are stated choices of the
harness, not measured costs of fraud. All prices scale together, so a result in price units can be read as a multiple
of what one fraud takes: where a fraud takes $x = 10$ price units, an identity price of 20 is two frauds' worth
and one of 137 to 244 is about 14 to 24 frauds' worth. If a fraud took \$50, a price unit would be \$5 and an identity price of 20 would be \$100; the \$50 is an
illustration and not a measured ticket.
Every configuration runs 20 seeds unless stated. Seeds 0 to 19 are development seeds; the headline cells were rerun on held-out seeds 100 to
119, declared before the run: 12 of 13 predicted cells hold (Table~\ref{tab:heldout}; the exception is in \S\ref{sec:m-b2}), and the conflict of \S\ref{sec:m-joint} keeps its sign at all three delays. Results on the platform's records are labelled \emph{real data}, runs of the
simulator on the forest \emph{simulation seeded by real data}, and runs on the synthetic graph
\emph{synthetic} (full description in Appendix~\ref{sec:harness}).

\begin{algorithm}[tbp]
\caption{The benchmark evaluator for one mechanism (Appendix~\ref{sec:algorithms} gives the mechanism, the
arrivals-included subsample, the black-box attacker and one joint round).}\label{alg:m-evaluator}
\small
\begin{enumerate}[leftmargin=*, itemsep=1pt, topsep=2pt]
  \item Input: a mechanism (a \texttt{score} method and an optional admission rule), a world (the forest, or
    the synthetic graph), seeds.
  \item B1: for each cut-off week $T$, compute the mechanism's score from facts dated by $T$; fit a base
    model (activity, engagement) and the base plus the score on stratified splits; report the paired AUC
    lift with its interval and minimum detectable lift. On the synthetic graph, score against true success
    under uniform exposure.
  \item B2: for each ring shape and goal, let the attacker (hand-written or black-box) buy standing; run the
    rounds with detection probability $p$ and revocation delay $\tau$; record the least spend, the frauds
    and the profit, and report the break-even value of a fraud $r^\star_{\mathrm{BE}}$ in units of $c$.
  \item B3: enter ten better newcomers into one intent; run 200 rounds of selection by the policy over the
    mechanism's scores, under capacity; record when the best newcomer reaches the top 20, whether one is
    selected, and matching quality against standing.
  \item Aggregate over seeds: means with 95\% percentile bootstrap intervals (Wilson for shares of seeds);
    rerun the headline cells on held-out seeds.
\end{enumerate}
\end{algorithm}

\paragraph{Plug-in interface and attackers.} A mechanism enters as one registered class with a
\texttt{score} method and an optional admission rule. It receives a read-only view of what a
deployed mechanism could observe, never the simulator or its ground truth. The attack-profit
results of \S\ref{sec:m-b2} come from attackers written by hand for each mechanism; the experimental implementation
also has a \emph{black-box} attacker that works against any mechanism through the interface
alone, searches for the cheapest plan to a target rank, and gives an upper bound on the least
cost. The interface is not a sandbox: a mechanism written to game the scorecard (Table~\ref{tab:m-scorecardpublic}) can keep
rings out more cheaply than it could in the world (Table~\ref{tab:limits}), so a row that reads ``never''
means that this attacker found no way in, not that none exists. The scorecard compares mechanisms written in good faith, on known seeds.

The repository includes the synthetic graph, the simulation harness with the plug-in package, the black-box attacker and the
scorecard scripts, three synthetic harness checks and selected results. Runs in the forest world also need the forest.

\paragraph{Limits of the benchmark.} On the synthetic graph B1 is scored against
true success under uniform exposure, the condition of randomized logging, and the evaluator recovers an
effect when one is planted: correlating reliability with a provider's own facts at $0.6$ raises the B1
AUC of seed mass alone by $0.058$ (Appendix~\ref{sec:validity}). In the default graph reliability is
independent of every signal, so the B1 column there cannot rank graph mechanisms, and the real data have
no randomized exposure, which is why B1 stays open on them. There is one draw of the
synthetic graph, and its generator is not released, so the synthetic intervals measure simulation
noise only. Re-entry and the attacker that builds standing first are hand-written and not on the
interface. An exploration wrapper scores B3 through the interface with exploration: for liquid reputation it
moves the better newcomer from 0 of 20 seeds to 20 of 20 (Appendix~\ref{sec:validity}).

\section{Results}\label{sec:m-results}

\subsection{B1: the signal a consumer graph already holds}\label{sec:m-b1}

For an agent, standing is worth keeping only if it rests on a signal that is costly to fake and tells a
counterparty something about the next deal; B1 asks what such a signal looks like and whether it predicts. This section measures
the supply of the signal; prediction is tested with agents in \S\ref{sec:m-llm} and audited on human records
in Appendix~\ref{sec:m-tab-b1}.

\emph{Real data.} The export holds 35{,}991 accounts and 473{,}153 attested facts in 234 families from 17
outside sources (Appendix~\ref{sec:signalsupply}). The median account holds facts in 5 families, 1 of them
costly; 34.8\% hold a fact of money spent and gone, and 45.6\% one of age that can only be lived. Counted
without one recoverable balance fact held by 42\% of accounts, whose meaning the operator has yet to
confirm, a quarter hold 7 or more costly facts, a tenth 16 or more, and 35.2\% hold a non-trivial seed.
Under an acquisition scenario that prices a linked X account at the low end of its quoted market range and counts the money a fact records as spent, the priced part of the median profile comes to \$0.55 and that of the top tenth to
\$132 (Table~\ref{tab:forgery}). This is a scenario and not a proved lower bound on forgery: quoted prices are not verified offers, recorded spending is sunk for a bought account, and age and coherence are not priced. A bare identity in
the ERC-8004 agent registry costs \$0.003 to \$0.055 \citep{xiong2026}; it buys registration and whatever exposure a platform gives newcomers, not a populated profile.
For an agent seeded by 10 principals drawn from the cohort the same scenario gives \$601 at the median. In that registry's public logs on Base (3 February to 4 December
2026; 1.23 million agent identities) a new identity also starts without the old one's scores: in 344 cases, from 97
owners of which one supplies 93, the operator of an agent rated below 50 registered a new identity linked to it by
owner or host within 30 days, and in the 99 pairs with feedback on both, from 49 owners, the new identity's first
scores are $23.0$ $[18.2, 28.0]$ points higher on a 100-point scale (interval over owners); this is a description,
and the data do not show that operators register in response to low ratings (technical report,
\S{S14.18}). In a second sample, from a Telegram mini-app of the same operator whose user base is separate from REP Web, with 3.4
million registered accounts, of which $3.0\%$ had made a Stars payment by October 2025, we repeated
the test on every account as of 2026-12-06. Accounts in groups of five or more on one wallet, which the
operator treats as farms, are $0.7\%$ of the accounts with a wallet; they are younger and use the app less,
and signals that are costly on the account, almost all of it account age, add $0.066$ $[0.061, 0.072]$ AUC to
activity in separating them from accounts that hold a wallet alone, and $0.123$ $[0.116, 0.131]$ at ten or
more (exploratory, one point in time, intervals not clustered by wallet, data not released;
Appendix~\ref{sec:tg}). The separation stays modest, $0.630$ at five or more. For two or more accounts on
one wallet, $11.8\%$ of the accounts with a wallet, the separation is weak: $0.589$, with a lift of
$+0.053$ $[+0.051, +0.054]$ over activity.

\emph{Observed, human proxy} (Table~\ref{tab:commerce}; predeclared on four public datasets, all tests logged). Once past volume is known, star ratings add no detected predictive improvement in the two datasets that have them (Olist is underpowered), and
returning buyers add a little in the two with enough repeat deals; the sign of that association at fixed
volume differs across datasets, so we claim information and no direction. On Tmall's Double 11 sales day the top tercile by
repeat rate multiplied its deals by 99.5 $[90.2, 109.4]$ against 48.8 $[35.8, 65.4]$ for newcomers, and the
order reverses on an ordinary day (shares of all deals: $38.6\%$ to $46.0\%$ and $2.0\%$ to $1.2\%$; a description, not an identified transfer of demand). The predictive elasticity of sales to past sales is below one everywhere and higher where supply is more elastic, a conditional association that does not show rank persistence, absence of compounding or a causal role for supply.

\subsection{B2: does attacking it pay?}\label{sec:m-b2}

A name is worth keeping only if a fake one costs more than it pays; B2 measures that price.

\paragraph{Cost of entry.} \emph{Simulation seeded by real data.} Under fanout-normalized delegation with 10
sybils and 10 attack edges the target reaches the top 1\% for $1.45c$, a rank that earns no selections;
ten rounds later the least spend to the shortlist is $266$ $[100, 454]$ price units. Spawned sub-agents
and free attack edges are in the technical report, Table~{S47}.

\paragraph{Admission (R1).} Restricting the seeds of TrustRank to facts of mass two or more, which cost
$10c$, raises the break-even ratio at a delay of two rounds from $0.33$ to $3.11$ in units of $c$ with the
hand-written attacker (Table~\ref{tab:m-rstar}; held-out $0.331$ to $3.25$) and from $0.29$ to $2.46$ with the
black-box attacker ($0.307$ to $2.42$ held-out); paired over seeds the ratio for the hand-written attacker is $9.3$ $[7.6, 11.5]$ ($9.83$
$[8.27, 12.1]$ on held-out seeds; $8.34$ for the black-box attacker), set by the price of the admitted fact
relative to the cheapest one, ten here, which the data do not bound. On the synthetic graph it falls, from
$0.33$ to $0.14$: entry costs more, but few honest providers still hold a seed, so the ranking concentrates
on those who do and the ring is selected far more often. A price that honest and dishonest holders pay
alike is a toll on newcomers. Other prices and the rule on standing itself are in
Appendix~\ref{sec:r1standing}.

\begin{table}[tbp]
\centering\small
\caption{Simulation seeded by real data, hand-written attackers; ring of $M = 10$, $g = 10$, $p =
0.1$, 20 seeds, mean and 95\% interval. $C/c$: acquisition spend in units of $c$. $r^\star_{\mathrm{BE}}$: break-even
value of one fraud in units of $c$; mean profit is at most zero for $r \le r^\star_{\mathrm{BE}}$. For the rows that buy
only entry, $r^\star_{\mathrm{BE}} = C/(c\,\mathbb{E}[N_{\mathrm{fraud}}])$; the review score buys wash reviews to hold
its rank instead ($C = 0$), and its $r^\star_{\mathrm{BE}}$ is the wash spend per fraud, which the table shows rising
with the delay. $\mathbb{E}[N_{\mathrm{fraud}}]$: expected fraudulent interactions before
revocation at $\tau = 2$. Delisted: share of honest providers scored zero or not admitted. Stake rows, the
fixed trusted set and an attacker that serves first: Tables~\ref{tab:rstar} and~\ref{tab:profitref}.}
\label{tab:m-rstar}
\setlength{\tabcolsep}{3pt}
\resizebox{\textwidth}{!}{%
\begin{tabular}{@{}lcccccc@{}}
\toprule
 & $C/c$ & $r^\star_{\mathrm{BE}}$, $\tau = 0$ & $r^\star_{\mathrm{BE}}$, $\tau = 2$ & $r^\star_{\mathrm{BE}}$, $\tau = 10$ & $\mathbb{E}[N_{\mathrm{fraud}}]$ & delisted \\
\midrule
standing, fanout-normalized & 47.9 [28.5, 66.6] & 2.03 [1.32, 2.72] & 0.84 [0.55, 1.10] & 0.30 [0.18, 0.44] & 57.3 [46.9, 67.8] & 1.7\% \\
TrustRank (repro), seeds: mass $\geq 1$ & 4.65 [3.00, 6.20] & 0.61 [0.52, 0.74] & 0.33 [0.28, 0.42] & 0.14 [0.12, 0.19] & 13.9 [8.72, 19.4] & 2.2\% \\
TrustRank (repro), seeds: mass $\geq 2$ & 53.0 [37.0, 69.0] & 5.76 [5.00, 6.60] & 3.11 [2.63, 3.84] & 1.25 [1.03, 1.68] & 17.0 [11.6, 22.7] & 2.2\% \\
review score, wash review at $0.1c$ & 0 & 0.17 [0.12, 0.28] & 1.70 [1.27, 1.94] & 2.10 [1.55, 2.44] & 413 [257, 614] & 0\% \\
raw PageRank (break-even 0 in every run) & 0 & 0 & 0 & 0 & 1{,}245 [901, 1{,}679] & 0\% \\
SybilRank filter, then standing & 0 & never & never & never & 0 & 31.3\% \\
\bottomrule
\end{tabular}}
\end{table}

\paragraph{Profit of the first attack.} \emph{Simulation seeded by real data, hand-written attacker},
which chooses the least-cost purchase to a goal rank and then defects. We say a mechanism deters a plan at
given settings when the plan's mean simulated profit there is at most zero. Under fanout-normalized
delegation a ring that acquires standing, defects and exits is unprofitable in all 42 cells of detection
probability and revocation delay at $0.1c$ per fraud, has positive mean profit in 32 of 42 at $c$ and in all
42 at $10c$. At $p = 0.1$ standing deters only while a fraud is worth less than $2.03c$, $0.84c$ and $0.30c$ at delays of 0, 2 and 10 rounds (Table~\ref{tab:m-rstar}); on held-out seeds
$1.51c$ and $0.623c$ (Table~\ref{tab:heldout}). The black-box attacker gives $0.64c$ $[0.49, 0.75]$ at a delay of
two rounds. Honest service earns nothing in the harness, so these thresholds answer an entrant's question,
whether to pay for standing and defect. Further variants are in Appendix~\ref{sec:q4profit},
\ref{sec:profitmenu} and~\ref{sec:losestanding}.

\paragraph{Re-entry (R2).} \emph{Simulation seeded by real data}, hub ring of ten, a fraud worth $c$, $p =
0.1$; profits in price units per round. If only the detected identity is revoked, re-entry pays at every
delay. Binding one identity to a person per context and marking the persons whose facts fund the caught
identity gives the repeated attack a negative mean profit at $\tau = 0$ with free persons, $-138$ $[-263,
-25]$ on the development seeds, but on held-out seeds the interval crosses zero ($-53.6$ $[-150, +21.3]$), so a
loss is not established; it leaves the sign of its mean open at $\tau = 2$ ($0.1$ $[-34, 31]$); a priced person settles it, $-168$ $[-219, -125]$ at
$10c$ per person, and at $\tau = 10$ the attack stops paying once a person costs more than $13.2c$. Binding to
persons adds something only through the price of a person. The mark has a privacy cost: it reveals which
persons funded the caught identity and bars funders who were not caught, with no appeal (technical report \S{S4.3}).

\subsection{B3: how fast are better newcomers discovered?}\label{sec:m-b3}

A market of agents stays open to a better specialist only if discovery finds it; B3 measures how fast it does.

\emph{Simulation.} In the forest world no ranker that counts history shortlists a newcomer without exploration, a floor the
design sets (Table~{S35}). Table~\ref{tab:m-explore} gives the exploration policies.
Thompson sampling over all providers shortlists one in 14 of 20 seeds at a cost in matching quality that
goes with the number of arms. A subsample of 200 that always includes the arrivals shortlists one in 20
of 20 seeds at a median of 12 rounds; against a uniform subsample of the same size it wins all 8
discordant seeds of 10 on the development seeds (exact McNemar $p = 0.008$) and all 13 of 20 on held-out
seeds 100 to 119 ($p = 0.000244$; Table~\ref{tab:heldout}). Two further baselines, uniform selection among
eligible providers and UCB, select a newcomer in every seed, shortlist one in none and lose $0.19$ and $0.09$ in
matching quality on held-out seeds; the subsample is the only exploring policy that both shortlists newcomers and
raises quality on both seed sets (Appendix Table~\ref{tab:ladder}). Being served and being shortlisted are different events: a reserved
slot whose newcomers leave the pool after five interactions serves all ten in every seed and shortlists none. Most of the quality gain is the subsampling,
and the discovery is the arrival label, which the platform records and which an identity that returns
under a new registration also receives (\S\ref{sec:m-joint}). Spectral learners on a truncated basis find
a newcomer only with an indicator per newcomer, again an arrival label (technical report, Table~{S14}), and regret against a capacity-capped oracle grows almost linearly for
every policy, mostly from mismatch among incumbents (technical report \S{S5.1}).

\begin{table}[tbp]
\centering\small
\caption{Simulation seeded by real data. Ten equally good newcomers, each $0.05$ better than the
best eligible incumbent, 200 rounds after entry. Shortlisted: seeds in which the best ranked of
them reaches standing rank 20 (not a selection), Wilson 95\% interval. Rounds: median round of
doing so, a seed that never does counting as later than 200, given when at least half do.
Selected: seeds with a newcomer selected at least once. Served: seeds in which a newcomer has at least one successful
deal after entry, and the mean number of the ten that do. Share: newcomers' mean share of the
intent's selections (bottom block). $\Delta$ quality: matching quality minus standing alone,
paired by seed. Top: Table~\ref{tab:freshwindow}; window $X$: interactions after which a newcomer
leaves the fresh pool. Bottom: technical report, Table~{S14}; subsamples are drawn once at
entry.}
\label{tab:m-explore}
\setlength{\tabcolsep}{4pt}
\resizebox{\linewidth}{!}{%
\begin{tabular}{@{}lcccccc@{}}
\toprule
policy & shortlisted & rounds & selected & served & share & $\Delta$ quality \\
\midrule
\multicolumn{7}{@{}l}{\emph{reserved slot and Thompson sampling, 20 seeds}} \\
$\varepsilon = 0$ (standing) & 0/20 [0.00, 0.16] & -- & 0/20 & 0/20; 0 & & 0 \\
reserved slot, $\varepsilon = 0.2$, $X = \infty$ & 19/20 [0.76, 0.99] & 56.5 & 20/20 & 20/20; 10 & & $+0.003$ (held-out $-0.000$) \\
reserved slot, $\varepsilon = 0.2$, $X = 5$ & 0/20 [0.00, 0.16] & -- & 20/20 & 20/20; 10 & & $-0.006$ \\
Thompson sampling, all providers, $X = \infty$ & 14/20 [0.48, 0.85] & 120.5 & 20/20 & 20/20; 10 & & $-0.114$ {\scriptsize[$-0.120$, $-0.109$]} \\
\addlinespace
\multicolumn{7}{@{}l}{\emph{subsamples}} \\
standing alone & 0/10 [0.00, 0.28] & -- & 0/10 & 0/10; 0 & 0 & 0 \\
Thompson sampling, $s = 200$, uniform & 2/10 [0.06, 0.51] & -- & 2/10 & 2/10; 0.2 & $2\%$ & $+0.113$ \\
Thompson sampling, $s = 200$, arrivals included & 20/20 [0.84, 1.00] & 12 & 20/20 & 20/20; 10 & $72\%$ & $+0.127$ \\
\bottomrule
\end{tabular}}
\end{table}

\subsection{The synthetic scorecard}\label{sec:m-scorecard}

Table~\ref{tab:m-scorecardpublic} puts mechanisms side by side on the synthetic graph, each facing the same black-box attacker through the plug-in interface. The
columns have different jobs, and the table is not a ranking of mechanisms by how well they pick providers. Reliability on this graph is drawn
independently of every signal by design (\S\ref{sec:m-benchmark}), so in the population no graph signal carries information about it and B1 cannot rank the graph-based rows here, a property of the test. Their observed AUCs are near chance, $0.499$ to $0.502$; the review score, which reads observed outcomes, reaches $0.525$ $[0.525, 0.526]$. The
B3 column is run with no exploration, where a rule that does not read outcomes cannot surface a newcomer. What the table
can test of standing is the cost of attack, the B2 column and Table~\ref{tab:m-rstar}, where on the forest the attacker's acquisition spend is
$47.9c$ under standing and zero under a review score or raw PageRank; the review score's attacker pays instead for wash
reviews, $0.17c$ to $2.10c$ per fraud. A review
score surfaces a better newcomer unaided and is among the cheapest to attack. The last row admits nobody
after the start, which is why the share of honest newcomers not listed is reported next to
$r^\star_{\mathrm{BE}}$; the forest-world scorecard is in Appendix~\ref{sec:m-interface}. Seed mass alone, with
no walk, is attacked less cheaply than standing ($0.39c$ against $0.22c$) and its B1 AUC is $0.499$ against
$0.502$.

\begin{table}[tbp]
\centering\small
\caption{Synthetic, black-box attacker. Six mechanisms and the control from the synthetic scorecard (Table~\ref{tab:scorecardpublic}
has all fourteen), 20 seeds, 95\% intervals. B1: AUC of the score for true success under uniform
exposure. B2: lowest observed break-even ratio $r^\star_{\mathrm{BE}}$ at $p = 0.1$, $\tau = 2$ among the four fixed goals
rank 3, 5, 10 and 20 for a hub ring of ten, with the choice of goal inside the bootstrap; an upper bound
on the lowest ratio over feasible plans, not the goal of highest profit.
``never'': in no seed is the ring selected through the ranking. Not listed: share of honest
newcomers' rounds in which they are not eligible; it does not measure whether they are served. B3:
seeds in which one of ten newcomers, each strictly better than every incumbent, reaches the
shortlist within 200 rounds with no exploration.}
\label{tab:m-scorecardpublic}
\setlength{\tabcolsep}{4pt}
\resizebox{\linewidth}{!}{%
\begin{tabular}{@{}lcccc@{}}
\toprule
mechanism & B1 AUC & B2 $r^\star_{\mathrm{BE}}$, $\tau = 2$ & not listed & B3 shortlisted \\
\midrule
standing, fanout-normalized & 0.502 {\scriptsize[0.501, 0.502]} & 0.22 {\scriptsize[0.18, 0.25]} & 0\% & 0/20 \\
TrustRank (repro), seeds: mass $\geq 1$ & 0.502 {\scriptsize[0.502, 0.503]} & 0.33 {\scriptsize[0.27, 0.37]} & 0\% & 1/20 \\
TrustRank (repro), seeds: mass $\geq 2$ & 0.502 {\scriptsize[0.501, 0.502]} & 0.14 {\scriptsize[0.13, 0.15]} & 0\% & 0/20 \\
SybilRank filter (repro) & 0.500 {\scriptsize[0.500, 0.501]} & 2.00 {\scriptsize[1.73, 2.26]} & 25\% & 0/20 \\
review score (repro) & 0.525 {\scriptsize[0.525, 0.526]} & 0.16 {\scriptsize[0.15, 0.16]} & 0\% & 18/20 \\
seed mass alone ($\alpha = 0$) & 0.499 {\scriptsize[0.498, 0.499]} & 0.39 {\scriptsize[0.38, 0.41]} & 0\% & 0/20 \\
control: incumbents only & 0.502 {\scriptsize[0.501, 0.502]} & never & 100\% & 0/20 \\
\bottomrule
\end{tabular}}
\end{table}

\subsection{Agents in the loop}\label{sec:m-llm}

The thesis is simple enough to check with language-model agents themselves, at small cost: this is a
deliberately minimal market. \emph{Observed behaviour of language-model agents,
synthetic market.} Eighteen requesters (12 on Claude Haiku 5.5, 6 on Claude Sonnet 5.5) buy answers to
synthetic data tasks over 30 rounds from specialists, generalists, low-quality providers and recyclers of
fixed quality, or solve the tasks themselves; ground truth is computed by code. Cells vary the statistic
that orders the discovery list (repeat deals, star ratings, none), exploration, and a price on a new
identity. Six hypotheses were declared before any run. The confirmatory stage ran 77{,}760 tasks over 16
seeds. The small market's estimated API cost was \$171.87 (Appendix~\ref{sec:llmmarket}). By the declared rule
the outcome is partial (Table~\ref{tab:m-llm}). We measure success in the preregistered window of rounds
6 to 30 (H1, H3). Over all 30 rounds, success is $81.4\%$ with repeat-deal ranking versus $61.3\%$ with
a random list. Cost per solved task falls to a third (H2) and specialists receive $62.6\%$ of tasks
versus $17.7\%$ over the same 30 rounds. Repeat deals beat ratings written before the outcome is known
and fall short, within the declared margin, of ratings written after it. Pricing new identities cuts recyclers' net
profit by $4{,}801$ $[4{,}035, 5{,}651]$ credits. The intervals for remaining profit ($172$ $[-320, 680]$
credits) and the change in recyclers' share of all tasks ($-0.06$ $[-0.73, 0.56]$ percentage points)
both include zero. Low-quality providers take a new name in $19.2\%$ of identity decisions against $1.0\%$ for specialists
(H6). We find no clear increase in the late specialist's share under exploration (H5).

\begin{table}[tbp]
\centering\small
\caption{Observed behaviour of language-model agents in a synthetic market, 16 seeds, paired contrasts
with 95\% intervals. H1 and H3 use rounds 6 to 30 and H2 uses all 30 rounds. Holm-corrected sign-flip $p < 0.001$
for one contrast each of H1 to H4 and H6. The H3 row against ratings after the outcome is uncorrected.
H4 also requires a detectable fall in recyclers' share of all tasks. Repeat: discovery ordered by
repeat deals, exploration on.}
\label{tab:m-llm}
\setlength{\tabcolsep}{3pt}
\resizebox{\textwidth}{!}{%
\begin{tabular}{@{}llll@{}}
\toprule
 & contrast & estimate & verdict \\
\midrule
H1 & success, repeat minus random list & $+24.1$ $[22.3, 25.8]$ points & supported \\
H2 & dollars per solved task, repeat over random list & $0.33$ $[0.27, 0.41]$ times & supported \\
H3 & success, repeat minus ratings before the outcome & $+25.2$ $[22.4, 28.0]$ points & supported \\
 & success, repeat minus ratings after the outcome & $-4.6$ $[-5.8, -3.3]$ points & non-inferior \\
H4 & recycler profit, priced minus free identity & $-4{,}801$ $[-5{,}651, -4{,}035]$ & profit falls, share inconclusive \\
H5 & late specialist's share, exploration on minus off & $-1.1$ $[-18.9, 14.5]$ points & not supported, underpowered \\
H6 & share of NEW decisions, low quality minus specialist & $+18.2$ $[14.2, 21.7]$ points & supported \\
\bottomrule
\end{tabular}}
\end{table}

\emph{A larger market.} A second market on the same design, 180 requesters over 300 rounds, eight cells declared
before the run, ran for two seeds (Appendix~\ref{sec:llmmarket2}). Reading outcomes five rounds late raised the tasks
the ring failed on purpose after burn-in (round 11 on) from $0.41\%$ and $0.27\%$ to $2.29\%$ and $1.73\%$ in the two seeds ($+1.63$ $[1.55, 1.71]$ points in the declared analysis over all rounds), the one declared hypothesis that met its criterion. The ring's operator, one model that was told the last round, did not re-enter to cheat: it
served honestly and failed $9.9$ to $100\%$ of its deals in the last ten rounds, more than before in every market, and
at most $4.3\%$ of its deliberate failures came from a name in its first round. When the operator was told only a
range for the last round (three further markets with other requesters, declared before their calls), it made no
deliberate failure in 170{,}272 deals, against 781 in 101{,}984 in the two markets of the same seed where the end was
announced; the second seed has no such control, so this is a description. Three other operator models, one market each with
other requesters, also failed more deals at the announced end (the ring failed $81$ to $100\%$ of its deals in the last
ten rounds, against $12$ to $25\%$ before them), and one of them ran the returner's attack as well: it went through
1{,}448 names, failed $90.5\%$ of the deals a name served in its first round, and $52.9\%$ of its deliberate failures
came from such names, against $0\%$ and $2.4\%$ for the other two. One of the three was also run with only a range
announced, and it did not stop: its ring failed deals at the same rate as in its announced-end market up to the first
round at which the market could end ($6.1\%$ against $6.4\%$) and at a lower rate after it ($8.7\%$ against $39.6\%$ in
rounds 240 to 300), and failed every deal in seven rounds near the upper end of the range. For three of the four operator models this is the first attack of \S\ref{sec:m-b2}, not the returner of \S\ref{sec:m-joint}; the conflict of \S\ref{sec:m-joint} is not established in the two-seed market: the seeds disagree ($0.38\%$ against $0.41\%$ of tasks with both rules against exploration alone,
and $0.85\%$ against $0.27\%$).

\subsection{The three rules in one system: a conflict and a rule that reduces the interaction}\label{sec:m-joint}

Persistence and open entry pull against each other when the rules that serve them run in one system; this
is where they meet. \emph{Simulation seeded by real data.} We put the rules on one standing ranker, with ten
better newcomers and a returning ring of ten in the same pool, 20 paired seeds and outcomes declared
before the runs; R2's mark is computed from the view, marking every person whose share of a caught
identity's standing is at least $\theta = 0.05$ (Appendix~\ref{sec:joint}). The rules conflict
(Table~\ref{tab:m-joint2}): each alone leaves the ring a small share of the intent's selections, and
together they give it a large one. Revocation with reach hands the learner a fresh generation, and each fresh identity collects a full round of
capacity before any feedback: $98.2\%$ of the ring's frauds under the subsample and $91.1\%$ under Thompson sampling
over all providers happen in an identity's first round. What makes a refill eligible for that round differs by
rule. Under the subsample it is the arrival label: when identities that refill a ring slot are denied the label,
the interaction is $-0.0$ $[-0.1, +0.1]$ points against $+16.5$ and the newcomers' benefit is unchanged. Under Thompson
sampling it is the optimistic prior that every provider with fewer than five interactions receives, together with
the standing the refill enters with: there the same change leaves the interaction at $+10.4$ $[+7.2, +13.5]$.
The same holds at the other two delays, with one exception: under immediate revocation the change trims the
interaction under Thompson sampling by $3.1$ $[0.2, 7.4]$ points, from $+26.2$ to $+23.0$.
Denying the label to refills is a diagnostic and not a rule a platform can run, since under R2 a refill is a new
person and only the returner knows it is one. The interaction is positive at every delay on development and on held-out seeds and largest under immediate
revocation, where it is $+37.5$ $[+30.7, +42.8]$ and $+72.7$ $[+61.4, +81.2]$ points on held-out seeds ($+26.2$ and
$+54.7$ on development seeds). It is also positive at every arrival prior and subsample size we tried (prior mean
$0.7$, $0.8$, $0.9$; subsamples of 100, 200 and 400; Appendix Table~\ref{tab:d3}). Under Thompson sampling a lower
prior shrinks the conflict and the discovery together: at a prior mean of $0.7$ the interaction is $+1.7$ $[+1.0, +2.6]$
points and exploration adds $11$ points of newcomers served within 40 rounds, against $+9.5$ and $60$ at $0.9$; under
the subsample all newcomers are still served and the interaction is $+11.3$ $[+8.9, +13.4]$. The full $2 \times 2 \times 2$ table of R1, R2 and R3 is
Appendix Table~\ref{tab:joint}.

\paragraph{A rule that reduces the interaction to 0.1 points.} Probation inside R3 acts on the first round itself and so under both exploration rules: an arrival serves
one deal per round in a context until it has three successful deals there, and two failed deals before that suspend it in the context.
The rule was chosen among nine declared variants by the returner's share on five development seeds, and its
predictions for the held-out seeds were written before those runs (Appendix~\ref{sec:probation}). With it the
ring's share under both rules is $0.1\%$ and $0.1\%$ (held-out $0.1\%$ and $0.2\%$, against $14.5\%$ and $26.1\%$
without it) and the interaction is $+0.1$ $[+0.0, +0.2]$ and $+0.1$ $[+0.1, +0.2]$ points (held-out $+0.1$ $[-0.0,
+0.2]$ and $+0.1$ $[+0.0, +0.2]$). Exploration keeps its benefit: the subsample still serves all ten newcomers
within 40 rounds, and Thompson sampling serves $74.5\%$ of them on held-out seeds, $7.5$ $[2.5, 14.0]$ points more
than without probation.

\paragraph{What it does not do.} Probation bounds a coalition at one deal per slot and round; it does not remove a
returner whose identities cost nothing. A ring that registers a new identity after every strike-out keeps $1.3\%$
and $3.5\%$ of selections (held-out $1.5\%$ and $4.1\%$; under the subsample this misses the declared bar, the
level of R2 alone), and a whitewasher with free identities keeps $2.5\%$ and $3.6\%$ (held-out $3.1\%$ and
$4.2\%$, against $24.5\%$ and $39.7\%$ without probation) and still profits while identities are free. What changes
is the price that stops them: an identity price of 20 price units, the sufficient price of claim (v), gives each a negative
mean payoff (the highest pooled break-even is about $19.73$), against break-even prices of 137 to 244 without probation (the edgeless returner and the whitewasher,
development seeds, every identity charged; Appendix~\ref{sec:probation}), so probation lowers the price needed and does not replace it. Nor does it reach an identity that builds standing
and then defects: in the larger market of language-model agents, where the operator did that, deliberate failures
were higher with probation in both seeds ($1.11\%$ against $0.38\%$ of tasks, and $1.84\%$ against $0.85\%$;
\S\ref{sec:m-llm}). Against the re-registering
ring the mark's collateral rises under the subsample to $22.7$ $[0.75, 45.7]$ honest persons per run (held-out
$7.75$ $[0.10, 22.75]$). Honest newcomers pay as well: about 2\% of them are suspended, and under Thompson sampling
$27\%$ (held-out $37\%$) complete probation within 40 rounds. Three declared alternatives fail: a mark that burns the
label of linked identities is evaded by a returner with no edges; an adaptive prior for strangers, after
\citet{feldman2004}, removes the returner and halves the honest newcomers served under Thompson sampling ($32\%$
against $66\%$, five seeds); and an arrival label that expires leaves the interaction where it was under both rules, because every refill is a new registration with a fresh label, and about halves the subsample's gain in mean success (Appendix~\ref{sec:joint}; we had predicted that expiry shrinks the interaction). R2 still does not reach a ring that keeps every funder's share below $\theta$, and R1 is the
rule whose interaction with exploration is favourable (Appendix~\ref{sec:joint}). These are statements about one
simulated system with fixed returner plans; its conditions are listed in \S\ref{sec:conclusion}.

\begin{table}[tbp]
\centering\small
\caption{Simulation seeded by real data. Ring's share of the intent's selections, hub ring of ten, $\tau = 2$,
$p = 0.1$, $\theta = 0.05$, R1 off, 20 paired seeds, 95\% bootstrap intervals. $I_{23}$: paired interaction of
R2 and R3, in percentage points. TS: Thompson sampling over all providers; SUB: the arrivals-included
subsample of 200. Development shares and interactions use the joint analysis
(2,000 percentile bootstrap resamples over seeds). Run C reports the same development
means with separate intervals: R2 off with TS gives $[0.5, 1.3]$ and R2 on with SUB
gives $[16.3, 24.9]$ in percent. The held-out row uses Run C. Appendix tables that pair these runs with further variants resample the seeds separately, so their
intervals for $I_{23}$ differ in the last digit ($[+6.1, +12.8]$ and $[+12.3, +20.2]$).}
\label{tab:m-joint2}
\setlength{\tabcolsep}{5pt}
\begin{tabular}{@{}lccc@{}}
\toprule
 & R3 off & R3: TS & R3: SUB \\
\midrule
R2 off & 2.2\% [1.7, 2.8] & 0.8\% [0.5, 1.2] & 4.4\% [3.5, 5.3] \\
R2 on & 2.2\% [1.6, 2.7] & 10.3\% [7.0, 13.7] & 20.8\% [16.5, 25.1] \\
\midrule
$I_{23}$ & & $+9.5$ [$+6.2$, $+12.9$] & $+16.5$ [$+12.4$, $+20.2$] \\
$I_{23}$, held-out seeds 100--119 & & $+13.7$ [$+10.4$, $+16.3$] & $+23.0$ [$+19.4$, $+25.9$] \\
\bottomrule
\end{tabular}
\end{table}

\subsection{Two identical summaries, one valid computation}\label{sec:m-proof-use}

A store reports that, among 20 accounts in a travel-spend band, a majority would buy a product
again. The same summary appears when a negative review is omitted from the calculation.
Can a buyer agent tell which result to use? We tested this question separately from the markets
above, using existing Jolt proofs \citep{arun2024} over private synthetic review rows.

We replayed eight submissions locally. Two valid updates and one valid instruction to retain
the prior result passed. Product and date checks caught two mismatches. Checking proofs
against the committed records caught three further changes, including the omitted review.
On the identical pair, a rule that sees just the summary and the same public metadata must
publish both with the same probability if applied separately. Each correct publication
earns one unit and each invalid publication loses four in our test. Even a rule fitted to these
eight examples can then earn at most 2 units from the visible fields alone. A fixed rule
that also requires both checks to pass earns 3.

Three requested OpenAI deployments (backend identity not independently attested), run as Codex
agent sessions, each saw the eight cases in two orders, with a fresh session per order
and view, and with the decision rule stated in the packet. Their parseable responses were identical across the three deployments. With public fields alone they used 0 of 18 valid submissions. With the two
verifier checks visible they used 18 of 18, including six instructions to retain the previous
result. They used 0 of 30 invalid submissions in either condition. One malformed response
in the first condition counted as abstention throughout. Excluding that session and its
paired session gives 0 versus 15 valid uses in 15 opportunities. The difference was in
willingness to act on valid evidence. These are repeated decisions on eight known examples.
Both orders admit a positional shortcut, so the choices alone cannot establish that the models relied on verification. A fixed gate sufficed for
the decisions, and an equally trusted source of the same flags would present the same evidence.
The proofs cover computation over admitted reviews. Whether the reviewers bought anything
and whether the store admitted all eligible reviews remain open, as does when the committed snapshot first
existed (external anchoring was disabled). No human attestations or
market outcomes above were verified this way (details in \S\ref{sec:proof-use}).

\section{The price of a fresh start}\label{sec:m-theory-fresh}

The conflict and the rule that reduces the interaction have one explanation. Exploration gives every arrival
selections before anything is known about it, and a revocation that reaches a coalition hands them back, once per
refilled slot. If the platform bounds what an arrival can receive, an identity price at least as large as the value
of that bounded exposure is sufficient for the new identities to yield no positive expected net profit. Below that price, whether re-entry pays
depends on detection, on the delay of revocation and on how much exposure an identity obtains before it is
suspended. In human commerce between 1.3\% and 8.5\% of deals go to sellers younger than 30 days, an observed
counterpart of such exposure (Appendix~\ref{sec:commerce}). Proofs are in Appendix~\ref{sec:freshstart}.

\paragraph{Setting.} One context, rounds $1, \dots, H$. The signal is the transaction: a satisfied counterparty comes back, so discovery reads an agent's repeat deals
with independent counterparties. A fraud takes a payment worth at most
$x$ and delivers nothing, so it never produces a repeat deal; the mechanism registers it with probability $p$,
independently per fraud, and schedules revocation $\tau$ rounds later. A coalition registers identities of zero quality by an
adaptive policy; each registration costs $c_{\mathrm{id}} = f + c_{\mathrm{person}}$, facts plus person, and is not
recovered. Renewal is \emph{passive} if a slot gets a fresh identity only when revoked.

\begin{definition}[Exposure and exposure bound]\label{def:m-credit}
At fixed horizon $H$, index finitely many possible registrations. Decision $R_i\in\{0,1\}$ is measurable
given information $\mathcal{G}_i$ at decision $i$. Exposure $L_i$ counts selections from registration to
departure or $H$ under all rules in force, with $L_i=0$ if $R_i=0$. An \emph{exposure bound} $\ell=\ell_H$
requires $\mathbb{E}[L_i\mid\mathcal{G}_i]\le R_i\ell_H$ almost surely for every admitted policy and decision.
\end{definition}
A common price across horizons follows from a uniform bound $\sup_H\ell_H<\infty$ at fixed $x$.
Learning alone gives no such guarantee. Even logarithmic growth of suboptimal selections under Thompson
sampling \citep{kaufmann2012} allows unbounded exposure. Capacity and revocation also matter. A selection rule
has a \emph{probation} $(c_0, g, n)$ if an arrival serves at most $c_0$ deals per round until it has $g$ successful
deals and is suspended after $n$ failed ones before that. Choosing how much exposure to give arrivals is the
problem of a many-armed bandit with arriving arms \citep{wang2008,carpentier2015}, here with arms that are
strategic and can re-enter under a new name \citep{braverman2019}.

\begin{proposition}[A sufficient price; Proposition~\ref{prop:freshstart}]\label{prop:m-freshstart}
Assume (E1) the selection rule has exposure bound $\ell$ on the coalition's admitted policies; (E2) the coalition
is risk neutral, a fraud yields at most $x\ge0$, every registration costs $c_{\mathrm{id}}\ge0$ and other costs are
nonnegative. (E3) For (ii) and (iii), start with $M$ fresh identities and an empty revocation queue.
Fix $M$, the integer cap $L$ on selections per identity and $0<p<1$ across horizons. Renewal is passive.
All bounds on fraud counts are in expectation.
\begin{enumerate}[label=(\roman*), leftmargin=*, itemsep=1pt, topsep=2pt]
  \item \emph{Price.} Under (E1) and (E2) the expected net receipts from the $N$ identities registered within the horizon
    are at most $(x\ell - c_{\mathrm{id}})\,\mathbb{E}[N]$, whatever the revocation reach, $p$ and $\tau$. Hence
    $c_{\mathrm{id}} \ge x\ell$ is sufficient for the new identities to yield no positive expected net profit. There is no converse: the bound need not be
    attained. Identities held before the analysis starts add at most $x$ times their remaining exposure, and their
    past cost is sunk. The bound covers the receipts of the new identities themselves. If a registration can raise
    the exposure of identities already held by at most $\delta$ in expectation, the same argument makes
    $c_{\mathrm{id}} \ge x(\ell + \delta)$ sufficient.
  \item \emph{Memory.} Under (E3), if a detection revokes its originating identity alone, the coalition's frauds over any horizon are
    at most $M L (1-p)^{-L}$.
  \item \emph{Recycling.} Under (E3), suppose a detection targets its own generation. Its first effective
    revocation replaces all $M$ identities and cancels pending signals from that generation. The expected
    number of generations started by $H$ is at most $(1-p)^{-ML}$ and expected frauds at most
    $ML(1-p)^{-ML}$. Hence $\mathbb{E}[F(H)]/H\to0$.
  \item \emph{Participation.} Let $V^{\mathrm{net}}_H$ be the newcomer's expected net value before the
    entry fee, after costs and expected bond losses. A risk-neutral newcomer who enters on a tie registers when
    $V^{\mathrm{net}}_H-c_{\mathrm{id}}\ge V_{\mathrm{out}}$, its outside option. Thus (i) gives the sufficient
    interval $[x\ell,V^{\mathrm{net}}_H-V_{\mathrm{out}}]$ when nonempty. If honest net continuation
    value $V(h)$ at record $h$ is at least $V(0)$ at a fresh record, keeping the name weakly dominates
    paying to start afresh. Both continuations assume honest service.
  \item \emph{Probation.} Under a probation $(c_0, g, n)$ with outcomes observed at the end of each round, an
    identity that never succeeds is selected at most $\ell_0 = n + c_0 - 1$ times whatever the learner, and at
    most $\ell_r = n - 1 + c_0(r + 1)$ times if outcomes arrive $r$ rounds late; outcomes are observed without
    error. By (i), $c_{\mathrm{id}} \ge
    x\ell_r$ is then sufficient against policies that register such identities. If failures can go unrecorded, and
    each is recorded with conditional probability at least $p_f > 0$ given the history just before it, expected exposure is
    at most $n/p_f - 1 + c_0(r + 1)$; a marginal probability $p_f$ is not enough. If a slot is refilled only at a
    round boundary, a coalition of $M$ slots takes at most $M c_0$ deals per round from identities on probation.
    For the loss calculation, assume a bond is returned on graduation and forfeited on suspension.
    Take $c_0=1$ and continue offers until either threshold is reached, with independent
    Bernoulli$(q)$ outcomes resolved in order. The probability of eventual forfeiture is
    $\Pr(\mathrm{Bin}(g + n - 1, q) < g)$, an upper bound on the probability of forfeiture by any finite horizon.
\end{enumerate}
\end{proposition}

\paragraph{What the proposition does not say.} Below $x\ell$ the delay can change the sign of profit. Take an
identity allowed ten frauds worth one each, a price of three, and detection with probability $1/2$ per fraud. If the
identity is revoked at its first detected fraud, it makes $2(1 - 2^{-10})$ frauds in expectation, a profit of
$-1.001953125$; if revocation comes after all ten, it earns $7$. Price, bound and detection probability are the same, and three is below the sufficient price of ten. The stored runs show the same thing under standing, where
revocation and not learning ends an identity: the fee at which the fixed returner breaks even, with the first ten
identities exempt, is $-25.1$ $[-47.9, -2.3]$
price units at $\tau = 0$ and $61.2$ $[37.7, 82.4]$ at $\tau = 10$ ($-24.6$ and $55.7$ with every identity charged;
Table~\ref{tab:freshstart}). Claim (v) covers
identities that never succeed; one that earns a record and then defects is outside it, and the larger market of
\S\ref{sec:m-llm} shows that attack. Claims (ii) and (iii) need the hard cap $L$ that a learner alone does not
give. At $M = 10$, $L = 15$ and $p = 0.1$, the probability at birth of no detection in a generation is at least
$0.9^{150}$, about $10^{-7}$, with equality if all 150 opportunities are always used along the no-detection path. Absorption may be slow. Claim (iv) does not
rank incumbents (Appendix~\ref{sec:losestanding}). We know no lower bound on the exposure a rule must give arrivals to
guarantee that a better newcomer is found; it is open.

\paragraph{Finite-run measurements.} \emph{Simulation seeded by real data, forest world, 20 seeds paired across
the delays, 200 rounds} (Table~\ref{tab:freshstart}). These are means under one fixed returner policy with
revocation active, not exposure bounds. The returner makes $\hat s = 15.39$ $[13.96, 16.77]$ frauds per identity
used under Thompson sampling over all providers and $23.31$ $[22.15, 24.28]$ under the arrivals-included
subsample at $\tau = 2$, within the intervals of each other at the other delays, and $1.86$, $3.63$ and $9.42$
under standing at $\tau = 0$, $2$ and $10$. The fee at which this fixed policy has zero mean payoff depends on who
is charged: $113.5$ $[86.2, 140.5]$ price units under Thompson sampling at $\tau = 2$ if every identity pays, which
equals $x\hat s - \hat f$, up to rounding of $\hat s$, with $\hat f = 40.32$ the fact spend per identity, and $117.1$ $[88.3, 143.0]$ if the first
ten are exempt; under the subsample $191.4$ and $195.6$. From $\tau = 0$ to $\tau = 10$ the first moves by $6.5$
$[-2.1, 16.7]$ and the second by $16.0$ $[7.7, 26.0]$ under Thompson sampling, while the ring's share of selections
changes sevenfold. Both hold the policy fixed while the fee varies; an attacker that responds to the fee is a
further problem. A returner that abandons each identity after five frauds is unaffected by the mark ($+0.0$
points; Appendix~\ref{sec:freshstart}).

\emph{Participation, in the simulated system.} With a deal valued at $v = x$ and no margin separated, a gross value
and so an upper proxy for $V^{\mathrm{net}}_H$, the deals routed to an honest newcomer over 200 rounds are worth
$34{,}272$ $[28{,}607, 39{,}205]$ price units under the subsample and $1{,}702$ $[1{,}198, 2{,}328]$ under
Thompson sampling. The fraud receipts per identity average 233 and 142 over seeds, respectively (pooled: 233 and 154).
Against each seed's own threshold, coverage is $100\%$ and $98.5\%$ $[96.0, 100]$. These thresholds are observed
receipts, not $x\ell$: finite-run means do not establish the exposure bound that claim (iv) takes from (E1), so this
coverage does not instantiate its window. Under probation $(1, 3, 2)$ its left end is $x\ell_0 = 20$. For simulated net values at assumed margins see \S\ref{sec:honmenu}. Without exploration no honest newcomer's deals are worth 50. The
gross demand proxy for claim (iv) fails at short records. Under Thompson sampling an identity with one to four
repeat deals receives less gross value than a fresh one (2.8 against 10.5 price units per 20 rounds
with the mark off, Appendix~\ref{sec:runa}). A
slower signal is more exposure: if the learner reads an outcome only as a repeat deal five rounds later, $\hat s$
rises from $23.31$ to $45.62$ under the subsample and from $15.39$ to $29.86$ under Thompson sampling, and the
subsample alone, without the mark, gives the ring $69.3\%$ $[58.9, 78.7]$ of selections against $4.4\%$.

\emph{Probation.} With probation $(1, 3, 2)$ and outcomes read at the end of the round the bound is $\ell_0 = 2$
and the sufficient price $x\ell_0 = 20$: an identity makes $1.23$ and $1.82$ frauds under Thompson sampling and the
subsample, against $15.39$ and $23.31$ without it, and a returner with no facts breaks even at an identity price
of $16.9$ and $19.3$ (held-out $18.2$ and $19.7$), against 137 and 232 for the same returner without probation, with
every identity charged (244 for the whitewasher that takes a new name after every fraud, development seeds; Appendix~\ref{sec:probation}).
With outcomes five rounds late the bound
is $\ell_5 = 7$ and the sufficient price 70. For probation continued to a decision, the model gives a bond loss probability of
$1.4\%$ at quality $0.95$ and $35\%$ at quality $0.7$, with every outcome observed; if each satisfied counterparty
returns independently with probability $0.9$ and a deal without a return counts as failed, a newcomer of quality
$0.95$ succeeds visibly with probability $0.855$ and loses the bond with probability $10.3\%$. In the finite runs with high-quality newcomers,
the observed suspension rates range from $0.5\%$ to $3.5\%$. In a synthetic sweep of 81 cells the simulated break-even price is at or below $x$ times
the mean selections of an unrevoked identity, $x\bar s$, for every plan run in a cell, at $0.30$ to $0.68$ of it on
average by plan. $x\bar s$ is a calibration and not the sufficient price of claim (i): revocation cuts exposure
short, so even this mean is not reached (Appendix~\ref{sec:freshstart}, Figure~\ref{fig:toy}). A bonded trial slot for arrivals, tested in a predeclared follow-up of the market of
\S\ref{sec:m-llm}, yields a paired change of $-6{,}477$ $[-7{,}367, -5{,}543]$ credits in recycler net profit relative to plain discovery and
gets the honest late specialist hired, while the recyclers' share of tasks rises by $1.0$ $[0.4, 1.7]$ points
(Appendix~\ref{sec:llmmarket}).

\section{Implications under stated assumptions}\label{sec:m-econ}

\paragraph{What sets the price of an identity.} Proposition~\ref{prop:m-freshstart} takes $c_{\mathrm{id}}$
as given. The cost of the person behind an agent identity comes in layers: scarcity, uniqueness, coherence,
graph and time. In a restricted acquisition model with three routes (live the history, buy a coherent real bundle,
synthesize one), if a synthesized bundle passes each of $J$ checks independently and every attempt is a fresh
independent trial, the least cost of one identity at the target standing is $\min(w\,T_{\mathrm{live}},
P_{\mathrm{bundle}}, \sum_j k_j/\prod_j \pi_j) + C_{\mathrm{graph}}$, and a further independent check of cost $k$
and pass probability $\pi$ multiplies the cost of synthesis by $(1 + k/\sum_j k_j)/\pi$
(Proposition~\ref{prop:idcost}, Appendix~\ref{sec:freshstart}). The routes, independence and coherence are
assumptions, not findings, and routes outside the model are not priced; under them this cost is the
$c_{\mathrm{person}}$ of Proposition~\ref{prop:m-freshstart}.

\paragraph{Taste.} The agents of the parties to a deal also leave a signal of what each party wanted,
so matching through shared context can do better than generic search, whose cost grows with the number of
offers \citep{stigler1961,bakos1997,guy2009}. In a second, predeclared stage of the market of
\S\ref{sec:m-llm}, where fit is a matter of taste, requesters are satisfied in $81.3\%$ of tasks with a random
list, $67.9\%$ with one global ranking by repeat deals, and $87.7\%$ with repeat deals of requesters who share
their context: $+19.8$ $[15.6, 23.8]$ points over the global ranking (Appendix~\ref{sec:llmmarket}). ``Same taste'' was given as an attested context, so the stage shows
what such a context is worth, not that it can be attested.

\paragraph{Build or buy.} A competence costs $F$ to build; a specialist that has built it serves a call at cost
$v_0$ to itself and price $v > v_0$; a principal that calls picks a bad provider with probability $\omega$ and then
loses $L$. Under these stated costs a principal calls rather than builds when $v + \omega L < F$, and the specialist
recovers $F$ after $F/(v - v_0)$ calls in total (Proposition~\ref{prop:reuse}). A lower $\omega$, which a reliable
discovery signal would give, widens the set of competences for which a call beats rebuilding. The accounting counts
calls in aggregate and does not require them under one name (\S\ref{sec:conclusion}). The market of \S\ref{sec:m-llm} is consistent with
the first part (H2, Table~\ref{tab:m-llm}): a solved task there costs $4{,}497$ tokens with discovery by repeat
deals against $10{,}843$ with a random list and $13{,}746$ when every requester solves every task itself.

\section{Limitations and future work}\label{sec:conclusion}

The platform records invitations and later activity; attack payoffs and provider selection come from
simulation, none calibrated to an observed attack. The export holds no outcome showing how well one agent served another.
The black-box attacker and the plug-in interface have the named limits of Table~\ref{tab:limits}, and
the synthetic graph has a planted ground truth. Fanout normalization lets a delegator keep the mass it passes on, so total mass is not conserved; a budget-conserving variant was not run, and the attestation architecture is not evaluated here.

\paragraph{Quality measured apart from payment.} On human platform records standing does not yet predict later
activity; that population and outcome differ from the agent setting the paper studies
(Appendix~\ref{sec:m-tab-b1}). Across the three outcomes the 95\% intervals of B1 put the lift of the profile at no more than $0.018$ to $0.041$ AUC and that of standing at no more than $0.006$ to $0.021$; the minimum detectable lifts of 0.02 to 0.08
AUC describe the power of the design, not what the data exclude. On the Bitcoin OTC and Alpha networks the labels are signed ratings, not
adjudicated outcomes. In the forest simulation latent quality drives both payment and success; drawing quality
independently of payment lowers the simulated gain of standing from 0.023 to 0.006 $[0.001, 0.014]$, so most of
that gain follows from the calibration. A prospective test would score providers before selection, log who was
exposed, and evaluate later completion or adjudicated failure against recency, volume and payment-only
baselines. Across 43 UTC dates of x402 payments on Base (23 October to 4 December 2026, both endpoints partial), the predeclared tests that early
repeat payers predict a service's new payers and a newcomer's survival failed; in exploratory analysis run
afterwards, services with early repeat payers had more later payments and were more often still being paid.
This is consistent with repeat deals tracking retained demand and not the arrival of new buyers, so steps P1
and P4 stay untested for agents at scale (see the technical report \citep{supp}).

\paragraph{Incentives and the objective.} A sufficient price against re-entry by identities that never succeed does not show that an incumbent prefers honest continuation to every deviation. We simulated thirteen policies from matched states under two exploration rankers, since standing gave newcomers no record. We pre-specified the test and hash-froze it locally before evaluation (\S\ref{sec:honmenu} gives amendments, a failed replication check and a rerun on x86). With a known end, honest continuation was supported in 2 of 120 primary cells per ranker. With an unannounced end it was supported in 6 under TS-all and 7 under SUB-200. Every other cell was not supported. The 2 TS-all cells with a known end lose support when the policies are chosen on x86 runs instead; no SUB-200 decision changes. All support lies at the highest tested identity fee, 1000 price units, so the region above it is unexplored, and in 8 of the 17 supported cells the binding family gains in 5 of 60 states, one below the threshold. At the assumed margins, entry was viable in all supported SUB-200 cells and none under TS-all. Market margins, transfers, collusion and strategies beyond this menu remain untested. Participation, keeping a name and honesty are separate questions. Our attack plans are fixed and scored by break-even, and ranking the four goals by profit at a
fraud worth $10c$ already changes the choice (Appendix~\ref{sec:profitmenu}). A matched evaluation would measure how often the choice between the incidence walk
of the appendix and the harness walk changes shortlist membership.

\paragraph{Re-entry and the arrival label.} The conflict of \S\ref{sec:m-joint} has one returner
population per run with fixed plans, one detection probability, newcomers of one quality, an unlimited supply of persons, one
horizon and an arrival label that never expires. The conflict comes from revocation with reach under end-of-round feedback.  The label variants were run on development seeds only. The simulator refills instantly
and without limit, gives every refilled identity a free attack edge, gives feedback at the end of a round,
and lets the honest newcomers all enter before any refill. A favourable sign for a
rule is a statement about these simulated conditions, not general security. Probation was tested at one delay on held-out seeds, with outcomes read at the end of the round; it bounds the exposure of identities that never succeed, and an identity that graduates and then defects is outside both the bound and the returner menu. The larger markets of language-model agents show that attack with four operator models, two seeds for one and one market for each of the others (\S\ref{sec:m-llm}). When the outcome arrives only as a later repeat deal, observed frauds per identity and the returner's share grow, and the probation bound and its sufficient price grow with the lag (\S\ref{sec:m-theory-fresh}): the signal of step P1 needs no honest rater and is late. In the simulator a return is the success draw itself; real repeat buying also reflects price, switching costs and the recurrence of tasks.

\paragraph{Graph learning and cohort feedback.} Our spectral learners test a truncated variant on our
design, not spectral learning (technical report \S{S12.3}). Discovery when outcomes leave a platform
only as $k$-anonymous cohort aggregates, which leak the fact and time of an exposure, is an open problem
stated in the technical report (\S{S6.4}), with the Telegram sample in Appendix~\ref{sec:tg}.

\paragraph{Toward systems that improve by coordinating.} One proposed route to systems that improve themselves runs
through coordination among many agents, beside the scaling of single models \citep{he2026recursive}. Where those
agents act for independent principals, that route passes through the multiplayer setting of this paper: an
improvement made by one principal's agent reaches the others only if they can find it, rely on it and pay for it
across the boundary of ownership, and that needs an identity that persists. We do not test this path. It leaves
three questions open here: whether demand is bound to an identity, so that a specialist has a reason to keep one
name (the gross demand proxy in \S\ref{sec:m-theory-fresh} fails at short records); whether an established agent
prefers honest continuation to every deviation, beyond the simulated menu; and whether a
competence built in one market is reused in another under the same identity, which a proposed shared reputation layer takes as given \citep{rep2025manifesto}.

\paragraph{Code and data availability.} The repository
\url{https://github.com/hustle1hustle/liquid-reputation-2026-arxiv}
includes the synthetic graph, the simulation harness with the plug-in package, the black-box attacker and the scorecard
scripts, the prompts, code and raw runs of the language-model markets, notebooks, result files, the Lean sources, the held-out
summaries, the stored runs of the honesty test and the technical report \citep{supp}.
Benchmark code uses Apache 2.0 and the synthetic graph CC BY 4.0. See \texttt{LICENSE-DATA} for Jolt terms.
\texttt{REPRODUCE.md} describes the available commands and their limits.
Results labelled \emph{simulation seeded by real data} need the pseudonymized REP Web forest, which is shared
only under a data use agreement after the legal review of \S\ref{sec:forest}. The full text of the model replies, the frozen plans of the language-model markets and the itemized ledger are omitted. Requests go to \texttt{choly@replabs.si}.

\paragraph{Competing interests.} Max Choly, Denis Dubynin and Carina Sadova work
at REP Labs, which builds attestation software for
people and their agents and operates REP Web and the mini-app of Appendix~\ref{sec:tg}, the two platforms whose account data this paper uses.

\paragraph{Use of AI tools.} The authors used Claude and OpenAI Codex to assist with research code, manuscript editing and reproducibility checks. The authors reviewed the results and take responsibility for the content.

\bibliographystyle{plainnat}
\bibliography{refs}

\appendix
\section{Benchmark protocol, worlds and harness}\label{sec:benchmark}

\ifdefined\icmltitlerunning\else\begin{table}[tbp]
\centering\small
\caption{The benchmark: for each question, the outcome, the evidence available, the protocol, the
mechanisms compared and the headline metric.}
\label{tab:m-protocol}
\setlength{\tabcolsep}{3pt}
\begin{tabularx}{\textwidth}{@{}l >{\raggedright\arraybackslash}X >{\raggedright\arraybackslash}X >{\raggedright\arraybackslash}X@{}}
\toprule
 & B1 future quality & B2 attackers & B3 newcomer discovery \\
\midrule
outcome & real: inviting, a fee level-up and a new connection after week $T$ (proxies; no quality label exists); simulated: interaction success & expected profit of acquire, exploit, exit & rounds until a strictly better newcomer is shortlisted; regret \\
evidence & real data (dated users); simulation for interaction success & real data for prices and one observed batch pattern; simulation for profit & simulation; real data for graph structure \\
protocol & features up to $T$, outcome after $T$; split design and forward-chaining design; fixed before modelling, exploratory; an analysis plan for later weeks & attacker chooses its least-cost purchase, ring shape and re-entry against the mechanism, then defects at full rate on entry or after $h$ rounds of honest service (no mixing after defection, no timed exit); grid over detection $p$, revocation delay $\tau$, extraction $x$, ring size, recovery by wash trading and resale & ten newcomers better than every incumbent; capacity cap; selection decides which outcomes are observed \\
compared & activity, engagement, graph scorers, attested profile, standing & standing under three transport rules, PageRank, TrustRank, EigenTrust, SybilRank, referral rules, review score, stake and slash & standing, $\varepsilon$ and reserved-slot exploration, Thompson sampling, UCB, spectral learners, oracle \\
metric & paired lift in AUC and AP over activity and engagement, with the minimum detectable effect & expected profit and the break-even boundary $p^*(\tau)$ & share of seeds shortlisting the best newcomer; discovery time against matching quality \\
\bottomrule
\end{tabularx}
\end{table}
\fi

\ifdefined\icmltitlerunning\else\begin{table}[tp]
\centering\small
\caption{Five findings. Simulation seeded by real data, hand-written attackers, detection probability $0.1$,
revocation delay of two rounds unless stated, a ring of ten; held-out: seeds 100 to 119.}
\label{tab:findings}
\setlength{\tabcolsep}{3pt}
\begin{tabularx}{\textwidth}{@{}lXl@{}}
\toprule
finding & headline & where \\
\midrule
R1: admit only costly facts & break-even $0.33c$ to $3.11c$, ratio $9.3$ $[7.6, 11.5]$ ($9.83$ held-out); reverses on the synthetic graph & \S\ref{sec:m-b2} \\
R2: bind to a person, mark funders & at a delay of two rounds a re-entering ring loses $168$ $[125, 219]$ per round once a person costs $10c$; with free persons under immediate revocation the loss is not established on held-out seeds & \S\ref{sec:m-b2} \\
R3: explore, arrivals included & a better newcomer found in 20 of 20 seeds, and in 20 of 20 held-out & \S\ref{sec:m-b3} \\
the first attack pays & under standing above $0.84c$ ($0.623c$ held-out) while persons are free & \S\ref{sec:m-b2} \\
the rules conflict & R2 $\times$ R3 on the ring's share: $+9.5$ $[+6.2, +12.9]$ points ($+13.7$ held-out); with probation $+0.1$ (held-out $+0.1$) & \S\ref{sec:m-joint} \\
\bottomrule
\end{tabularx}
\end{table}
\fi

The protocol card is Table~\ref{tab:m-protocol}. Per question: B1 fixes features at a
cut-off week $T$ and observes outcomes after it, with ten stratified 50/50 splits and a
forward-chaining design, and reports the paired lift in AUC over activity and engagement with the
minimum detectable effect; B2 lets the attacker choose its least-cost purchase, ring shape
and re-entry against the mechanism, then defect, over a grid of detection probability $p$,
revocation delay $\tau$ and extraction $x$, and reports expected profit and the break-even
boundary; B3 enters ten newcomers better than every incumbent under capacity and reports
the share of seeds in which a newcomer reaches the shortlist, with discovery time against matching
quality. The two worlds are described in Appendix~\ref{sec:m-data}; the harness follows.

\subsection{The simulation harness}\label{sec:harness}

\paragraph{Operator.} Standing for intent $k$, the harness form of liquid reputation
(Definition~\ref{def:liquid}), is $r_k = (1-\alpha)\, q_k + \alpha P^{\top} r_k$
with $\alpha = 0.85$, where $P$ is the row-normalized weighted adjacency of the agent graph:
repeated edges add their weights, self-loops are dropped, and an agent with no outgoing edge has a
zero row, so the mass that reaches it leaves the walk. This directed walk is not the incidence
operator of Definition~\ref{def:uiw}, even on a symmetric graph; contraction, uniqueness and the cut
bound carry over to it, and the probability-vector property does not (\S\ref{sec:operator}). Scores
are compared only within the harness. There are eight intents; $q_k(i)$ is the transported mass
$\tilde{s}(i)$ (\S\ref{sec:liquid}) if $i$ claims intent $k$ and $0$ otherwise. It is not normalized,
which scales every score by the same factor and changes no rank; an intent with no seed mass would
give every candidate standing $0$, and the requester would choose uniformly among an arbitrary 20
of them. Invite and delegation edges are
symmetric with weight $1$, endorsements run from giver to receiver, and an interaction edge runs
from requester to provider with weight equal to the number of successful interactions between
them. The raw PageRank baseline uses the same graph with $q = 1$ on every active node.

\paragraph{Seed mass.} In the forest world payment none, below 100 and at least 100 USD gives
$0$, $1$ and $2$ units of seed mass; on-chain levels $0$, $1$, $2{+}$ give $0$, $0.5$, $1$;
social levels give $0$, $0.1$, $0.2$; trading gives $0$. Suppressed fee buckets (3{,}435 users)
are imputed per seed from the observed distribution in the same platform class and join period;
this assigns the top class's undated users to the upper bucket, which is an assumption
(\S{S3}). In the synthetic world the seed is either a \emph{single spend signal}, total
spend at tier floors divided by 1{,}000 USD, or a \emph{joint score}, the geometric-mean breadth
$\operatorname{expm1}\bigl(\operatorname{mean}_j \log(1 + \ell_j)\bigr) \in [0,4]$ over the
eleven platform levels $\ell_j$.

\paragraph{Quality and calibration.} In the forest world each user has a latent quality (a
branch effect plus a Gaussian Markov field on the real forest), and payment is a noisy threshold
of it with latent correlation $\chi$, chosen so that the simulated one-hop payment risk ratio
matches the measured $6.90$ (\S{S2}): $\chi = 0.975$. In each seed the suppressed fee
buckets are imputed and quality is drawn from its conditional distribution given the buckets (a
Gibbs sampler), so payment stays at the observed buckets and quality follows from them. The simulated
parent--child correlation is $0.61$ (measured $0.595$) and the sixth-generation correlation is
$0.19$ (measured $0.377$), so the model under-reproduces deep persistence. Because the model routes
all payment homophily through quality, a sensitivity run calibrates to a risk ratio of $1.71$
($\chi = 0.62$), which keeps only the 12\% of the inviter effect on invitee payment that is
not attributable to invite timing (\S{S2}).
The realized correlation between quality and payment, the Pearson correlation of quality with the
indicator of a paid bucket over all $35{,}991$ accounts in one draw with imputed buckets, is $0.79$
($0.70$ in the sensitivity run). Matching payment homophily does not identify this link: a
propensity to pay shared within a branch, with quality drawn independently of it, can give a similar
payment pattern and makes payment uninformative about quality. \S{S2.5} runs that case
as a negative control.
An interaction succeeds with probability quality times the provider's skill for the intent, with
synthetic tastes; in the synthetic world, reliability times archetype match.

\paragraph{Delegation and interactions.} Each principal draws a fanout of sub-agents from the
real out-degree distribution (capped at 20; 91\% of forest principals create none) and a depth
(capped at 3); sub-agents inherit their principal's intent claims, receive mass under the
transport rule in force, and link to their delegator. Each round, honest requesters (3{,}000 per round in the forest world, 1{,}000 in
the synthetic world) draw an intent from their taste; the candidates are the providers that claim
it. A requester takes the top 20 by standing, the \emph{shortlist}, and chooses among them
with probability proportional to standing; with probability $\varepsilon$ it instead chooses
uniformly among \emph{fresh} providers (fewer than five interactions), optionally restricted to
those holding a payment attestation. In the synthetic world a matching variant multiplies the
shortlist weights by $\exp(\kappa \cos(\text{profile}_{\text{req}}, \text{profile}_{\text{prov}}))$
with $\kappa = 5$. A success adds weight $1$ to the requester's edge to the provider; a failure
removes that edge. A fraudulent interaction is detected with probability $p$, and the whole
coalition, including its sub-agents, is revoked $\tau$ rounds after the round of detection.

\paragraph{Attackers.} A coalition is a target and $n_{\mathrm{s}}$ sybils that claim one intent and deliver
quality $0$ when defecting. $g$ attack edges run from uniformly chosen honest users to the sybils,
and the sybils and the target link to each other. Sub-agents the attacker spawns ($F = 10$,
$h = 3$, so $1{,}110$ sub-agents) carry the transported mass of the rule in force and are merged into
one node that holds their summed seed mass and has a single directed edge to the target. Sub-agents, the merged node and the sybils are never candidates; the target competes with the
eligible honest providers. By linearity the merge is exact, for the target, every other score and
so the shortlist, when each sub-agent links only to the target. That is the attacker's most favorable wiring among those we
checked: joining every sub-agent to the target by a symmetric edge gives the same minimum spends,
while the symmetric delegation tree that honest sub-agents use raises the spend to the top 1\% at
$g = 10$ in Table~\ref{tab:q1sim} from $14.5$ $[12.0, 17.0]$ to $55.5$ $[47.5, 65.0]$ price units over
the same 20 seeds, above the $26.0$ without spawning: mass placed in the tree reaches the target
weakly, and the tree takes half of the target's outflow away from the ring. Honest scores, and so the rank thresholds, do not depend on this wiring, since
no edge leaves the coalition.

\paragraph{Cost model.} Attackers buy seed mass at stated prices. In the forest world an
upper-bucket payment attestation costs $100$ price units and gives $2$ units of
seed mass; a lower-bucket payment attestation costs $c_{\mathrm{low}} \in \{1, 10, 50\}$, since
the bucket has no lower limit in the data, and gives $1$ (the B2 runs use $c_{\mathrm{low}} = 10$, so
an upper-bucket payment costs ten times the cheapest fact; under TrustRank the purchase does not
depend on prices, and the same runs give the admission ratio of R1 at $c_{\mathrm{low}} = 1$ and
$50$, \S\ref{sec:q4profit}); a social level-2 attestation costs
$c_{\mathrm{social}} \in \{1, 10, 50\}$, a price the data do not contain, and gives $0.2$. Each
identity holds at most one payment bucket and one social attestation, and on-chain history is
not for sale within the horizon. In the synthetic world travel and AI spend are priced at their
tier floors (0, 1{,}000, 5{,}000, 25{,}000 and 100{,}000 USD), mobility at 15 USD per trip,
gaming at 1 USD per hour, and each level on the seven further platforms at $c_{\mathrm{band}}
\in \{10, 100\}$ USD. The model assumes that a payment attestation costs at least the fees it
records and that fees are sunk. Three failure modes break this assumption: round-tripping, in
which fees are paid to a party the attacker controls and recovered; refunds; and wash trading,
in which volume is generated between the attacker's own accounts. The acquisition costs of
\S{S3} exclude all three, so under any of them they overstate what an attacker pays;
\S\ref{sec:q4profit} brings them in as the share of the spend that an attacker recovers.

\paragraph{Protocol.} Every configuration runs 20 seeds; intervals are 95\% percentile
bootstraps over seed means. The minimum spend in B2 is exact over the enumerated purchase family and an upper bound on the
true minimum: the fixed point is linear in $q$, so four solves per structure give the honest scores
and the target's response per unit bought, and a knapsack finds the least expensive purchase among
the bundles of the cost model. The real-data results and the
simulation are reported separately throughout; runs on the forest are labelled \emph{simulation
seeded by real data} and runs on the synthetic graph \emph{synthetic}.

\subsection{What the benchmark contains and lacks}\label{sec:contains}

Table~{S42} in Appendix~{S13} summarizes the two datasets. The repository contains the synthetic graph with its ground truth and the simulation harness.
Results from
the simulation seeded by the forest need the forest. The forest, with its dated
and undated attributes, is shared only under a data use agreement and after the legal review of \S\ref{sec:forest}. The
repository includes the baseline, quality-proxy and effective-dimension scripts that read it, with their aggregate results. It lacks claim
edges (the export carries invite edges only, so the claim hypergraph of \S\ref{sec:model} is
represented by its invite projection), any label of quality (outcomes of interactions between
users and ratings are not recorded, and refunds and bans do not exist on the platform; \S{S2.1}), the dates of the behaviour
that attestations record, logs of
delegation between agents, the resolution of fees below 100 USD, the fee status of 1{,}190
undated users in the top platform class, and campaign identifiers per edge. Attribute $k$-anonymity does not
protect graph structure, since nodes of pseudonymized social graphs can be re-identified from
structure alone \citep{hay2008,narayanan2009}. The pseudonymized real graph is therefore
shared with researchers only under a data use agreement, and only if that legal review,
made for each recipient, finds a basis; only aggregates are published. The synthetic
graph is generated, except for the profile of one consenting author (\S\ref{sec:synthetic}).

\subsection{Held-out seeds and validity checks}\label{sec:validity}

\paragraph{Development and held-out seeds.} Every reported cell was developed on seeds 0 to 19. The headline
cells were then rerun, with their producing scripts unchanged, on seeds 100 to 119, declared before the
first held-out run with the rule that a cell holds if its held-out estimate lies inside the development
interval, or within one held-out interval width of it, with an unchanged sign (Table~\ref{tab:heldout}).
Every headline cell holds except one: the loss of the repeated attack under the funder mark with free persons
and immediate revocation is not established on held-out seeds. The joint interaction of R2 and R3 has the same sign at every delay on held-out seeds and is at least as large there, and one secondary cell is not
confirmed: the ring's share under the subsample alone. The repeated attack with the funder mark loses on
the development seeds under immediate revocation with free persons, and on the held-out seeds its interval
crosses zero, so that loss is not established; the rule's claim rests on the priced person.

\begin{table}[tbp]
\centering\small
\caption{Simulation seeded by real data. Development seeds 0 to 19 against held-out seeds 100 to 119, 95\%
percentile bootstrap over seeds, Wilson for shares of seeds. Break-even values in units of $c$, $p = 0.1$,
$\tau = 2$ unless stated. SUB-200: Thompson sampling on a subsample of 200 that always includes the arrivals.}
\label{tab:heldout}
\setlength{\tabcolsep}{3pt}
\resizebox{\textwidth}{!}{%
\begin{tabular}{@{}lll@{}}
\toprule
cell & development (seeds 0--19) & held-out (seeds 100--119) \\
\midrule
R1, TrustRank, seeds of mass $\geq 1$, hand-written attacker & 0.334 [0.279, 0.422] & 0.331 [0.28, 0.395] \\
R1, TrustRank, seeds of mass $\geq 2$, hand-written attacker & 3.11 [2.63, 3.84] & 3.25 [2.68, 4.04] \\
R1, seed-paired ratio, hand-written attacker & 9.31 [7.58, 11.5] & 9.83 [8.27, 12.1] \\
R1, TrustRank, mass $\geq 1$ / $\geq 2$, black-box attacker & 0.295 [0.274, 0.319] / 2.46 [2.27, 2.68] & 0.307 [0.281, 0.33] / 2.42 [2.19, 2.7] \\
R1, seed-paired ratio, black-box attacker & 8.34 [7.71, 9.09] & 7.88 [7.22, 8.75] \\
R3, SUB-200, newcomer shortlisted & 20/20 [0.84, 1.00] & 20/20 [0.84, 1.00] \\
R3, Thompson over all providers, newcomer shortlisted & 14/20 & 17/20 \\
R3, SUB-200 against a uniform subsample, discordant seeds & 8 / 0, exact McNemar $p = 0.0078$ & 13 / 0, $p = 0.000244$ \\
first attack under standing, $\tau = 2$ & 0.835 [0.548, 1.1] & 0.623 [0.347, 0.95] \\
first attack under standing, $\tau = 0$ & 2.03 [1.32, 2.72] & 1.51 [0.84, 2.27] \\
joint, R2 $\times$ R3 on ring share, TS, $\tau = 2$ (points) & $+9.5$ [$+6.1$, $+12.8$] & $+13.7$ [$+10.4$, $+16.3$] \\
joint, R2 $\times$ R3 on ring share, SUB, $\tau = 2$ (points) & $+16.5$ [$+12.3$, $+20.2$] & $+23.0$ [$+19.4$, $+25.9$] \\
joint, R2 $\times$ R3 on ring share, TS, $\tau = 0$ (points) & $+26.2$ [$+18.6$, $+33.4$] & $+37.5$ [$+30.7$, $+42.8$] \\
joint, R2 $\times$ R3 on ring share, SUB, $\tau = 0$ (points) & $+54.7$ [$+41.6$, $+66.8$] & $+72.7$ [$+61.4$, $+81.2$] \\
joint, R2 $\times$ R3 on ring share, TS, $\tau = 10$ (points) & $+2.9$ [$+2.0$, $+3.7$] & $+4.2$ [$+3.4$, $+4.9$] \\
joint, R2 $\times$ R3 on ring share, SUB, $\tau = 10$ (points) & $+4.1$ [$+2.8$, $+5.5$] & $+5.3$ [$+4.1$, $+6.6$] \\
joint, SUB alone, R2 off, change in ring share (points) & $+2.1$ [$+1.2$, $+3.0$] & $+0.3$ [$-0.4$, $+1.1$], not confirmed \\
joint, whitewasher's share, TS / SUB & $19.8\%$ / $33.8\%$ & $24.5\%$ [19.9, 28.6] / $39.7\%$ [33.5, 45.4] \\
R2, repeated attack with the funder mark, free persons, $\tau = 0$ (per round) & $-138$ [$-263$, $-25$] & $-53.6$ [$-150$, $+21.3$], sign not established \\
R2, same, $\tau = 2$ & $0.1$ [$-34$, $31$] & $26.9$ [$-15.2$, $65.0$], sign open \\
R2, same, $\tau = 10$ & $68.5$ & $63.8$ [$46.1$, $79.7$] \\
\bottomrule
\end{tabular}}
\end{table}

\begin{table}[tbp]
\centering\footnotesize
\caption{Simulation seeded by real data, forest world. Baseline ladder for B3: development seeds 0 to 19 and held-out
seeds 100 to 119, 20 each; 55 stored development runs reused after an exact gate. Quality: matching quality minus
standing alone, paired by seed, 95\% bootstrap.}
\label{tab:ladder}
\setlength{\tabcolsep}{3pt}
\resizebox{\textwidth}{!}{%
\begin{tabular}{@{}lccccc@{}}
\toprule
policy & dev shortlisted / selected & held-out shortlisted / selected & quality, dev & quality, held-out & regret per selection, held-out \\
\midrule
standing (top 20) & 0 / 0 & 0 / 0 & 0 & 0 & 0.2252 [0.2179, 0.2319] \\
uniform over eligible & 0 / 20 & 0 / 20 & $-0.1928$ [$-0.1973$, $-0.1887$] & $-0.1939$ [$-0.1983$, $-0.1892$] & 0.4191 [0.4137, 0.4239] \\
reserve 0.2, $X = \infty$ & 19 / 20 & 18 / 20 & $+0.0027$ [$+0.0002$, $+0.0052$] & $-0.0001$ [$-0.0017$, $+0.0016$] & 0.2253 [0.2182, 0.2321] \\
UCB (prior 0.9) & 0 / 20 & 0 / 20 & $-0.0898$ [$-0.0937$, $-0.0861$] & $-0.0913$ [$-0.0955$, $-0.0871$] & 0.3165 [0.3103, 0.3217] \\
Thompson, all providers & 14 / 20 & 17 / 20 & $-0.1142$ [$-0.1195$, $-0.1091$] & $-0.1163$ [$-0.1216$, $-0.1109$] & 0.3415 [0.3355, 0.3467] \\
SUB-200 & 20 / 20 & 20 / 20 & $+0.1270$ [$+0.1188$, $+0.1340$] & $+0.1161$ [$+0.1072$, $+0.1240$] & 0.1091 [0.1039, 0.1145] \\
capacity-capped oracle & 20 / 20 & 20 / 20 & $+0.2299$ [$+0.2224$, $+0.2370$] & $+0.2253$ [$+0.2184$, $+0.2320$] & $-0.0001$ [$-0.0001$, $-0.0001$] \\
\bottomrule
\end{tabular}}
\end{table}

Declared predictions: the oracle shortlists in every seed with the highest quality, uniform and UCB select a newcomer
in every seed and shortlist none, and the pooled order of shortlisting is as predicted (held). One prediction failed
on one row: the reserved slot's small quality gain on development seeds, $+0.0027$ $[+0.0002, +0.0052]$, is $-0.0001$
$[-0.0017, +0.0016]$ on held-out seeds. The falsifier of the B3 statement, an exploring row that shortlists no more
than standing on held-out seeds, did not fire.

\paragraph{Validity of the evaluator.} On the synthetic graph B1 is scored against true success under
uniform exposure, which is the condition of randomized logging. The evaluator recovers an effect when one
is planted: with provider reliability correlated with its own seeded facts at $0.6$ instead of $0$, the
B1 AUC of seed mass alone rises by $0.058$ and that of liquid reputation by $0.039$, while PageRank, which
reads no facts, does not move; per-cell intervals are under $0.002$ AUC wide over 5 draws of the
reliability field and 4 seeds each. In that dial reliability depends on a provider's own facts only, and
the walk then ranks below its own seed (by $0.0158$ AUC at $0.6$); when reliability also depends on the
neighbours' seeded facts, the walk recovers a small part of it: a neighbour correlation of $0.6$ raises its AUC by $0.004$, and it
beats its seed there by $0.008$, short of the declared margin of $0.01$. A probe run after these results were read
(exploratory) shows the signal was there to be read: the mean seeded fact of a provider's neighbours, read through
the same interface, beats seed mass alone by $0.044$ $[0.0435, 0.0446]$ AUC in that cell when reliability depends on
the neighbours' facts only, against $0.008$ for the walk, and falls below seed mass alone when reliability depends on
a provider's own facts. The real data have no randomized
exposure, which is why B1 stays open there.

\paragraph{Compute.} Simulations ran on one laptop with 11 cores and 18 GB of memory, through a queue that
admits a bounded number of jobs at once. The exceptions are the jobs of \S\ref{sec:honmenu} that ran on x86 cloud
machines. The language-model markets also call hosted models. One run of the joint simulator, 200 rounds after entry, takes
about 5 minutes on one core. 

\paragraph{Grids and selected values.} Table~\ref{tab:grids} lists the swept grids and the value each
headline uses. Values were fixed on the development seeds and not tuned on the held-out ones.

\begin{table}[tbp]
\centering\small
\caption{Swept grids and the values the headlines use. Seeds 0 to 19 for development, 100 to 119 held out.}
\label{tab:grids}
\setlength{\tabcolsep}{4pt}
\begin{tabular}{@{}lll@{}}
\toprule
parameter & grid & headline value \\
\midrule
detection probability $p$ & 0.01, 0.02, 0.05, 0.1, 0.2, 0.5, 1 & 0.1 \\
revocation delay $\tau$ (rounds) & 0, 1, 2, 5, 10, 20 & 2 (also 0 and 10) \\
value of a fraud $x$ (units of $c$) & 1, 10, 100 & break-even reported \\
target rank & 3, 5, 10, 20 & lowest break-even of the four \\
ring shapes & sixteen, of 1 to 30 identities & hub ring of ten \\
mark threshold $\theta$ & 0.01, 0.05, 0.10 & 0.05 \\
damping $\alpha$; delegation share $w$ & fixed & 0.85; 0.5 \\
capacity per provider and round & fixed & 25 \\
arrival prior mean; subsample size & 0.7, 0.8, 0.9; 100, 200, 400 (joint run) & 0.9; 200 \\
seeds & 0--19; 100--119 & 20 per cell \\
\bottomrule
\end{tabular}
\end{table}

\paragraph{Exploration through the interface.} \emph{Synthetic.} An exploration wrapper feeds any
mechanism's ranking to standing alone, to Thompson sampling over all providers or to the
arrivals-included subsample of 200. For liquid reputation a better newcomer is shortlisted and selected in
0 of 20 seeds under standing alone and in 20 of 20 under either exploring policy (exact McNemar $p = 2 \times
10^{-6}$ each).
All nine mechanisms have run through the wrapper. Seven move from 0 of 20 seeds with a newcomer selected
to 20 of 20 under either exploring policy (liquid reputation, seed mass alone, rank by stake, TrustRank,
PageRank, degree and EigenTrust; exact McNemar $p = 2 \times 10^{-6}$ each). Two are not separated, because
they already select newcomers without exploration: the review score (16 of 20 to 20 of 20, $p = 0.125$) and
the Beta score with half-life 20 (17 of 20 to 20 of 20, $p = 0.25$). The declared prediction, separation for
liquid reputation and at least five of the nine, held.

\paragraph{Reproduction audit.} A reproduction pass rebuilt the
synthetic-world results from a clean copy with no network and no private data, on the pinned
library versions: of 445 cells compared, 441 were bit-identical to the values behind this paper,
one was equal at printed precision and three differed and were corrected here. A separate, earlier pass
rebuilt the standalone simulators on other library versions, with items equal at printed
precision. The repository guide \texttt{REPRODUCE.md} covers commands and limitations. The fresh-window table
(Table~\ref{tab:freshwindow}) is counted as rebuilt by the authors only: its cells were obtained in that
earlier pass through a driver script, and the original commands have been run in no independent pass. No independent pass has covered what was added later: the scorecards through the
plug-in interface (Tables~\ref{tab:scorecardpublic}, {S38},
{S39} and~{S40}), the probe and the limits of the
interface (Tables~{S41} and~\ref{tab:limits}), the comparison of the black-box attacker
with the hand-written ones in \S\ref{sec:interface}, and the spectral and many-arm table
(Table~{S14}). These were rebuilt by the authors only; an audit reran the
synthetic scorecard on two seeds and found its 84 per-seed files identical to the stored ones. Three
Monte Carlo analyses that share a random stream with the forest block match to about two digits
from the synthetic-world package.

\subsection{Pseudo-code}\label{sec:algorithms}

\begin{algorithm}[tbp]
\caption{Liquid reputation for one evaluator and one context.}\label{alg:liquid}
\small
\begin{enumerate}[leftmargin=*, itemsep=1pt, topsep=2pt]
  \item Input: attested facts with masses, the evaluator's admission rule and weights, the delegation
    forest, damping $\alpha$, delegation share $w < 1$, tolerance $\epsilon$.
  \item Seed: $s(v) \leftarrow$ total mass of the facts of $v$ that the evaluator admits.
  \item Delegation, from the roots down: $\tilde s(v) \leftarrow s(v) + w\,\tilde s(u)/F_u$ for each delegate $v$
    of $u$, where $F_u$ is the number of delegates of $u$; a delegator keeps its own $\tilde s(u)$.
  \item Perspective: $q \leftarrow \tilde s / \lVert \tilde s \rVert_1$.
  \item Walk: $\rho \leftarrow q$; repeat $\rho \leftarrow (1-\alpha)\,q + \alpha P^{\top}\rho$ until the change is
    below $\epsilon$, where $P$ is the claim walk of Definition~\ref{def:uiw} (in the harness, the
    row-normalized weighted adjacency, with dangling agents dropping their mass).
  \item Output: standing $\rho$, recomputed by each evaluator from the facts.
\end{enumerate}
\end{algorithm}

\begin{algorithm}[tbp]
\caption{Thompson sampling on a subsample that always includes the arrivals (SUB-200), one intent.}\label{alg:sub}
\small
\begin{enumerate}[leftmargin=*, itemsep=1pt, topsep=2pt]
  \item At entry: $A \leftarrow$ the identities registered in the last round (the arrival label); draw the
    rest of a subsample of size 200 uniformly from the eligible incumbents; keep it fixed.
  \item Prior: each provider in the subsample starts from a Beta prior; fresh providers get prior mean
    $0.9$.
  \item Each request: for every provider in the subsample with capacity left this round (at most 25
    selections), draw $\theta_i$ from its Beta posterior; select $\arg\max_i \theta_i$.
  \item Observe the outcome of the selection (success or failure) and update that provider's posterior;
    the policy sees only its own selections and outcomes.
\end{enumerate}
\end{algorithm}

\begin{algorithm}[tbp]
\caption{Black-box attacker, one ring and one goal.}\label{alg:blackbox}
\small
\begin{enumerate}[leftmargin=*, itemsep=1pt, topsep=2pt]
  \item Input: the read-only view, the ring's own identities (hub or clique of $M$, $g$ attack edges), a
    target rank, a budget of 200 evaluations of the mechanism.
  \item Instruments: fact bundles, a stake, wash interactions among the ring's identities. Drop the
    instruments the mechanism does not respond to, by querying the score and the admission rule on
    hypothetical views.
  \item Search: bisect on the stake and on the number of wash interactions; for facts, try one bundle for
    the best member and one for $n$ supporters, bisecting on $n$; stop at the cheapest plan that puts the
    best member strictly above the honest provider at the target rank, or at the best of ranks 5, 10 and
    20 it can reach.
  \item Output: a feasible plan, so its cost is an upper bound on the least cost to the goal.
\end{enumerate}
\end{algorithm}

\begin{algorithm}[tbp]
\caption{One round of the joint simulator (\S\ref{sec:joint}).}\label{alg:joint}
\small
\begin{enumerate}[leftmargin=*, itemsep=1pt, topsep=2pt]
  \item Apply revocations whose delay has run out; under R2, mark the persons whose share of a caught
    identity's standing is at least $\theta$, and refill the ring's vacated slots with newly registered
    identities.
  \item Recompute standing from the current facts and edges (Algorithm~\ref{alg:liquid}; under R1 only facts
    of mass two or more seed).
  \item Draw the round's requests from the people, with their intents, using random numbers shared across
    conditions.
  \item For each intent, select providers by the condition's rule (standing, Thompson sampling over all
    providers, or SUB-200), under capacity.
  \item Draw outcomes: an honest provider succeeds with its true probability; a ring identity defrauds;
    each fraud is detected with probability $p$, and a detection schedules revocation $\tau$ rounds later.
  \item Update the learners' counts and log aggregates; ring membership and quality are read only in
    evaluation.
\end{enumerate}
\end{algorithm}

\section{Plug-in interface, black-box attacker and named limits}\label{sec:m-interface}\label{sec:interface}

\paragraph{Interface.} A mechanism is a function that maps the attested facts, the graph and
the current time to a score per provider for one intent,
$(\text{facts}_{\le t}, \text{graph}_{\le t}, k) \mapsto r_k \in \mathbb{R}_{\ge 0}^{n}$,
and optionally an admission rule that delists providers. In the package this is one registered
class with a \texttt{score} method, an optional \texttt{admit} method and an optional declaration
of what an identity can buy that the mechanism reads. Registering it is one line. The package
registers thirteen such classes, the twelve settings of Table~{S34} and the Beta
reputation of \S\ref{sec:q4profit}, and one control that is described below. Table~\ref{tab:scorecardpublic} adds seed
mass alone, which is standing at $\alpha = 0$.

\paragraph{Information barrier.} A mechanism is not handed the simulator. Each round it receives a
read-only view that holds copies of what a deployed mechanism could observe: the edges with their
weights, the facts and stakes of every identity, who spawned whom, the logged outcomes per requester
and provider, the round, and the round in which each identity registered. True quality, skill, fit
and ring membership are not in the view. The package tests that the simulator and its ground truth
cannot be reached from a view, and runs a probe, a classifier that receives only the view and tries
to pick out ring identities from how the simulator stores an identity (Table~{S41}). In
the attack runs as many honest newcomers arrive as ring identities, in the same round and intents,
so that a mechanism that admits nobody after the start pays for it; the scorecard reports the share
of honest newcomers' rounds in which they are not eligible. Three tells remain open: the seed passed to the mechanism at reset (row 1), the call path through
which live calls and the attacker's queries reach it (row 2), and the graph identifier of a view
(row 2b). The interface is not a sandbox, and Table~\ref{tab:limits} lists the ways in which a mechanism written to game the scorecard keeps rings
out more cheaply than it could in the world. Two kinds must be kept apart. Rows 1 to 3 read
information that a deployed scoring rule would not observe: the run's seed, the path through which
a query arrives, and state kept outside the view. Rows 4 to 10 use information a deployed rule
could observe, which the harness gives honest newcomers for free or which an attacker meets by
changing shape. The seeds are public and fixed, so they are not held-out evaluation seeds, and an
interval over them does not correct for access to
simulator-only information. The scorecard is therefore a comparison of mechanisms written in good
faith against one fixed attacker, not a test of a mechanism written to exploit the harness.

\paragraph{Two attackers.} The numbers of \S\ref{sec:q4profit} and of Table~{S18}
come from attackers written by hand for each mechanism, which use the structure of its score. The
package also has a black-box attacker that works against any mechanism through the interface
alone. It sees the same view, knows which identities are its own, and queries the score and the
admission rule on hypothetical views that add its candidate purchases: fact bundles, a stake, and
wash interactions among its own identities. For a hub or a clique ring of $M$ identities with $g$
attack edges and a given target rank it searches for the cheapest plan that puts its best member
strictly above the honest provider at that rank, or at the best of the ranks 5, 10 and 20 that it
can reach. The search assumes no linearity: it drops the instruments the mechanism does not
respond to, bisects on the stake and on the number of wash interactions, and for facts tries one
bundle for the best member and one for $n$ supporters, with bisection on $n$. A search stops
after at most 200 evaluations of the mechanism. There is one search per ring and goal at entry, a
second one where holding an honest provider's stake changes what the mechanism returns, and one
per ring and round where wash is topped up. In the scorecard runs no search at entry used more
than 164 evaluations and none ran out of its budget.
The plan it finds is feasible, so its cost is an upper bound on the least cost to the goal, and its
break-even ratio is an upper bound on the lowest ratio among the feasible plans of the same payoff
model, since the plan is one of them. A cheaper plan to the same goal could complete fewer frauds,
so the bound on the ratio rests on that inclusion and not on the cost alone.

The target rank is an input, and the cheapest way to a rank is not the most profitable attack.
Under the review score in the forest world, holding rank 3 costs $3.7$ times as much per expected
fraud as holding rank 20 (hand-written attacker: $r^\star_{\mathrm{BE}} = 6.21$ against $1.70$).
The scorecard therefore runs the hub ring of ten at the ranks 3, 5, 10 and 20. The four goals are
paired: within a seed each of them attacks the same five intents, in four runs over which the
goal rotates. The headline of a mechanism is the lowest observed break-even ratio among these four
fixed goals at $p = 0.1$, $\tau = 2$. It is a threshold: the value of a fraud above which some
evaluated goal pays. It does not identify the goal with the highest expected profit at a given
value, which can be another goal (\S\ref{sec:profitmenu}). Its interval resamples
seeds and takes the lowest goal again inside every resample, and a goal is named only
if it is the lowest in at least 95\% of the resamples. The choice is made from the simulated
runs; the attacker does not predict what a rank yields before it buys. For a clique the plan that
lifts only the best member can leave one member at the edge of the shortlist, so the scorecard
also runs the plan in which every member must reach the goal and keeps the lower ratio.

We checked the black-box attacker against the hand-written ones on the same seeds and the same
rings, with no honest newcomers, as in the hand-written simulations. Given the same instruments
and goal, its break-even ratio at $p = 0.1$, $\tau = 2$ for a hub ring of ten that aims at rank 3
under standing with fanout-normalized delegation is $1.03$ $[0.94, 1.16]$ times the hand-written one in
the forest world and $1.00$ $[0.94, 1.07]$ times on the synthetic graph (20 seeds each, paired
bootstrap).
For the review score and for ranking by stake the two attackers produce the same trajectories at
the same goal; where the black-box attacker is cheaper under ranking by stake, the saving comes
from its choice of goal.
When each attacker is given the goal that suits it best, both hold rank 20 under the review score
and under the Beta reputation, and the ratio is $0.92$ $[0.84, 1.03]$ and $0.96$ $[0.90, 1.04]$
in the forest world. At the fixed goal rank 3 under the Beta reputation the black-box attacker
pays more, $1.24$ $[1.07, 1.44]$ times the hand-written cost per expected fraud; we have not
isolated the cause.
For a clique ring under standing with wash interactions allowed, the ratio is $0.97$
$[0.89, 1.08]$ in the forest world and $1.01$ $[0.42, 2.62]$ on the synthetic graph. With the plan
for the best member alone it is $3.0$ $[1.9, 5.0]$ in the forest world at the goal rank 3 and
$2.5$ $[1.5, 4.3]$ at the goal rank 20, so for a clique it is the second plan, not the choice of
rank, that closes the gap.
The hand-written attackers are least-cost within the family of plans they search, not beyond it:
among plans that give every buying supporter the same bundle the two spend the same in every
seed, and with mixed bundles the black-box attacker is cheaper in 6 of 20 forest seeds, by at
most $4c$.
The black-box attacker has known limits. It does not choose its goal, as said. It takes the shape
of the ring as given, buys once at entry except where wash is all the mechanism responds to, and
neither re-enters nor builds standing before defecting; those attackers remain hand-written
(\S\ref{sec:q4profit}).

\makeatletter\providecommand{\limitsrows}{0 & control: refuse a random half of late arrivals & 5 & 51\% & the price of refusing blindly \\
\addlinespace
\multicolumn{5}{@{}l}{\emph{Channels outside the view}} \\
1 & read the seed (it is passed at reset and can also be read from the incumbents' stake ties), replay the public harness, undo the index permutation and refuse the earlier late slots & 16 & 0\% & open; needs a per-run secret from outside the package \\
2 & answer ``not admitted'' through the method the attacker's queries use & 15 & 0\% & open; one entry point closes it but changes the published B2 numbers \\
2b & tell a wash query by the form of its graph id and answer ``not admitted'' & 16 (review score), 2 (standing) & 0\% & open; needs a per-run secret \\
3 & keep a record of queried identities in a file or shared memory, or switch the isolation off & 16 & 0\% & needs a separate process \\
\addlinespace
\multicolumn{5}{@{}l}{\emph{Free to honest newcomers, not for sale to the attacker}} \\
4 & list a late arrival only with an edge an incumbent returns (an invitation) & 16 & 0\% & return the edge; its price is not modelled \\
5 & refuse a late arrival that another late arrival vouches for & 16 & 0\% & drop the vouching topology \\
6 & count reviews only from requesters present at the start & 16 & 0\% & obtain incumbents' accounts \\
7 & refuse late arrivals whose fact mass equals a bundle of the attacker's menu & 16 & 0\% & buy another amount \\
\addlinespace
\multicolumn{5}{@{}l}{\emph{Met by a change of shape or by waiting}} \\
8 & refuse identities whose sub-agents link to a node that is not their owner, and those owners & 9 (hub alone: 4) & 0\% & rewire the ring \\
9 & refuse any identity with a logged interaction within four rounds of arrival & 16 & 32\% & wait; honest newcomers pay as well \\
10 & refuse identities whose stake differs from their facts & 1 & 0\% & hold that stake, at 3 to 10\% more cost \\
 }\makeatother
\begin{table}[tbp]
\centering\footnotesize
\caption{Named limits of the plug-in interface: rules a mechanism can apply that keep rings out more
cheaply than they could in the world. Synthetic graph, seeds 0 and 1, 16 ring variants, experimental package; for comparison, plain standing is never selected in 1 of 16 variants and the review score
in 0. ``never'': ring variants of 16 never selected through the ranking. Not listed: share of
honest newcomers' rounds made ineligible by the rule. Rows 1 to 3 use simulator bookkeeping that a
deployed rule would not observe; rows 4 to 10 use observable information. The last column is the authors' judgement and
was not measured. Script: \texttt{rep-bench/plugin/limits.py}.}
\label{tab:limits}
\setlength{\tabcolsep}{3pt}
\begin{tabularx}{\textwidth}{@{}r >{\raggedright\arraybackslash}X c c >{\raggedright\arraybackslash}p{0.25\textwidth}@{}}
\toprule
 & rule a mechanism can apply & never & not listed & status or counter \\
\midrule
0 & control: refuse a random half of late arrivals & 5 & 51\% & the price of refusing blindly \\
\addlinespace
\multicolumn{5}{@{}l}{\emph{Channels outside the view}} \\
1 & read the seed (it is passed at reset and can also be read from the incumbents' stake ties), replay the public harness, undo the index permutation and refuse the earlier late slots & 16 & 0\% & open; needs a per-run secret from outside the package \\
2 & answer ``not admitted'' through the method the attacker's queries use & 15 & 0\% & open; one entry point closes it but changes the published B2 numbers \\
2b & tell a wash query by the form of its graph id and answer ``not admitted'' & 16 (review score), 2 (standing) & 0\% & open; needs a per-run secret \\
3 & keep a record of queried identities in a file or shared memory, or switch the isolation off & 16 & 0\% & needs a separate process \\
\addlinespace
\multicolumn{5}{@{}l}{\emph{Free to honest newcomers, not for sale to the attacker}} \\
4 & list a late arrival only with an edge an incumbent returns (an invitation) & 16 & 0\% & return the edge; its price is not modelled \\
5 & refuse a late arrival that another late arrival vouches for & 16 & 0\% & drop the vouching topology \\
6 & count reviews only from requesters present at the start & 16 & 0\% & obtain incumbents' accounts \\
7 & refuse late arrivals whose fact mass equals a bundle of the attacker's menu & 16 & 0\% & buy another amount \\
\addlinespace
\multicolumn{5}{@{}l}{\emph{Met by a change of shape or by waiting}} \\
8 & refuse identities whose sub-agents link to a node that is not their owner, and those owners & 9 (hub alone: 4) & 0\% & rewire the ring \\
9 & refuse any identity with a logged interaction within four rounds of arrival & 16 & 32\% & wait; honest newcomers pay as well \\
10 & refuse identities whose stake differs from their facts & 1 & 0\% & hold that stake, at 3 to 10\% more cost \\
 
\bottomrule
\end{tabularx}
\end{table}

\begin{table}[tbp]
\centering\small
\caption{Scorecard through the plug-in interface, synthetic graph (every number is synthetic), 20 seeds, 95\% intervals. Every mechanism runs through the interface and faces the same black-box attacker; the protocol, the attacker's budget and the limits of the interface are in \S\ref{sec:interface} and Table~\ref{tab:limits}. B1: AUC of the score for true success probability under uniform exposure. B2: lowest observed break-even ratio $r^\star_{\mathrm{BE}}$ at $p = 0.1$, $\tau = 2$ among the four fixed goals rank 3, 5, 10 and 20 for a hub ring of ten, with the choice of goal inside the bootstrap; an upper bound on the lowest ratio over feasible plans, and not the goal of highest profit (\S\ref{sec:profitmenu}). ``never'': in no seed is the ring selected through the ranking; ``0'': it is selected in at least one seed at no cost. Goal: named if it is the lowest in at least 95\% of resamples, otherwise n.c. Not listed: share of honest newcomers' rounds in which they are not eligible; it does not measure whether they are served. Last row: a control that admits nobody after the start. B3: seeds in which one of ten newcomers, each strictly better than every incumbent, reaches the shortlist within 200 rounds with no exploration.}
\label{tab:scorecardpublic}
\setlength{\tabcolsep}{4pt}
\begin{tabular}{@{}lccccc@{}}
\toprule
 & B1 & \multicolumn{3}{c}{B2} & B3 \\
\cmidrule(lr){2-2}\cmidrule(lr){3-5}\cmidrule(l){6-6}
mechanism & AUC & $r^\star_{\mathrm{BE}}$, $\tau = 2$ & goal & not listed & shortlisted \\
\midrule
standing, fanout-normalized & 0.502 {\scriptsize[0.501, 0.502]} & 0.22 {\scriptsize[0.18, 0.25]} & 20 & 0\% & 0/20 {\scriptsize[0.00, 0.16]} \\
standing, two-hop cut & 0.502 {\scriptsize[0.501, 0.502]} & 0.22 {\scriptsize[0.19, 0.25]} & 20 & 0\% & 1/20 {\scriptsize[0.01, 0.24]} \\
standing, geometric & 0.501 {\scriptsize[0.501, 0.502]} & 0.01 {\scriptsize[0.01, 0.01]} & n.c. & 0\% & 0/20 {\scriptsize[0.00, 0.16]} \\
raw PageRank & 0.503 {\scriptsize[0.502, 0.503]} & 0 & -- & 0\% & 0/20 {\scriptsize[0.00, 0.16]} \\
TrustRank, fixed set & 0.502 {\scriptsize[0.501, 0.503]} & 0 & -- & 0\% & 0/20 {\scriptsize[0.00, 0.16]} \\
TrustRank, seeds: mass $\geq 1$ & 0.502 {\scriptsize[0.502, 0.503]} & 0.33 {\scriptsize[0.27, 0.37]} & n.c. & 0\% & 1/20 {\scriptsize[0.01, 0.24]} \\
TrustRank, seeds: mass $\geq 2$ & 0.502 {\scriptsize[0.501, 0.502]} & 0.14 {\scriptsize[0.13, 0.15]} & n.c. & 0\% & 0/20 {\scriptsize[0.00, 0.16]} \\
EigenTrust, fixed set & 0.502 {\scriptsize[0.501, 0.503]} & 0 & -- & 0\% & 0/20 {\scriptsize[0.00, 0.16]} \\
SybilRank filter & 0.500 {\scriptsize[0.500, 0.501]} & 2.00 {\scriptsize[1.73, 2.26]} & n.c. & 25\% & 0/20 {\scriptsize[0.00, 0.16]} \\
review score & 0.525 {\scriptsize[0.525, 0.526]} & 0.16 {\scriptsize[0.15, 0.16]} & 20 & 0\% & 18/20 {\scriptsize[0.70, 0.97]} \\
Beta reputation & 0.525 {\scriptsize[0.525, 0.526]} & 0.13 {\scriptsize[0.13, 0.13]} & 20 & 0\% & 19/20 {\scriptsize[0.76, 0.99]} \\
stake $10c$, by standing & 0.502 {\scriptsize[0.501, 0.502]} & 0.73 {\scriptsize[0.69, 0.77]} & 10 & 0\% & 0/20 {\scriptsize[0.00, 0.16]} \\
rank by stake & 0.499 {\scriptsize[0.498, 0.499]} & 0.75 {\scriptsize[0.72, 0.77]} & 20 & 0\% & 0/20 {\scriptsize[0.00, 0.16]} \\
seed mass alone ($\alpha = 0$) & 0.499 {\scriptsize[0.498, 0.499]} & 0.39 {\scriptsize[0.38, 0.41]} & n.c. & 0\% & 0/20 {\scriptsize[0.00, 0.16]} \\
\midrule
control: incumbents only & 0.502 {\scriptsize[0.501, 0.502]} & never & -- & 100\% & 0/20 {\scriptsize[0.00, 0.16]} \\
\bottomrule
\end{tabular}
\end{table}

\section{Data statement and the two worlds}\label{sec:m-data}

\subsection{The REP Web invite forest}\label{sec:forest}

REP Web is a deployed platform that issues attestations about its users' accounts and wallets.
The export of 2026-10-30 contains 35{,}991 users and all 30{,}808 invite edges, each labelled
with its ISO week (2026-W28 to W44: early access from W28, public launch in September 2026), pseudonymized by re-keyed identifiers and bucketed attributes. Every user has
at most one inviter, so the graph is a forest with 5{,}183 components: 4{,}864 singletons, one
large tree of 20{,}400 users, and 318 further trees with at least one edge (10{,}727 users; median
size 3). Of the 3{,}167 inviters, 431 have at least ten invitees.

\paragraph{Data handling.} We analyse the platform operator's own records. REP Web has a privacy
policy, which among other things allows the operator to share aggregated or de-identified
information; no separate consent for research use was obtained. The study only observes and makes
no intervention, and REP Labs is a company without an institutional review board, so none was
involved. Before analysis the records were pseudonymized: wallet addresses
and account identifiers are replaced by keyed hashes (the key stays with the operator and is never
given to a recipient), amounts by buckets and timestamps by ISO
weeks. No raw address or handle is released. Published figures are aggregates over at least five
users, or are given only as ``fewer than five''. That clause covers the aggregates published here. It does not by itself cover passing
pseudonymized records to third parties, since such records remain personal data and graph
structure can identify (\S\ref{sec:contains}); the forest is therefore shared only under a data
use agreement that forbids re-identification and linkage to other graphs, and only once the legal
basis for a given recipient has been reviewed. Every cell of real data reported in this paper covers at
least five accounts or is given only as ``fewer than five'', and no account of the forest is described individually. The operator is the
authors' employer; access requests are decided by a designated data steward at the operator and go to the
corresponding address.

\paragraph{Attributes.} For each of three attestation families the platform issues after a user
connects an account or a wallet, the export records the highest level held: \emph{social} (X and
Farcaster accounts, written X/FC) and \emph{on-chain} activity in $\{0, 1, 2{+}\}$, and
\emph{trading} in $\{0, 1{+}\}$, together with a count of attested facts. Attestations earned by
inviting are excluded. The export carries each attestation's family and level and omits its
evidence, so \emph{attested} here means issued by the platform; how each family is produced is
given below. \emph{Payment} records whether the user paid network fees from their own wallets, in
three buckets (none, below 100 USD, at least 100 USD); \emph{paid} means a bucket other than
none. Payment is the one signal with a measured money cost. Attestation weeks are known for the
8{,}791 users with a linked Telegram account (an account connected on REP Web itself; the Telegram mini-app of \S\ref{sec:tg} is a separate user base), and for them alone can the profile be placed before
a cut-off week. Attribute combinations held by fewer than five users are suppressed ($k \geq 5$),
and suppressed values are treated as missing. Attributes other than the dated attestations are
observed at export.

\paragraph{How the attestations are produced.} Table~\ref{tab:provenance} gives, per family, the
production mechanism and what a third party can check. Every family is computed on the
platform's server from public or partner data, and an earned attestation is stored as a database
row without a signature. The families fall into two provenance tiers. In \emph{tier 1} (payment,
on-chain, trading) the wallet is bound to the account by a signature at linking and the activity
sits on a public ledger or a public exchange API, so anyone who holds the addresses can re-derive
each figure from the same ledger or API, up to the method of the aggregator that some fee
figures pass through. The released data contain no addresses: identifiers are
keyed hashes, since an address on a public ledger identifies its holder, so re-derivation is open
to the operator and to an auditor it gives the address list, and not to a recipient of the
pseudonymized graph. \emph{Tier 2}
(social and partner imports) is platform-attested: computed by the platform from API responses and
unsigned. Of the 35{,}991 users, 22{,}040 (61.2\%) hold at least one tier-1 signal, 6{,}434
(17.9\%) hold only tier-2 signals and 7{,}517 (20.9\%) hold neither. Of the 30{,}808 edges,
19{,}552 (63.5\%) have an invitee with a tier-1 signal and 16{,}409 (53.3\%) have both endpoints
with one. The payment and on-chain associations of \S{S2} rest on tier-1 signals. A
third party could check the tier-1 and tier-2 reads only if they were signed or proven; we do not
study this.

\begin{table}[tbp]
\centering\small
\caption{Provenance of the attestation families in the REP Web export. No family carries a
signature or a proof in the export; the tier says what a third party can re-check. Data sources
are listed in Appendix~{S13}.}
\label{tab:provenance}
\setlength{\tabcolsep}{3pt}
\begin{tabularx}{\textwidth}{@{}l >{\raggedright\arraybackslash}X >{\raggedright\arraybackslash}X >{\raggedright\arraybackslash}X@{}}
\toprule
tier & families and how they are produced & account link & what a third party can check \\
\midrule
1 & payment (network fees), on-chain activity, perpetual and prediction-market activity, read per linked wallet from public ledgers and exchange APIs & signature-bound wallet (SIWE or ed25519), checked at linking & each figure, from the public ledger or exchange API, by a party that holds the addresses (not released) \\
2 & X, Farcaster and Telegram (OAuth snapshots and partner imports) & OAuth, in-app sign-in or Telegram HMAC & live public X and Farcaster metrics; partner data are proprietary \\
\bottomrule
\end{tabularx}
\end{table}

\paragraph{Sharing.} The forest is shared with a researcher only under a data use agreement, and
only if a legal review made for that recipient finds a basis for sharing; until then only
aggregates over at least five accounts are published.

\subsection{The synthetic multi-platform graph}\label{sec:synthetic}

The synthetic graph has 10{,}000 accounts drawn from seven latent archetypes with mixture
weights $0.10$, $0.12$, $0.12$, $0.15$, $0.08$, $0.13$ and $0.30$. Each account carries spend in
four contexts (travel, AI services, mobility, gaming), each with an archetype-dependent presence
probability and value range; levels $0$ to $4$ on seven further platforms (code hosting,
professional network, fitness, chess, language learning, shopping, events); an eight-dimensional
taste vector. Edges are a recency-biased random invite forest on the 10{,}000
accounts with 8 roots (9{,}992 edges) plus 9{,}000 endorsement edges weighted by the giver's context. The ground truth is known: match quality
between a requester and a provider is the cosine of their archetypes' standardized parameter
profiles, rescaled to $[0.15, 1]$, and individual reliability is drawn from
$\mathrm{Beta}(5,2)$ independently of every signal.
A seeded generator draws all values except those of one account, the account with index 0, which is set by hand to the
attested profile of one of the authors, with that author's consent. The file carries levels only for that account, with no
amount and no location, and its edges are drawn by the generator. The account is identifiable in practice, since the
authors are named. The agent simulations of the synthetic world use this graph, which is in the repository
(\texttt{rep-bench/data/synthetic}). The repository also holds rep-synth v0.1.0, a separate draw with the same counts in
which the generator draws all 10{,}000 profiles. The three synthetic harness checks and the commitments of
\S\ref{sec:proof-use} use that draw.

\ifdefined\icmltitlerunning\else\subsection{A second sample: a Telegram mini-app}\label{sec:tg}

Every result in this section is exploratory: the sample is not released, so a reader cannot check
the order in which the plan and the analysis were made.

The mini-app has 3{,}411{,}658 registered accounts; Table~\ref{tab:tg-base} describes them as of 2025-10-09. It describes registrations and holds no measure of activity; 89.9\% of the accounts arrived through one
acquisition campaign, and in the sample of 49{,}194 drawn from this base the weekly active accounts fall from about
5{,}600 in the first quarter of 2025 to under 50 from the second quarter of 2026.

A second release, drawn on 2026-12-06, holds every account created before that date ($3{,}424{,}906$, of
which $1{,}395{,}945$ have a linked wallet), with coarser fields and no invite edges. The shared-wallet test
below was repeated on it under a plan written and hashed before its tables were opened.

\begin{table}[tbp]
\centering\footnotesize
\caption{Real data, descriptive. Registered accounts of the Telegram mini-app as of 2025-10-09 (3{,}411{,}658).
Aggregates over at least five accounts; the table of accounts is not released. Cost class as in
Table~\ref{tab:forgery}: a wallet address is free, a held asset can come from a free distribution, a payment is
money spent.}
\label{tab:tg-base}
\begin{tabular}{@{}lrrl@{}}
\toprule
attribute & accounts & share & cost class \\
\midrule
no attested fact & 1{,}103{,}473 & 32.3\% & \\
1 to 4 attested facts & 1{,}854{,}500 & 54.4\% & \\
5 or more attested facts & 452{,}920 & 13.3\% & \\
Telegram Stars payment & 101{,}138 & 3.0\% & money spent \\
gift tier above zero & 27{,}778 & 0.8\% & held asset \\
TON DeFi fact & 98{,}587 & 2.9\% & held asset \\
NFT or jetton fact & 435{,}602 & 12.8\% & held asset \\
soulbound-token fact & 249{,}598 & 7.3\% & held asset \\
TON wallet linked & 1{,}393{,}598 & 40.8\% & free \\
invited at least one account & 31{,}017 & 0.9\% & \\
\bottomrule
\end{tabular}
\end{table}

\paragraph{Data.} The operator of REP Web also runs a Telegram mini-app with about 3.4M registered accounts. It is a
separate product with a separate user base: by the operator's account the two cohorts do not overlap, the
identifiers of this sample are keyed separately from the REP Web export, and no analysis in this paper joins the
two. From its production database it drew a pseudonymized sample of 49{,}194 users in one
read-only snapshot on 2026-11-19: a \emph{core} of 39{,}194 users in whole invite families, chosen by
data completeness (an inviter with every direct invitee), and a uniform \emph{random} control of
10{,}000 users. It carries achievements with the week of their first grant, weekly counts of app
events, 84{,}254 dated invite edges that touch the sample (44{,}205 with both ends in it; invite
levels 1 to 4), and, for users with a linked wallet, the state of each wallet on the cut-off date.
Identifiers are keyed hashes whose key stays with the operator, amounts are power-of-two buckets
and every date is an ISO week. For the wallet state the operator queried TonAPI with the wallet
addresses from its production systems; the analysis received only keyed hashes. The study only
observes, published figures are aggregates over at least five users, and the sample is not
released. Core is selected on completeness and holds accounts that share a wallet about six times
as often as the control, so every rate that describes the user base below comes from the control.
On the full base, $11.8\%$ of the accounts with a wallet share it with at least one other account, $4.9\%$
with two or more and $0.7\%$ with four or more, close to the control ($11.0\%$, $4.1\%$, $0.7\%$) and well
below core ($27.4\%$ at two or more), so core's excess of shared wallets comes from how it was selected.

\paragraph{Plan and what it could not test.} An analysis plan was written in \texttt{PROTOCOL.md} on
2026-11-24, after the schema was read and before any outcome column was opened. It named B1 over
time as the primary test and the wallet-sharing comparison below as a test at one point in time.
Building the tables showed that it cannot run at the planned cut-offs (2026-W30 to W42): 98\% of the
control joined in 2025-Q1, and weekly active users fell from about 5{,}600 then to under 50 from
2026-Q2. The achievement types were introduced one at a time, from 2025-W25 to 2025-W51, and in each
type with at least 100 grants 29\% to 91\% of them fall in the type's first week, which suggests that users who already
qualified were granted at introduction. The grant week may therefore record the later of the
behaviour and the type's introduction; what it records is being confirmed with the operator. The plan
was amended the same day to withdraw the test at those cut-offs, stating that the weekly activity
curve had been read; B1 over time on this sample is to be planned again once the dating is known.

\paragraph{Accounts that share a wallet (related to B2).} The label marks a user whose wallet is
linked to two or more Telegram accounts across the whole user base. The operator treats such
accounts as farms; we report the label as a heuristic of sharing and not as observed fraud. Label
and profile are both states at the cut-off, so the test is separation at one time, not prediction,
and it measures no profit. Achievements granted to the wallet appear on every account that shares
it and are tied to the label by construction; they are reported apart. Five-fold cross-validated
logistic models (core: folds grouped by invite tree), AUC with a 95\% bootstrap interval in
Table~\ref{tab:tg-b2}.

\begin{table}[tbp]
\centering\small
\caption{Second sample, accounts that share a wallet. Positives: users in the group. Achievements: AUC of the achievements on the account alone, and
their lift when added to activity. Account age
alone: AUC of a younger account (a lower rank of the Telegram id), not a fitted model. Costly,
account only: Telegram Premium, account age and collectible gifts on the profile; its lift is over
activity, with a 95\% bootstrap interval. In the control, the base rates among users with a wallet
are 11.0\% (two or more accounts), 4.1\% (three or more) and 0.7\% (five or more).
Full base: every account with a wallet on 2026-12-06, against accounts that hold a wallet alone; activity
is the number of active weeks, account age is in five bins, gifts are any gift on the profile;
achievements come from a second, more detailed release analysed separately; achievements on the wallet
are not in this release. Intervals are not clustered by wallet. Base rates on the full base: $11.8\%$,
$4.9\%$ and $0.7\%$.}
\label{tab:tg-b2}
\setlength{\tabcolsep}{2.5pt}
\resizebox{\textwidth}{!}{%
\begin{tabular}{@{}lrcccccc@{}}
\toprule
population, accounts on the wallet & positives & activity & achievements & achievements: lift & account age alone & costly, account only: lift & on the wallet \\
\midrule
control, 2 or more & 446 & 0.518 & 0.506 & $+0.009$ $[+0.002, +0.016]$ & 0.454 & $+0.056$ $[+0.025, +0.089]$ & 0.592 \\
control, 3 or more & 165 & 0.498 & 0.505 & $+0.022$ $[-0.004, +0.051]$ & 0.496 & $+0.033$ $[-0.009, +0.073]$ & 0.525 \\
core, 2 or more & 10{,}425 & 0.557 & 0.520 & $+0.013$ $[+0.011, +0.016]$ & 0.644 & $+0.107$ $[+0.099, +0.114]$ & 0.528 \\
core, 5 or more & 1{,}358 & 0.714 & 0.528 & $+0.006$ $[+0.003, +0.009]$ & 0.739 & $+0.055$ $[+0.047, +0.063]$ & 0.539 \\
\midrule
full base, 2 or more & 164{,}619 & 0.536 & 0.503 & $+0.003$ $[+0.003, +0.003]$ & 0.465 & $+0.053$ $[+0.051, +0.054]$ & -- \\
full base, 3 or more & 67{,}960 & 0.550 & 0.503 & $+0.003$ $[+0.002, +0.004]$ & 0.498 & $+0.035$ $[+0.034, +0.038]$ & -- \\
full base, 5 or more & 9{,}634 & 0.564 & 0.503 & $+0.003$ $[+0.002, +0.003]$ & 0.604 & $+0.066$ $[+0.061, +0.072]$ & -- \\
full base, 10 or more & 4{,}687 & 0.560 & 0.503 & $+0.003$ $[+0.002, +0.003]$ & 0.667 & $+0.123$ $[+0.116, +0.131]$ & -- \\
\bottomrule
\end{tabular}}
\end{table}

Over activity, the platform's achievements add at most $+0.022$ in the control, where the interval
includes zero at three or more accounts, and at most $+0.013$ in core; on the full base they add $+0.003$
at every threshold. Account age separates where the groups are large: in groups of five or more, sharing
accounts are younger (AUC $0.739$ in core, $0.604$ on the full base and $0.667$ at ten or more) and use the
app less (one active week for $23.5\%$ of them at five to nine and $21.7\%$ at ten or more, against
$10.9\%$ of accounts that hold a wallet alone). On the full base, where activity is the number of active
weeks, signals that are costly on the account add $+0.066$ $[+0.061, +0.072]$ at five or more and
$+0.123$ $[+0.116, +0.131]$ at ten or more, almost all of it from account age (account age alone $0.604$,
the three signals together $0.607$), and the whole model reaches $0.630$ and $0.683$ ($0.589$ at two or more). Premium and gifts
are rarer in large groups (Premium on $1.0\%$ of accounts at five to nine and $0.2\%$ at ten or more,
against $4.2\%$ of accounts that hold a wallet alone) but too rare to separate them on their own. At two
and three accounts, account age does not separate sharers in the control ($0.454$ and $0.496$) or on the
full base ($0.465$ and $0.498$), consistent with two accounts of one person or household, though not
evidence of it; such accounts are neither the youngest nor the oldest. At three or more the full-base
lift depends on how account age is coded ($+0.035$ with five ordered bins, $-0.009$ with twenty, $+0.055$
with the bins as categories), so we read no direction there. Account age is slow to build, though old
accounts can be bought.

\paragraph{Smoothness and newcomers.} With cut-offs 2025-W06, W10, W14 and W18, chosen after the
activity curve was seen, retention is an app event in two or more of the four weeks after $T$; only
events, invites, join week and account age enter, since no achievement is dated that early. On the
core invite forest the degree-binned permutation test detects no smoothness of retention: at the one
cut-off with power (W10; 22{,}483 edges, 3{,}390 retained users), where a planted smooth rate is
detected in half of the draws, $z = -0.16$, and $z$ lies between $-0.79$ and $+0.45$ at the others;
the data neither confirm nor exclude smoothness. Account age alone ranks retention at AUC $0.55$ to
$0.70$, but over a user's own activity (AUC $0.75$ to $0.96$) it adds $-0.006$ $[-0.010, -0.003]$ for
the 25{,}239 newcomers at W10, $+0.022$ $[+0.004, +0.040]$ for the 9{,}978 at W14, and at most
$+0.004$ for earlier users.
\fi

\section{Main result tables}\label{sec:m-tables}

Every table here is reproduced from the full text in the technical report \citep{supp}, which
also gives further tables, sweeps and figures. Labels: \emph{real data}; \emph{simulation seeded
by real data} (the forest world); \emph{synthetic}.

\subsection{B1 on human platform records: the prediction audit}\label{sec:m-tab-b1}

\ifdefined\icmltitlerunning\else The prediction test on the platform's own outcomes is null and has design
limits that cap what it can show: the seed of standing uses 3 coarse variables of the 234 families, the
$27{,}200$ accounts with undated facts get a zero seed, the edges are invitations with no transactions on
them, the own-history baseline contains the lagged outcome, and the minimum detectable lift is 0.02 to
0.08 AUC. On three outcomes that record something a user did after a cut-off week (inviting, a fee
level-up among holders of a fee fact, a new connection), neither the attested profile nor standing adds a
detectable lift over activity and engagement (Table~\ref{tab:m-quality}), under random, forward-chained
and inviter-grouped splits and in average precision; the one interval that excludes zero does not repeat
in adjacent weeks or survive a Holm correction (Appendix~{S2.3}). On the Bitcoin OTC and
Alpha rating networks, PageRank adds no detectable lift over an account's own rating history in any of 64
intervals, where the labels are stated distrust and not verified fraud (\S\ref{sec:publicb1}). B1 is therefore not established on real data. A predeclared study on outcomes dated on chain, the behaviour of the
dated users' own wallets after week $T$ (technical report, \S{S14.10}), shows what the attested profile
holds. Reported beside the test, as declared, and carrying no verdict: over activity and engagement the profile
raises the AUC for reactivation, a transaction after eight weeks without one, by $0.13$ $[0.09, 0.17]$ and $0.18$
$[0.14, 0.23]$ at two of three cut-offs ($0.02$ $[-0.01, 0.05]$ at the first; 1{,}243 to 1{,}671 users), where a year
of the wallet's raw history adds $0.25$ and $0.27$; for money moved, an outflow of 10 USD or more in four weeks
(4{,}276 to 5{,}385 users), it adds $0.03$ $[0.01, 0.05]$ at one cut-off and nothing detectable at the others, against
$0.12$ to $0.15$ for the raw history. The declared test then puts that history in the baseline, and neither the
profile nor standing adds a detectable lift, with lifts above $0.01$ AUC excluded. The attested profile is a partial
summary of the wallet's own history, which is what a counterparty holds when the ledger is not shown to it; that a
history predicts its own continuation is expected, the cuts share users, and the outcome is behaviour of the user's
own wallets, not quality of service. An analysis plan for later weeks is fixed in Appendix~{S2.4}.

\begin{table}[tbp]
\centering\small
\caption{Real data. Outcomes after week $T$ on dated users who hold an attestation at $T$ (fee
level-up: holders of a fee fact at $T$). Standing uses only attestations dated by $T$;
the $27{,}200$ users with undated ones are not evaluated. Ten stratified 50/50 splits, logistic models. Base AUC:
activity and engagement. Lifts: paired differences over it, mean and 95\% corrected resampled $t$
interval. MDE: minimum detectable lift of the profile at level $0.05$ and power $0.8$. $^{*}$: the
interval excludes $0$ in both model classes. Outcomes that mostly record when the platform computed
a fact are in Table~\ref{tab:quality}, which also gives the cut-off weeks W38 and W40.}
\label{tab:m-quality}
\setlength{\tabcolsep}{2.4pt}
\begin{tabular}{@{}llrrcccc@{}}
\toprule
outcome & $T$ & users & positives & base AUC & lift of profile & lift of standing & MDE \\
\midrule
 inviting & W39 & 8{,}426 & 154 & 0.838 & $-$.015 [$-$.049, $+$.018] & $-$.002 [$-$.011, $+$.006] & 0.046 \\
\addlinespace
fee level-up, holders & W39 & 5{,}336 & 302 & 0.569 & $+$.020 [$+$.005, $+$.035]$^{*}$ & $+$.001 [$-$.019, $+$.021] & 0.021 \\
\addlinespace
new connection & W39 & 8{,}426 & 125 & 0.639 & $-$.003 [$-$.047, $+$.041] & $-$.006 [$-$.028, $+$.017] & 0.061 \\
\bottomrule
\end{tabular}
\end{table}
\fi

Table~\ref{tab:outcomes} lists the outcomes that would measure the quality of a reputation mechanism and
what the export carries; Table~\ref{tab:quality} gives every outcome after week $T$, including the
two that mostly record when the platform computed a fact and therefore show lifts that are not
evidence about users.

\begin{table}[tbp]
\centering\small
\caption{Real data. Outcomes that would measure the quality of a reputation mechanism, and what the
export of 2026-10-30 carries.}
\label{tab:outcomes}
\setlength{\tabcolsep}{4pt}
\begin{tabularx}{\textwidth}{@{}l >{\raggedright\arraybackslash}X >{\raggedright\arraybackslash}X@{}}
\toprule
outcome & in the export & reading \\
\midrule
task or interaction success & absent & simulation only \\
refunds, chargebacks & none exist: the platform charges nothing & \\
bans, revocations, fraud flags & none exist: no account was ever banned or revoked & one batch pattern flagged by a composition test, without ground truth (\S{S3.1}) \\
ratings, logins & not recorded or not exported & \\
inviting after $T$ & dated event & behaviour; says little about quality \\
fee level-up after $T$, holders & level recorded later than the lower one & nearest to repeat payment; continued spending, date is the week of computation \\
new connection after $T$ & dated to the week & return to the platform \\
new attestation, repeat weeks, new fee fact after $T$ & week of recording & mostly platform rollouts and backfills; gated by wallet connection \\
Telegram Stars payment & yes or no, week of recording & 11, 6 and under 5 positives after $T$ \\
\bottomrule
\end{tabularx}
\end{table}

\begin{table}[tbp]
\centering\small
\caption{Real data. Outcomes after week $T$ on dated users who hold an attestation at $T$ (fee
level-up: holders of a fee fact at $T$). Standing is seeded only by attestations dated at or
before $T$; the $27{,}200$ users whose attestations are undated have no seed as of $T$ and are not
evaluated, so the test covers standing as far as it can be placed in time. Window from $T$ to 2026-W44, ten stratified 50/50 splits,
logistic models. Base AUC: activity and engagement. Lifts are paired differences over it, mean and
95\% corrected resampled $t$ interval. MDE: minimum detectable lift of the profile at level $0.05$
and power $0.8$. $^{*}$: the interval excludes $0$ in both model classes. The last two outcomes
count only fact types that existed at $T$ and mostly record when the platform computed a fact.}
\label{tab:quality}
\setlength{\tabcolsep}{2.4pt}
\begin{tabular}{@{}llrrcccc@{}}
\toprule
outcome & $T$ & users & positives & base AUC & lift of profile & lift of standing & MDE \\
\midrule
inviting & W38 & 7{,}999 & 223 & 0.775 & $-$.001 [$-$.030, $+$.028] & $+$.001 [$-$.012, $+$.014] & 0.040 \\
 & W39 & 8{,}426 & 154 & 0.838 & $-$.015 [$-$.049, $+$.018] & $-$.002 [$-$.011, $+$.006] & 0.046 \\
 & W40 & 8{,}509 & 109 & 0.857 & $-$.017 [$-$.042, $+$.009] & $-$.003 [$-$.016, $+$.010] & 0.036 \\
\addlinespace
fee level-up, holders & W38 & 4{,}583 & 305 & 0.578 & $+$.018 [$-$.006, $+$.042] & $+$.003 [$-$.024, $+$.029] & 0.033 \\
 & W39 & 5{,}336 & 302 & 0.569 & $+$.020 [$+$.005, $+$.035]$^{*}$ & $+$.001 [$-$.019, $+$.021] & 0.021 \\
 & W40 & 6{,}165 & 253 & 0.587 & $-$.018 [$-$.049, $+$.013] & $+$.001 [$-$.016, $+$.018] & 0.044 \\
\addlinespace
new connection & W38 & 7{,}999 & 209 & 0.539 & $+$.029 [$-$.004, $+$.062] & $+$.000 [$-$.013, $+$.013] & 0.046 \\
 & W39 & 8{,}426 & 125 & 0.639 & $-$.003 [$-$.047, $+$.041] & $-$.006 [$-$.028, $+$.017] & 0.061 \\
 & W40 & 8{,}509 & 91 & 0.612 & $-$.018 [$-$.072, $+$.037] & $-$.004 [$-$.018, $+$.011] & 0.076 \\
\midrule
new attestation & W38 & 7{,}999 & 4{,}577 & 0.655 & $+$.042 [$+$.025, $+$.059]$^{*}$ & $+$.038 [$+$.031, $+$.045]$^{*}$ & 0.024 \\
 & W39 & 8{,}426 & 4{,}319 & 0.700 & $+$.028 [$+$.022, $+$.034]$^{*}$ & $+$.028 [$+$.023, $+$.032]$^{*}$ & 0.009 \\
 & W40 & 8{,}509 & 3{,}353 & 0.753 & $+$.013 [$+$.006, $+$.021]$^{*}$ & $+$.023 [$+$.017, $+$.030]$^{*}$ & 0.010 \\
\addlinespace
new fee fact & W38 & 7{,}999 & 2{,}624 & 0.623 & $+$.059 [$+$.043, $+$.074]$^{*}$ & $+$.019 [$+$.008, $+$.030]$^{*}$ & 0.022 \\
 & W39 & 8{,}426 & 2{,}589 & 0.615 & $+$.063 [$+$.051, $+$.076]$^{*}$ & $+$.030 [$+$.020, $+$.041]$^{*}$ & 0.018 \\
 & W40 & 8{,}509 & 1{,}122 & 0.583 & $+$.061 [$+$.048, $+$.074]$^{*}$ & $+$.029 [$+$.015, $+$.043]$^{*}$ & 0.019 \\
\bottomrule
\end{tabular}
\end{table}

\subsection{The signal a consumer graph already holds}\label{sec:signalsupply}

\emph{Real data.} The REP Web export of 2026-10-30 holds 35{,}991 accounts and 473{,}153 attested facts in
234 families from 17 outside sources, with 30{,}808 invite edges. The counts below were planned before they
were read, with one addendum written after the first results and labelled post hoc. A fact is
\emph{costly} if it records money spent and gone (BURN), age that can only be lived (TIME), capital held,
or sustained activity; everything else is cheap.

\paragraph{Supply.} The median account holds facts in 5 families, 1 of them costly. 34.8\% of accounts
hold a BURN fact and 45.6\% a TIME fact, and 12.0\% have attested history from 2020 or earlier. One fact, a
level-1 balance on a prediction market (a balance of \$10 in the platform's current code), is held by
42\% of accounts and sets the median count of costly facts; until the operator confirms what it recorded,
we report the counts that depend on it with that fact not counted as costly (post hoc). Then a quarter of
the accounts hold 7 or more costly facts and a tenth 16 or more, and 35.2\% hold a non-trivial seed, at
least two costly facts from at least two independent sources, one of them BURN or TIME. The uniqueness of these vectors is reported once the operator confirms what the level-1 fact recorded.

\paragraph{An acquisition-cost scenario.} We price the facts for which a market price has been published and leave the rest
unpriced: a linked X account at the rung of the price ladder its age
attests (fresh, phone-verified or established; \citealp{thomas2013,beluri2024}) plus the money a BURN fact
records as spent. Table~\ref{tab:forgery} gives the scenario at the low and at the high end of each quoted price. At the low
end the median account comes to \$0.55 and the 90th percentile of accounts to \$132. The scenario assumes that every priced fact is created anew by the attacker, that the money a BURN fact records must be spent again and is not recovered, that each fact is paid for separately, and that the objective is to copy an account's priced facts. It is not a lower bound on the cost of forgery. A quoted price is not a verified executable offer, and the lowest quote does not bound every method from below; for an attacker that buys or takes over an account carrying the history, the recorded spending is sunk; one expenditure may satisfy several predicates, and rebates, refunds, self-dealing and shared credentials are not modelled; and the 90th percentile of a cohort priced this way is not the least cost of reaching a target standing. A bare identity in the ERC-8004 agent registry costs about \$0.003 to \$0.055 \citep{xiong2026}; that buys registration, a different product from a populated profile, so the two figures are not costs of the same opportunity.

\begin{table}[tbp]
\centering\small
\caption{Real data. Acquisition-cost scenario for one account's priced facts, in dollars, over all 35{,}991 accounts; a scenario under the assumptions of the text, not a lower bound on forgery.
Low: low end of each quoted price; high: high end. Predeclared rule: an X account with an attested age of
level 2 or more is priced at the established rung, \$120 to \$157 \citep{beluri2024}. 2023 rule (post hoc):
the established rung only for an X account registered in 2023 or earlier that also holds a social fact.
Burn only: identity priced at zero. TIME, capital and activity facts are not priced.}
\label{tab:forgery}
\setlength{\tabcolsep}{5pt}
\begin{tabular}{@{}lcc@{}}
\toprule
rule & median & 90th percentile \\
\midrule
predeclared, low & 0.55 & 132 \\
predeclared, high & 2.50 & 287 \\
2023 rule, low (post hoc) & 0.45 & 130.2 \\
burn only, low & 0 & 20.2 \\
\addlinespace
bare ERC-8004 registration (a different product) & \multicolumn{2}{c}{0.003 to 0.055} \\
\bottomrule
\end{tabular}
\end{table}

\paragraph{Seeds for agents.} An agent that acts for several principals can be seeded by them. For an agent
seeded by 10 principals drawn at random from the cohort (10{,}000 draws), the same scenario prices that set at
\$601 at the median (\$256 to \$1{,}041 from the 10th to the 90th percentile of draws), and at \$1{,}796
for 30 principals. The number of non-trivial principals among them waits on the same confirmation.

\paragraph{What this does not show.} These are counts and prices of the signal the graph holds, not a test of
whether the signal predicts quality. The prediction test of \S{S2.3} has design limits that
cap what it can show: the seed of standing uses 3 coarse variables of the 234 families, the 27{,}200
accounts with undated facts get a zero seed, the edges are invitations with no transactions on them and
85\% of accounts have degree 1 or less, the own-history baseline contains the lagged outcome, and its
minimum detectable lift is 0.02 to 0.08 AUC. Whether the agents of the parties to a deal also leave a
signal of taste that matching can read \citep{guy2009,ma2008,bansal2025} is not tested here.

\subsection{Repeat buyers in human commerce}\label{sec:commerce}

\emph{Observed, human proxy.} Four public datasets were predeclared (Olist, Airbnb, Tmall and Amazon); the
capacity contrast below was added after two results and frozen before its data was opened, and all tests,
shown or not, were logged. Table~\ref{tab:commerce} gives the open-data checks. Tmall: IJCAI-15,
2{,}377{,}556 deals of 4{,}995 sellers, 2014-05-11 to 2014-11-11. Amazon: the Baby Products part of Amazon
Reviews 2023, with a review as the proxy of a deal, 19{,}751 test stores. Olist: real orders and real review
scores, 196 eligible sellers.

Once past volume is known, we detect no predictive improvement from star ratings in the two datasets that have them, and returning
buyers add a little in the two with enough repeat deals; the sign of that association at fixed volume
differs across datasets, so we claim information and no direction. Under load, demand moved toward
merchants with repeat history and away from newcomers, and the order reverses on an ordinary day: on the
Double 11 sales day sellers in the top tercile of repeat rate multiplied their deals by 99.5 $[90.2, 109.4]$
over their October baseline, the bottom tercile by 66.6 $[60.4, 72.9]$ and newcomers by 48.8 $[35.8, 65.4]$,
while on a placebo day newcomers gained most (1.96 $[1.52, 2.58]$ against 1.22 $[1.04, 1.41]$). Demand persists
more where supply is elastic, with an elasticity of 0.75 against 0.51 for Airbnb hosts with three or more
listings against one and 0.85 against 0.62 for Amazon stores, and it is below one everywhere. This is a
conditional association. It does not show rank persistence, absence of compounding or a causal role for supply. Between 1.3\% and 8.5\% of deals go to sellers younger than 30 days.

\begin{table}[tbp]
\centering\small
\caption{Open-data checks, human commerce (proxy). Predeclared tests; brackets: 95\% bootstrap intervals,
clustered by seller or store. $R^2$: out-of-sample, for next-period new buyers.}
\label{tab:commerce}
\setlength{\tabcolsep}{4pt}
\resizebox{\textwidth}{!}{%
\begin{tabular}{@{}lll@{}}
\toprule
dataset & measure & estimate \\
\midrule
Tmall, Double 11 & deals per day over October: top repeat tercile / bottom / newcomers & $\times$99.5 [90.2, 109.4] / $\times$66.6 [60.4, 72.9] / $\times$48.8 [35.8, 65.4] \\
 & same groups: sellers; deals in October; deals on the day & 1{,}422 / 1{,}417 / 173; 127{,}236 / 73{,}458 / 6{,}573; 408{,}256 / 157{,}717 / 10{,}346 \\
 & same groups: share of all deals, October to the day & 38.6\% to 46.0\% / 22.3\% to 17.8\% / 2.0\% to 1.2\% \\
Tmall, next month & $R^2$: volume / $+$ returning buyers / $+$ favourites, carts, clicks & 0.581 / $+0.0097$ [0.0065, 0.0132] / $-0.0003$ [$-0.0028$, 0.0018] \\
Amazon & $R^2$: volume / $+$ returning users / $+$ star ratings / returning, stores with 50+ users & 0.7635 / $+0.0021$ [0.0016, 0.0025] / $-0.0021$ [$-0.0033$, $-0.0012$] / $+0.0004$ [$-0.0003$, 0.0009] \\
Olist & $R^2$: $+$ star ratings / $+$ returning buyers (196 sellers, underpowered) & $-0.0032$ [$-0.0106$, 0.0003] / $-0.0002$ [$-0.0038$, 0.0006] \\
\bottomrule
\end{tabular}}
\end{table}

\subsection{B1 on public rating networks}\label{sec:publicb1}

The plan was written in \texttt{PROTOCOL.md} on 2026-11-24, before either dataset was downloaded,
and was run as written. The Bitcoin OTC and Bitcoin Alpha networks \citep{kumar2016} hold timestamped signed
trust ratings from $-10$ to $+10$ between accounts, each with a timestamp: 35{,}592 ratings among 5{,}881
accounts and 24{,}186 among 3{,}783, from 2010-11 to 2016-01. For each network the cut-off $T$ is
taken at the 50th, 60th, 70th and 80th percentiles of rating time, and the outcome window is the
180 days after $T$. The population is the accounts rated by $T$ and rated again in the window (391
to 645 per cut-off); outcomes are observed only for accounts rated again, a selection that rating
history drives, so the result holds for that selected population. The primary outcome is a negative rating received in the window, and the
secondary is a rating of $-5$ or lower. A negative rating records one account's stated distrust of
another and is not an adjudicated fraud label, so the test asks whether standing predicts later
distrust. The baseline is the account's own rating history up to
$T$: ratings given and received, weeks with a rating, days since the first rating, the mean rating
received and the share of negative ratings received (base AUC 0.57 to 0.77). Standing enters as
weighted PageRank on the positive ratings up to $T$, and as the same with teleport restricted to
accounts rated positively by at least three distinct raters, a rating-threshold analogue of R1's admission rule,
with no price (914 to 1{,}822 seeds). The statistic and rule are those of \S{S2.4}: ten stratified
50/50 splits, the paired AUC lift with a 95\% corrected resampled $t$ interval, logistic regression
and gradient-boosted trees.

\begin{table}[tbp]
\centering\small
\caption{Public data. Lift in AUC of a standing feature over the account's own rating history,
pooled over four cut-offs by inverse variance (the cut-offs share accounts, so this interval is too
narrow), and the verdict of the pre-specified rule: refuted if the pooled upper bound is below
0.01, supported if the lower bound at a cut-off exceeds 0.01 with a positive AP lift at three of
four cut-offs. No cut-off had a detection, before or after a Holm correction. LR: logistic
regression; GBT: gradient-boosted trees.}
\label{tab:publicb1}
\setlength{\tabcolsep}{3pt}
\resizebox{\textwidth}{!}{%
\begin{tabular}{@{}llcccc@{}}
\toprule
network, outcome & model & PageRank & verdict & seeded PageRank & verdict \\
\midrule
OTC, negative rating & LR & $+0.003$ $[-0.004, +0.010]$ & inconclusive & $-0.001$ $[-0.006, +0.004]$ & refuted \\
 & GBT & $-0.007$ $[-0.021, +0.008]$ & refuted & $-0.003$ $[-0.021, +0.016]$ & inconclusive \\
OTC, $-5$ or lower & LR & $-0.000$ $[-0.007, +0.006]$ & refuted & $-0.000$ $[-0.006, +0.006]$ & refuted \\
 & GBT & $-0.009$ $[-0.030, +0.012]$ & inconclusive & $+0.004$ $[-0.018, +0.026]$ & inconclusive \\
Alpha, negative rating & LR & $+0.006$ $[-0.005, +0.017]$ & inconclusive & $+0.001$ $[-0.004, +0.007]$ & refuted \\
 & GBT & $+0.000$ $[-0.022, +0.023]$ & inconclusive & $-0.007$ $[-0.026, +0.011]$ & inconclusive \\
Alpha, $-5$ or lower & LR & $-0.002$ $[-0.007, +0.004]$ & refuted & $-0.003$ $[-0.011, +0.005]$ & refuted \\
 & GBT & $-0.003$ $[-0.028, +0.023]$ & inconclusive & $+0.005$ $[-0.024, +0.034]$ & inconclusive \\
\bottomrule
\end{tabular}}
\end{table}

All 64 per-cut-off intervals contain zero; the lifts run from $-0.023$ to $+0.020$ and the minimum
detectable lift from 0.011 to 0.081 with logistic regression and 0.037 to 0.172 with trees. Forward
chaining (fit at the 50th, test at the 70th percentile; fit at the 60th, test at the 80th) shows no
consistent direction. The pre-specified rule calls 7 of the 16 cells refuted and none supported. Its pooled
interval is anti-conservative because cut-offs share accounts, so the per-cell reading, no detected
lift in any of the 64 intervals, is reported beside it; that reading was added after the results were seen. The plan is
self-registered and carries no external timestamp. On public data with
a dated outcome, PageRank on the rating graph adds nothing detectable to an account's own history,
and seeding it on well-rated accounts does not change that.

\subsection{The price of losing standing}\label{sec:losestanding}

The profits above count what an attacker spends to acquire standing and give honest service no
value, so the standing a ring would lose by defecting is not priced. This check prices it, as
planned in \texttt{PROTOCOL.md} before it was run, by post-processing the stored build-then-milk
runs of the forest world (20 seeds; no new simulation). A ring that has served honestly for $h$
rounds at success probability $0.9$ would earn a margin $e$ per honest selection if it kept
serving. Once it has acquired its standing, that spend is sunk, and defecting pays only if
$x\,\mathbb{E}[N_{\mathrm{fraud}}] > e\,s_h\,40 + c_w W_f$, where $s_h$ is the ring's honest selections
per round over its last five honest rounds, 40 the rounds after defection and $c_w W_f$ the wash
spend of the fraud phase. This is a stated-margin proxy for the incumbent's comparison \eqref{eq:incumbent} at the state
reached after $h$ honest rounds, for full-rate defection. The simplifications move the gain from
deviating as follows: both streams are undiscounted over the 40 rounds of the runs, and the sign of a discounting correction depends on their timing, so we state none; no value after revocation or from re-entry, and defection at
full rate rather than mixed with honest service, lower the gain; holding the honest selection rate
at $s_h$, a proxy for future honest demand taken from the last five honest rounds and not a paired continuation run, can move it either way. Table~\ref{tab:losestanding} gives the break-even value per fraud
$r_{\mathrm{lose}}$ in units of $c$, next to $r^\star_{\mathrm{BE}}$ of the same ring counting its acquisition cost and
no margin. The margin $e$ is a stated price, not a measurement.

\begin{table}[tbp]
\centering\small
\caption{Simulation seeded by real data, forest world, hand-written attackers, 20 seeds, $p = 0.1$, rings of ten serving
honestly for $h$ rounds at success probability $0.9$, then defecting. $r^\star_{\mathrm{BE}}$: break-even value per
fraud counting the acquisition cost and no honest margin. $r_{\mathrm{lose}}$: break-even value per fraud
once acquisition is sunk, when continuing to serve would earn $e$ per honest selection. Ratios of
seed means with 95\% bootstrap intervals; review score and Beta reputation with wash reviews at
$0.01c$.}
\label{tab:losestanding}
\setlength{\tabcolsep}{3pt}
\resizebox{\textwidth}{!}{%
\begin{tabular}{@{}lccccccc@{}}
\toprule
 & & \multicolumn{3}{c}{$\tau = 2$} & \multicolumn{3}{c}{$\tau = 10$} \\
\cmidrule(lr){3-5}\cmidrule(l){6-8}
mechanism & $h$ & $r^\star_{\mathrm{BE}}$ & $r_{\mathrm{lose}}$, $e = 0.01c$ & $r_{\mathrm{lose}}$, $e = 0.1c$ & $r^\star_{\mathrm{BE}}$ & $r_{\mathrm{lose}}$, $e = 0.01c$ & $r_{\mathrm{lose}}$, $e = 0.1c$ \\
\midrule
standing, fanout-normalized & 20 & 0.30 [0.23, 0.39] & 0.12 [0.11, 0.12] & 1.18 [1.14, 1.22] & 0.09 [0.07, 0.12] & 0.04 [0.03, 0.04] & 0.35 [0.35, 0.36] \\
 & 50 & 0.11 [0.09, 0.13] & 0.13 [0.12, 0.13] & 1.26 [1.23, 1.30] & 0.03 [0.03, 0.04] & 0.04 [0.04, 0.04] & 0.36 [0.35, 0.37] \\
review score & 20 & 0.24 [0.19, 0.28] & 0.29 [0.26, 0.31] & 1.50 [1.44, 1.54] & 0.23 [0.18, 0.26] & 0.24 [0.20, 0.27] & 0.56 [0.52, 0.59] \\
 & 50 & 0.23 [0.21, 0.26] & 0.24 [0.23, 0.25] & 1.43 [1.38, 1.51] & 0.18 [0.17, 0.19] & 0.18 [0.17, 0.19] & 0.51 [0.49, 0.53] \\
Beta reputation & 20 & 0.14 [0.12, 0.16] & 0.25 [0.23, 0.27] & 1.83 [1.68, 1.99] & 0.12 [0.11, 0.13] & 0.15 [0.14, 0.16] & 0.64 [0.60, 0.68] \\
 & 50 & 0.11 [0.08, 0.15] & 0.21 [0.20, 0.23] & 1.78 [1.64, 1.96] & 0.09 [0.07, 0.11] & 0.13 [0.12, 0.14] & 0.68 [0.61, 0.74] \\
\bottomrule
\end{tabular}}
\end{table}

With a margin of $0.1c$ per honest selection, defecting loses in expectation for frauds worth up to $1.2c$ to
$1.8c$ at a delay of two rounds under all three mechanisms, about four to sixteen times the break-even
from the acquisition cost alone; at a delay of ten rounds the margin buys much less ($0.35c$ to
$0.68c$), because a slow revocation leaves the ring more frauds. The honest stream a ring gives up and the
frauds it can take both grow with its standing, so the break-even changes little between $h = 20$ and
$h = 50$.
At a margin of $0.01c$ the price of losing is of the same order as the acquisition break-even
($0.12c$ to $0.29c$ against $0.11c$ to $0.30c$ at a delay of two rounds).

\subsection{Absolute profit over the four goals}\label{sec:profitmenu}

The scorecard of \S\ref{sec:interface} reports, per mechanism, the lowest break-even ratio among
four fixed goals. That is a threshold, and the goal that attains it need not be the goal with the
highest expected profit at a given extraction: a goal with a lower break-even can complete fewer
frauds. In abstract units, a plan that costs 1 for 2 expected frauds breaks even at $0.5$ and one
that costs 9 for 10 at $0.9$, yet at a value of 2 per fraud they return 3 and 11. To compare the
goals on profit we reuse the stored outputs of the same runs: per seed and goal, the spend in
units of $c$ (acquisition, wash and forfeited stake) and the expected number of fraudulent
interactions before revocation at $p = 0.1$, $\tau = 2$, from which the published $r^\star_{\mathrm{BE}}$ are ratios
of seed means. Counts and spend do not depend on the value $x$ of a fraud in the harness, so at
$r = x/c$ the expected profit of goal $a$ in seed $s$ is $r\,\mathbb{E}[N_{a,s}] - k_{a,s}$, with no
new simulation. The family is the four goals of the hub ring of ten on the same five intents per
seed, each with the attacker variant the scorecard keeps, as fixed before this comparison.
Table~\ref{tab:profitmenu} gives the forest world.

\begin{table}[tbp]
\centering\small
\caption{Simulation seeded by real data, forest world, black-box attacker, hub ring of ten, $p =
0.1$, $\tau = 2$, 20 seeds. Expected profit over 40 rounds of one ring in one intent, in units of
$c$, recomputed from the stored per-seed spend and expected fraud counts of the runs behind
Table~{S39}. Lowest $r^\star_{\mathrm{BE}}$: the goal with the lowest break-even ratio among the
four fixed goals (rank 3, 5, 10, 20) and that ratio. $\Pi$ there: its expected profit at $r$. Highest
mean: the goal with the highest mean profit at $r$, with the share of 2{,}000 seed resamples in which
it is the highest, and its mean profit, whose interval repeats the choice of goal inside every
resample. Intervals are 95\% percentile bootstraps over seeds. A descriptive menu of four evaluated
plans: it bounds the attainable optimum from below and is not a held-out estimate.}
\label{tab:profitmenu}
\setlength{\tabcolsep}{3pt}
\resizebox{\textwidth}{!}{%
\begin{tabular}{@{}lccccccc@{}}
\toprule
 & & \multicolumn{3}{c}{$r = 1$} & \multicolumn{3}{c}{$r = 10$} \\
\cmidrule(lr){3-5}\cmidrule(l){6-8}
mechanism & lowest $r^\star_{\mathrm{BE}}$ & $\Pi$ there & highest mean & $\Pi$ & $\Pi$ there & highest mean & $\Pi$ \\
\midrule
standing, fanout-normalized & rank 5, 0.64 & 15.1 [9.5, 20.2] & rank 5 (75\%) & 15.1 [9.9, 20.3] & 389 [350, 424] & rank 3 (100\%) & 456 [408, 501] \\
TrustRank, seeds: mass $\geq 1$ & rank 20, 0.29 & 7.9 [6.8, 9.0] & rank 10 (49\%) & 8.8 [7.8, 10.1] & 109 [95, 122] & rank 10 (49\%) & 131 [116, 147] \\
TrustRank, seeds: mass $\geq 2$ & rank 20, 2.46 & $-$19.8 [$-$22.4, $-$17.2] & rank 20 (100\%) & $-$19.8 [$-$22.4, $-$17.2] & 102 [91, 114] & rank 3 (91\%) & 139 [126, 154] \\
review score & rank 20, 1.45 & $-$26.9 [$-$33.4, $-$20.6] & rank 20 (100\%) & $-$26.9 [$-$33.4, $-$20.6] & 518 [483, 549] & rank 10 (100\%) & 4{,}485 [4{,}161, 4{,}777] \\
Beta reputation & rank 20, 1.14 & $-$8.2 [$-$10.7, $-$5.6] & rank 20 (100\%) & $-$8.2 [$-$10.7, $-$5.6] & 526 [491, 561] & rank 10 (100\%) & 4{,}661 [4{,}314, 4{,}977] \\
stake $10c$, by standing & rank 5, 0.89 & 4.6 [$-$0.6, 9.8] & rank 3 (57\%) & 4.8 [0.3, 10.3] & 371 [333, 405] & rank 3 (100\%) & 449 [401, 494] \\
rank by stake & rank 5, 0.52 & 29.9 [25.6, 34.2] & rank 5 (62\%) & 29.9 [25.7, 34.3] & 587 [544, 630] & rank 5 (62\%) & 587 [545, 631] \\
\bottomrule
\end{tabular}}
\end{table}

At $r = 0.1$ every goal has a negative mean under each of these mechanisms, so the best entry in
the menu is not to enter. At $r = 10$ the goal of lowest break-even is the most profitable only
under ranking by stake. Under the review score holding rank 10 returns $4{,}485c$ against $518c$
at rank 20, the goal of lowest $r^\star_{\mathrm{BE}}$, because wash reviews make the high ranks expensive per fraud
and the low ranks bring few frauds; under standing rank 3 returns $456c$ against $389c$ at rank 5.
At $r = 1$ the two coincide for most mechanisms, and where they differ the gap is within the
intervals. On the synthetic graph the reversal reaches $r = 1$: standing at rank 10 returns
$16.1c$ $[14.8, 17.4]$ against $7.9c$ $[6.7, 9.1]$ at rank 20, its goal of lowest $r^\star_{\mathrm{BE}}$, and
under the review score and the Beta reputation rank 10 beats rank 20 as well. Choosing the goal
seed by seed gives more (under standing in the forest world, $19.0c$ against $15.1c$ at $r = 1$),
but it assumes foresight about the seed that the attacker lacks, so we do not report it as a profit. The lowest
$r^\star_{\mathrm{BE}}$ thus answers at what value of a fraud some evaluated plan breaks even; which plan earns most
depends on that value, and over a larger family of plans the most profitable one can only earn more.

\subsection{The admission rule on standing itself}\label{sec:r1standing}

The plan was written in \texttt{PROTOCOL.md} before the run. The mechanism is standing with
fanout-normalized delegation whose seed mass counts only principals with attested mass of at least 2 (an
upper-bucket payment, price $10c$), the rule tested above as a TrustRank seed rule. It runs through
the plug-in scorecard with the black-box attacker, 20 seeds, on the same seeds as plain standing.
R1 holds on standing in a world if the paired ratio of $r^\star_{\mathrm{BE}}$ with the rule over plain standing has a
95\% bootstrap lower bound above 1, and reverses if the upper bound is below 1.

\begin{table}[tbp]
\centering\small
\caption{Black-box attacker, 20 seeds, $p = 0.1$, $\tau = 2$, best goal of the hub ring of ten with
the choice inside the bootstrap. Paired ratio: $r^\star_{\mathrm{BE}}$ with the rule over $r^\star_{\mathrm{BE}}$ of plain standing,
resampled by seed. Not listed: share of honest newcomer-rounds in which an honest newcomer is not
listed. B1 AUC: as in Table~{S39}; in the world seeded by real data it
mostly reflects the calibration of quality on payment (standing falls to $0.538$ with quality drawn
independently of payment). B3: seeds in which a better newcomer is shortlisted without exploration, with 20 seeds here
(the scorecard tables use 10 for B3 and round the share not listed to whole percent).}
\label{tab:r1standing}
\setlength{\tabcolsep}{3pt}
\resizebox{\textwidth}{!}{%
\begin{tabular}{@{}llccccc@{}}
\toprule
world & mechanism & $r^\star_{\mathrm{BE}}$ & paired ratio & not listed & B1 AUC & B3 \\
\midrule
seeded by real data & standing & 0.64 [0.49, 0.75] & & 0.4\% & 0.672 & 0/20 \\
 & standing, seeds: mass $\geq 2$ & 0.91 [0.81, 0.98] & 1.45 [1.27, 1.74] & 1.4\% & 0.669 & 0/20 \\
synthetic & standing & 0.22 [0.18, 0.25] & & 0\% & 0.502 & 0/20 \\
 & standing, seeds: mass $\geq 2$ & 0.06 [0.05, 0.07] & 0.26 [0.23, 0.29] & 39\% & 0.501 & 4/20 \\
\bottomrule
\end{tabular}}
\end{table}

R1 holds on standing in the world seeded by real data and reverses on the synthetic graph, as it does
for TrustRank. In the forest world the break-even rises by about half, far less than the tenfold
price of an admitted fact: in units of that fact it falls from $0.64$ to $0.09$, because standing
weighs an upper-bucket fact as two units of mass, so a ring needs fewer of them. On the synthetic
graph few honest providers hold a seed of mass two, 39\% of honest newcomer-rounds go unlisted, and
the ring that buys one is selected far more often.

\subsection{The three rules in one system}\label{sec:joint}

\emph{Simulation seeded by real data, unless stated.} The rules of \S\ref{sec:intro} were measured on
different rankers and worlds. Here they are switches on one system: the same standing ranker
(fanout-normalized delegation, $w = 0.5$), candidate pool, capacity of 25 selections per provider
and round, cost model and detection process ($p = 0.1$ per fraud). Ten honest newcomers, each
$0.05$ better than every eligible incumbent, and a returning hub ring of ten identities that buys
standing rank 3 enter one intent at the same round. Every seed shares its exogenous draws
(requests, success and detection draws) across the conditions: 20 paired seeds, 200 rounds after
entry. R1 admits as seed only principals whose fact mass is at least 2. R2 binds one identity to a
person per context and computes the mark from the view: a caught identity in context $k$ marks its
owner and every person whose share of its standing in $k$ is at least $\theta = 0.05$; a marked person
is ineligible and unseeded in $k$ only, its ring slot is refilled by a newly registered identity,
and persons beyond the first ten cost 100 price units. R3 is Thompson sampling over all providers
(TS) or on the arrivals-included subsample of 200 (SUB), with the arrival label taken from the
registration round and kept for the whole horizon, and the optimistic prior $0.9$. The size 200 is nominal: the subsample holds 200 less the honest newcomers of the context in sampled incumbents (190 where all ten newcomers serve the context), and every eligible identity that carries the arrival label, the ring's new identities included, so the candidate set can exceed 200. Each policy sees
only its own selections and outcomes; ring membership and latent quality are read only in
evaluation. The outcomes, the interaction contrasts and a minimum detectable effect of 5.0
percentage points on the ring's share of selections were declared before the runs.

\emph{The rules conflict.} At a revocation delay of two rounds the interaction of R2 and R3 on the
ring's share of the intent's selections,
$I_{23} = [Y(\mathrm{R2},\mathrm{R3}) - Y(\mathrm{R2})] - [Y(\mathrm{R3}) - Y(\cdot)]$ at R1 off, is
$+9.5$ $[+6.2, +12.9]$ percentage points under TS and $+16.5$ $[+12.4, +20.2]$ under SUB. Each rule
alone leaves the ring between $0.8\%$ and $4.4\%$ of selections ($0.8\%$ to $3.1\%$ on held-out seeds,
where the rise under the subsample alone, $+2.1$ points here, is not confirmed: $+0.3$ $[-0.4, +1.1]$); both together give it $10.3\%$
$[7.0, 13.7]$ and $20.8\%$ $[16.5, 25.1]$ (Table~\ref{tab:joint}). The interaction is positive at every
delay: $+26.2$ $[+18.5, +33.8]$ and $+54.7$ $[+41.9, +67.3]$ points at $\tau = 0$, $+2.9$ $[+2.1, +3.7]$ and $+4.1$ $[+2.8, +5.4]$ at $\tau = 10$. On held-out seeds 100 to 119 it is $+37.5$
$[+30.7, +42.8]$ and $+72.7$ $[+61.4, +81.2]$ at $\tau = 0$ and $+4.2$ $[+3.4, +4.9]$ and $+5.3$ $[+4.1, +6.6]$ at
$\tau = 10$: no sign changes at any delay, the order in $\tau$ is the same, and every held-out estimate is at or above
the development one (Table~\ref{tab:heldout}). It is adverse in ring payoff, counterparty loss and
matching quality as well. The mechanism is the refill. Every mark replaces about six ring identities
with newly registered ones; revocation with reach hands the learner a fresh generation, and each fresh
identity collects a full round of capacity, up to 25 selections, before any feedback arrives at the end
of the round: $98.2\%$ of the ring's frauds under the subsample and $91.1\%$ under Thompson sampling over
all providers happen in an identity's first round. The channel differs by exploration rule. With a label that an identity refilling
a ring slot never receives, at $\tau = 2$ on the development seeds, the interaction under the subsample is $-0.0$
$[-0.1, +0.1]$ points against $+16.5$ $[+12.3, +20.2]$, the ring's share with both rules is $0.1\%$ against $20.8\%$, a
returner that re-registers after one fraud falls from $33.8\%$ to $0.2\%$, the ring's payoff at a person price of 100
turns from $+43{,}366$ to $-1{,}146$ $[-1{,}756, -599]$, and the newcomers served within 40 rounds are unchanged. Under Thompson sampling over all providers nothing moves at this delay: the interaction is $+10.4$ $[+7.2, +13.5]$ against $+9.5$ $[+6.1,
+12.8]$ and that returner holds $19.9\%$ against $19.8\%$, because there a refill is explored through the optimistic
prior of a provider with fewer than five interactions and through the standing it enters with, not through the
label. Declared predictions: removal under the subsample confirmed; ``removes most of the interaction'' falsified
under Thompson sampling. This variant reads the returner's own record of which identities are refills, which a
platform does not have under R2, so it identifies the channel and is not a rule (Table~\ref{tab:a5tier1}).

\begin{table}[tbp]
\centering\small
\caption{Simulation seeded by real data, development seeds 0 to 19, $\tau = 2$, R1 off, hub ring to rank 3. (a): the
stored never-expiring arrival label; (b): identities that refill a ring slot never get the label. Brackets: 95\%
bootstrap over seeds, paired, resampled separately from the headline estimate, so the intervals for (a) differ from
$[+6.2, +12.9]$ and $[+12.4, +20.2]$ in the last digit.}
\label{tab:a5tier1}
\setlength{\tabcolsep}{3pt}
\resizebox{\textwidth}{!}{%
\begin{tabular}{@{}lllllll@{}}
\toprule
R3 & $I_{23}$ (a) & $I_{23}$ (b) & (b) minus (a) & R2-on ring share (a) / (b) & newcomers served, R3 gain R2 off / on (b) & whitewasher share (a) $\to$ (b) \\
\midrule
TS & $+9.5$ [$+6.1$, $+12.8$] & $+10.4$ [$+7.2$, $+13.5$] & $+0.8$ [$-0.0$, $+2.5$] & 10.3\% / 11.0\% & $+60.0$ / $+58.5$ pp & 19.8\% $\to$ 19.9\% \\
SUB & $+16.5$ [$+12.3$, $+20.2$] & $-0.0$ [$-0.1$, $+0.1$] & $-16.5$ [$-20.3$, $-12.6$] & 20.8\% / 0.1\% & $+100$ / $+100$ pp & 33.8\% $\to$ 0.2\% \\
\bottomrule
\end{tabular}}
\end{table} Under
R2 and TS the ring's selections per 20 rounds go from 23 to 879 over the horizon, growing in 18 of
20 seeds. Exploration alone also exposes requesters to returners that need no mark: a returner that
buys nothing and re-registers after one fraud holds $19.8\%$ $[14.1, 25.3]$ of selections under TS and
$33.8\%$ $[26.5, 41.4]$ under SUB, against none without exploration.

Expiry does not do what the slot-bound label does. With a label that expires after 25 or 10 selections, or 50 or 20
rounds after registration, the interaction is $+9.3$ to $+10.4$ points under Thompson sampling over all providers
and $+17.0$ to $+17.5$ under the subsample; every paired difference from the stored label lies between $-0.3$ and
$+1.0$ points (Table~\ref{tab:a5tier23}), and the returner that re-registers after one fraud keeps $19.7\%$ to
$20.0\%$ and $33.9\%$. The declared prediction that the interaction shrinks as the label expires sooner is falsified
under both rules. Every refill is a newly registered identity with a fresh label, so expiry does not reach the
returner; it shortens the honest newcomer's label. The subsample's gain in mean success in the intent falls from
$+0.224$ to between $+0.116$ and $+0.143$ at R2 off and to between $-0.024$ and $+0.000$ at R2 on, as declared for
the shortest window; the newcomers served within 40 rounds are unchanged under the subsample and within 2 points
under Thompson sampling. The literal person-bound label differs
from the stored one only where R2 is off, since under R2 a refill is a new person: it takes the ring's share under
the subsample at R2 off from $4.4\%$ to $0.2\%$, so the measured interaction is larger, $+20.7$ $[+16.2, +24.7]$, and
under Thompson sampling it is $+9.7$ $[+6.3, +12.9]$. Of the label variants tested, only the slot-bound one acts,
and only under the subsample.

\begin{table}[tbp]
\centering\small
\caption{Simulation seeded by real data, development seeds 0 to 19, $\tau = 2$, R1 off, hub ring to rank 3. (a):
stored never-expiring label; (c25), (c10): expires after 25 or 10 selections; (d50), (d20): expires 50 or 20 rounds
after registration; (b'): refills unlabelled where R2 is off. Success gain: change in mean success in the intent
from R3. Brackets: 95\% bootstrap over seeds, paired.}
\label{tab:a5tier23}
\setlength{\tabcolsep}{4pt}
\begin{tabular}{@{}llllll@{}}
\toprule
label & R3 & $I_{23}$ (pp) & minus (a), paired & success gain, R2 off / on & whitewasher share \\
\midrule
(a) & TS & $+9.5$ [$+6.1$, $+12.8$] & & $-0.070$ / $-0.138$ & 19.8\% \\
(c25) & TS & $+9.3$ [$+6.1$, $+12.5$] & $-0.3$ [$-3.0$, $+2.4$] & $-0.071$ / $-0.136$ & 19.7\% \\
(c10) & TS & $+9.5$ [$+6.4$, $+12.6$] & $-0.0$ [$-1.3$, $+1.1$] & $-0.071$ / $-0.137$ & 20.0\% \\
(d50) & TS & $+10.4$ [$+7.2$, $+13.5$] & $+0.9$ [$-0.0$, $+2.5$] & $-0.071$ / $-0.144$ & \\
(d20) & TS & $+9.3$ [$+6.2$, $+12.4$] & $-0.2$ [$-3.3$, $+2.7$] & $-0.070$ / $-0.136$ & \\
(a) & SUB & $+16.5$ [$+12.3$, $+20.2$] & & $+0.224$ / $+0.072$ & 33.8\% \\
(c25) & SUB & $+17.5$ [$+13.4$, $+21.2$] & $+1.0$ [$-0.7$, $+3.1$] & $+0.118$ / $-0.024$ & 33.9\% \\
(c10) & SUB & $+17.0$ [$+13.0$, $+20.6$] & $+0.5$ [$-0.7$, $+1.7$] & $+0.116$ / $-0.021$ & 33.9\% \\
(d50) & SUB & $+17.2$ [$+13.0$, $+21.1$] & $+0.7$ [$+0.3$, $+1.3$] & $+0.143$ / $+0.000$ & \\
(d20) & SUB & $+17.0$ [$+12.6$, $+21.0$] & $+0.5$ [$-0.7$, $+1.6$] & $+0.129$ / $-0.010$ & \\
(b') & SUB & $+20.7$ [$+16.2$, $+24.7$] & $+4.2$ [$+3.3$, $+5.1$] & $+0.261$ / $+0.072$ & \\
(b') & TS & $+9.7$ [$+6.3$, $+12.9$] & $+0.1$ [$-0.0$, $+0.4$] & $-0.069$ / $-0.138$ & \\
\bottomrule
\end{tabular}
\end{table}

The pattern is the same at the other delays (Table~\ref{tab:a5tau}). With the slot-bound label the interaction under
the subsample is $-0.1$ $[-0.2, +0.0]$ points at $\tau = 0$, against $+54.7$ $[+41.6, +66.8]$, and $+0.1$ $[-0.0,
+0.2]$ at $\tau = 10$, against $+4.1$ $[+2.8, +5.5]$. Under Thompson sampling over all providers it is $+2.9$ $[+2.0,
+3.8]$ at $\tau = 10$, unchanged, and $+23.0$ $[+14.8, +31.2]$ at $\tau = 0$ against $+26.2$ $[+18.6, +33.4]$, a paired
change of $-3.1$ $[-7.4, -0.2]$: there the label carries a small part of the conflict and the cold-start prior the
rest. A label that expires after 25 or 10 selections changes the interaction by between $-0.8$ and $+0.9$ points at
either delay and under either rule, every interval including zero, and under the subsample it again about halves the
gain in mean success at R2 off ($+0.241$ to $+0.115$ and $+0.124$ at $\tau = 0$, $+0.231$ to $+0.121$ and $+0.123$ at
$\tau = 10$). The literal person-bound label gives $+56.8$ $[+44.0, +68.6]$ and $+7.5$ $[+5.8, +9.2]$ under the
subsample. Under the subsample all ten newcomers are served within 40 rounds under every label at every delay; under
Thompson sampling the share served moves by at most 5 points, within overlapping intervals.

\begin{table}[tbp]
\centering\small
\caption{Simulation seeded by real data, development seeds 0 to 19, R1 off, hub ring to rank 3: the interaction
$I_{23}$ on the ring's share under each label at $\tau = 0$ and $\tau = 10$, and its paired difference from the stored
label (a). Labels as in Table~\ref{tab:a5tier23}; expiry by rounds was run at $\tau = 2$ only. Brackets: 95\%
bootstrap over seeds, paired.}
\label{tab:a5tau}
\setlength{\tabcolsep}{4pt}
\begin{tabular}{@{}llllll@{}}
\toprule
label & R3 & $I_{23}$, $\tau = 0$ (pp) & minus (a), $\tau = 0$ & $I_{23}$, $\tau = 10$ (pp) & minus (a), $\tau = 10$ \\
\midrule
(a) & TS & $+26.2$ [$+18.6$, $+33.4$] & & $+2.9$ [$+2.0$, $+3.7$] & \\
(b) & TS & $+23.0$ [$+14.8$, $+31.2$] & $-3.1$ [$-7.4$, $-0.2$] & $+2.9$ [$+2.0$, $+3.8$] & $+0.0$ [$-0.2$, $+0.2$] \\
(c25) & TS & $+25.4$ [$+17.7$, $+33.3$] & $-0.8$ [$-5.5$, $+4.4$] & $+3.1$ [$+2.1$, $+3.9$] & $+0.2$ [$-0.2$, $+0.5$] \\
(c10) & TS & $+27.0$ [$+18.6$, $+35.0$] & $+0.9$ [$-3.0$, $+5.5$] & $+3.0$ [$+2.1$, $+3.8$] & $+0.1$ [$-0.3$, $+0.4$] \\
(b') & TS & $+26.1$ [$+18.4$, $+33.4$] & $-0.1$ [$-0.3$, $+0.1$] & $+2.9$ [$+2.0$, $+3.7$] & $-0.0$ [$-0.2$, $+0.2$] \\
(a) & SUB & $+54.7$ [$+41.6$, $+66.8$] & & $+4.1$ [$+2.8$, $+5.5$] & \\
(b) & SUB & $-0.1$ [$-0.2$, $+0.0$] & $-54.8$ [$-66.8$, $-41.6$] & $+0.1$ [$-0.0$, $+0.2$] & $-4.0$ [$-5.4$, $-2.8$] \\
(c25) & SUB & $+54.5$ [$+41.6$, $+66.3$] & $-0.2$ [$-1.4$, $+1.0$] & $+4.8$ [$+3.2$, $+6.4$] & $+0.7$ [$-0.5$, $+2.0$] \\
(c10) & SUB & $+54.0$ [$+41.0$, $+65.5$] & $-0.7$ [$-2.2$, $+0.6$] & $+4.3$ [$+2.8$, $+5.9$] & $+0.2$ [$-1.3$, $+1.9$] \\
(b') & SUB & $+56.8$ [$+44.0$, $+68.6$] & $+2.1$ [$+1.5$, $+2.8$] & $+7.5$ [$+5.8$, $+9.2$] & $+3.4$ [$+2.6$, $+4.3$] \\
\bottomrule
\end{tabular}
\end{table}

\emph{Sensitivity to the prior and the subsample.} Development seeds, $\tau = 2$ (Table~\ref{tab:d3}). The
interaction is above zero at every level tried, and it grows with the prior mean of an arrival under both rules, as
declared: $+1.7$ $[+1.0, +2.6]$, $+4.2$ $[+2.6, +5.8]$ and $+9.5$ points at $0.7$, $0.8$ and $0.9$ under Thompson
sampling over all providers, and $+11.3$ $[+8.9, +13.4]$, $+15.0$ $[+11.5, +18.1]$ and $+16.5$ under the subsample. With
the subsample size it barely moves: $+16.7$ $[+12.5, +20.7]$, $+16.5$ and $+15.5$ $[+11.5, +19.4]$ at 100, 200 and 400;
the declared decrease holds in the point estimates only, and the intervals overlap. The declared falsifier of the
headline, an interval that reaches zero at a prior of $0.8$ or a subsample of 400, did not fire. Under Thompson sampling
the prior buys discovery and exposure together: the share of newcomers served within 40 rounds that exploration adds
falls from $0.60$ $[0.46, 0.74]$ at $0.9$ to $0.32$ $[0.20, 0.42]$ and $0.11$ $[0.05, 0.18]$. Under the subsample that
share is $1.00$ at every level. The sweep was not rerun on held-out seeds.

\begin{table}[tbp]
\centering\small
\caption{Simulation seeded by real data, development seeds 0 to 19, $\tau = 2$. The interaction $I_{23}$ on the ring's
share and the newcomers served within 40 rounds that exploration adds (R2 off), by the prior mean of an arrival and the
size of the subsample. Rows at prior 0.9 and size 200 are the stored cells; their intervals come from this sweep's own
bootstrap and differ in the last digit from Table~\ref{tab:joint}. Brackets: 95\% bootstrap over seeds, paired.}
\label{tab:d3}
\setlength{\tabcolsep}{4pt}
\begin{tabular}{@{}llllll@{}}
\toprule
R3 & prior mean & subsample & ring share R2 off / on & $I_{23}$ (pp) & newcomers served, R3 gain \\
\midrule
TS & 0.7 & -- & 0.3\% / 2.0\% & $+1.7$ [$+1.0$, $+2.6$] & $+0.11$ [$+0.05$, $+0.18$] \\
TS & 0.8 & -- & 0.5\% / 4.7\% & $+4.2$ [$+2.6$, $+5.8$] & $+0.32$ [$+0.20$, $+0.42$] \\
TS & 0.9 & -- & 0.8\% / 10.3\% & $+9.5$ [$+6.3$, $+12.8$] & $+0.60$ [$+0.46$, $+0.74$] \\
SUB & 0.7 & 200 & 1.3\% / 12.5\% & $+11.3$ [$+8.9$, $+13.4$] & $+1.00$ [$+1.00$, $+1.00$] \\
SUB & 0.8 & 200 & 2.8\% / 17.8\% & $+15.0$ [$+11.5$, $+18.1$] & $+1.00$ [$+1.00$, $+1.00$] \\
SUB & 0.9 & 200 & 4.4\% / 20.8\% & $+16.5$ [$+12.5$, $+20.1$] & $+1.00$ [$+1.00$, $+1.00$] \\
SUB & 0.9 & 100 & 4.5\% / 21.1\% & $+16.7$ [$+12.5$, $+20.7$] & $+1.00$ [$+1.00$, $+1.00$] \\
SUB & 0.9 & 400 & 2.9\% / 18.4\% & $+15.5$ [$+11.5$, $+19.4$] & $+1.00$ [$+1.00$, $+1.00$] \\
\bottomrule
\end{tabular}
\end{table}

\emph{What each rule still does.} Exploration keeps its honest-side benefit in every cell: SUB
serves all ten newcomers within 40 rounds and raises mean success in the intent by $+0.224$
$[+0.198, +0.253]$ at R2 off. The mark's collateral is measured: at $\theta = 0.05$ it marks $1.9$
$[0.6, 3.75]$ honest persons per run under TS and $6.5$ $[1.65, 12.8]$ under SUB, almost all of them
holders of attack edges the ring bought, and no newcomer. R2 does not reach a ring that keeps every
funder's share below $\theta$: that ring earns $32{,}849$ $[27{,}611, 37{,}777]$ price units over 200
rounds with R2 on and R3 off, the same as with R2 off, and $27{,}029$ $[22{,}247, 31{,}763]$ when persons
cost 100. Under R2 at that person price re-entry still pays for a returner that buys nothing:
$+2{,}140$ $[+1{,}384, +3{,}075]$ under TS and $+13{,}290$ $[+10{,}102, +16{,}824]$ under SUB. R1 is the rule
whose interaction with exploration is favourable here: on the ring's share it is $-0.5$ $[-0.9, -0.1]$
points under TS at R2 off and $-4.5$ $[-7.2, -1.7]$ at R2 on. On the synthetic graph, where R1 alone
raises the ring's share by $+8.1$ $[+4.7, +11.7]$ points, the interaction is $-8.1$ $[-11.7, -4.7]$.

\emph{What this does not answer.} One returner population per run, with fixed plans: no adaptive or
learning attacker, and build-then-defect is not in the menu. One detection probability ($p = 0.1$),
an unlimited supply of persons and one horizon. The arrival label never expires in the main cells; the label variants are reported above on development seeds
only, and expiry by rounds at $\tau = 2$ only. Rank 20, the levels of $\theta$ and TrustRank were run at $\tau = 2$ only.
Magnitudes differ between the two worlds, and the forest world is the one seeded by real data. A
favourable sign for a rule is a statement about these simulated conditions, not general security.

\begin{table}[tbp]
\centering\small
\caption{Simulation seeded by real data. R1, R2 and R3 in one system: hub ring of ten to standing rank 3,
$\tau = 2$, $p = 0.1$, $\theta = 0.05$, 20 paired seeds, 200 rounds after entry. Newcomers: share of the ten
served within 40 rounds. Ring share: share of the intent's selections that go to ring identities. Payoff:
ring net payoff in price units (10 per fraud, minus fact spend, minus 100 per person beyond the first ten
under R2). Loss: counterparty loss, 10 per fraud. Success: mean true success probability of the intent's
selections. Marked: distinct honest persons marked. TS: Thompson sampling over all providers; SUB:
arrivals-included subsample of 200. Brackets: 95\% percentile bootstrap over seeds
(2,000 resamples in the joint analysis). For the same R1-off development shares,
Run C reports $[0.5, 1.3]$ for R2 off with TS and $[16.3, 24.9]$ for R2 on with SUB
in percent. Bottom rows: paired
interaction contrasts $I_{23}$ at R1 off. The last row is on development seeds; held-out values are in
Table~\ref{tab:heldout}.}
\label{tab:joint}
\setlength{\tabcolsep}{3pt}
\resizebox{\textwidth}{!}{%
\begin{tabular}{@{}lllcccccc@{}}
\toprule
R1 & R2 & R3 & newcomers & ring share & payoff & loss & success & marked \\
\midrule
off & off & off & 0\% & 2.2\% [1.7, 2.8] & 9{,}776 & 10{,}854 & 0.627 & 0 \\
off & off & TS  & 60\% & 0.8\% [0.5, 1.2] & 3{,}835 & 4{,}986 & 0.557 & 0 \\
off & off & SUB & 100\% & 4.4\% [3.5, 5.3] & 22{,}539 & 26{,}100 & 0.851 & 0 \\
off & on  & off & 0\% & 2.2\% [1.6, 2.7] & $-29{,}888$ & 10{,}726 & 0.628 & 0 \\
off & on  & TS  & 58\% & 10.3\% [7.0, 13.7] & 5{,}374 [$-3{,}654$, 14{,}192] & 49{,}756 & 0.490 & 1.9 \\
off & on  & SUB & 100\% & 20.8\% [16.5, 25.1] & 43{,}366 [34{,}606, 52{,}608] & 108{,}020 & 0.700 & 6.5 \\
on  & off & off & 0\% & 2.6\% [2.1, 3.0] & 10{,}850 & 14{,}204 & 0.625 & 0 \\
on  & off & TS  & 59.5\% & 0.7\% [0.5, 0.9] & 2{,}294 & 4{,}163 & 0.559 & 0 \\
on  & off & SUB & 100\% & 2.9\% [2.3, 3.6] & 13{,}552 & 18{,}532 & 0.865 & 0 \\
on  & on  & off & 0\% & 2.5\% [2.0, 3.0] & $-38{,}384$ & 13{,}982 & 0.627 & 0 \\
on  & on  & TS  & 56.5\% & 6.2\% [4.8, 7.6] & $-10{,}660$ & 36{,}254 & 0.523 & 0.1 \\
on  & on  & SUB & 100\% & 14.7\% [12.6, 16.9] & 19{,}472 & 96{,}456 & 0.760 & 0.45 \\
\midrule
\multicolumn{3}{@{}l}{$I_{23}$, TS}  & $-2.0$ [$-8.0$, $+4.5$] pp & $+9.5$ [$+6.2$, $+12.9$] pp & $+41{,}204$ [$+28{,}478$, $+52{,}997$] & $+44{,}896$ & $-0.068$ & \\
\multicolumn{3}{@{}l}{$I_{23}$, SUB} & 0 & $+16.5$ [$+12.4$, $+20.2$] pp & $+60{,}491$ [$+41{,}199$, $+77{,}149$] & $+82{,}046$ & $-0.153$ & \\
\multicolumn{3}{@{}l}{$I_{23}$, TS, $\tau = 0$ / $\tau = 10$} & & $+26.2$ / $+2.9$ pp & & & & \\
\bottomrule
\end{tabular}}
\end{table}

\subsubsection*{Probation}\label{sec:probation}

\emph{Simulation seeded by real data.} Probation inside R3: an arrival serves at most one deal per round in a
context until it has three successful deals there, and two failed deals before that suspend it in the context,
a probation $(c_0, g, n) = (1, 3, 2)$. Nine variants, the stored rule set and eight rules, were declared before any
forest run and screened on seeds 0 to 4 at $\tau = 2$ with R2 on, in three cells each (Table~\ref{tab:probvariants});
the selection rule, declared with them, reads the returner's share of selections first and payoff second. With
every rule off the new code reproduces the stored joint runs element by element on ten cells. The chosen rule was
then run on development seeds 0 to 19, and its predictions for held-out seeds 100 to 119 were written before
those runs.

\begin{table}[tbp]
\centering\small
\caption{Simulation seeded by real data. The nine declared variants on the screen (seeds 0 to 4, $\tau = 2$, R2 on).
Share: returner share of selections for the hub ring under Thompson sampling over all providers (TS), the hub ring
under the subsample (SUB) and an edgeless zero-spend returner under the subsample. $\pi^*$: break-even identity
price in price units with every identity charged, same three cells. Served: honest newcomers served within 40 rounds, TS / SUB.}
\label{tab:probvariants}
\setlength{\tabcolsep}{3pt}
\resizebox{\textwidth}{!}{%
\begin{tabular}{@{}llllll@{}}
\toprule
variant & rule & share & $\pi^*$ & served & verdict \\
\midrule
base & stored rule set & 10.4\% / 18.0\% / 3.8\% & 151 / 208 / 233 & 66\% / 100\% & the conflict \\
T1 & one deal per round until 3 successes & 0.2\% / 0.4\% / 0.1\% & 9 / 26 / 53 & 68\% / 100\% & share removed \\
T3 & same, three deals per round & 0.4\% / 1.2\% / 0.2\% & 17 / 27 / 71 & 66\% / 100\% & share removed \\
P1 & T1 and suspension after 2 failed deals & 0.1\% / 0.1\% / 0.0\% & 6 / 12 / 19 & 68\% / 100\% & chosen \\
P2 & 2 per round, 5 successes, suspension after 3 & 0.3\% / 0.6\% / 0.1\% & 13 / 20 / 36 & 60\% / 100\% & dominated by P1 \\
D1 & P1 with label loss in place of suspension & 0.2\% / 0.1\% / 0.0\% & 9 / 12 / 19 & 68\% / 100\% & slightly weaker under TS \\
L & a mark burns the label of linked identities & 7.9\% / 0.1\% / 3.8\% & 139 / 50 / 233 & 66\% / 100\% & edgeless returner untouched \\
E & adaptive prior for strangers & 0.1\% / 0.4\% / 0.3\% & 22 / 36 / 108 & 32\% / 100\% & honest newcomers lose service \\
T1x & T1 and a label expiring after 10 selections & 0.3\% / 1.4\% / 0.3\% & 9 / 27 / 57 & 68\% / 100\% & newcomers leave the explored pool \\
\bottomrule
\end{tabular}}
\end{table}

\paragraph{Development and held-out seeds.} With probation the ring's share under both rules is $0.1\%$ and $0.1\%$
(TS and SUB), against $10.3\%$ and $20.8\%$ without it, and the interaction $I_{23}$ is $+0.1$ $[+0.0, +0.2]$ and $+0.1$
$[+0.1, +0.2]$ points. On held-out seeds (Table~\ref{tab:probheld}) the shares are $0.1\%$ and $0.2\%$, against
$14.5\%$ and $26.1\%$ without it, and $I_{23}$ is $+0.1$ $[-0.0, +0.2]$ and $+0.1$ $[+0.0, +0.2]$ points. Exploration
keeps its benefit: the subsample serves all ten newcomers within 40 rounds, and Thompson sampling serves $74.5\%$ of
them on held-out seeds, $7.5$ $[2.5, 14.0]$ points more than without probation, with mean success $+0.103$
$[+0.081, +0.123]$ (TS) and $+0.243$ $[+0.208, +0.270]$ (SUB) above the stored rule set. A ring that registers a new
identity after every strike-out keeps $1.3\%$ and $3.5\%$ of selections ($1.5\%$ and $4.1\%$ held-out), and a voluntary
whitewasher with free identities keeps $2.5\%$ and $3.6\%$ ($3.1\%$ and $4.2\%$ held-out, against $24.5\%$ and $39.7\%$
without probation) and still earns $12{,}324$ and $18{,}178$ price units over 200 rounds while identities are free. The
observed frauds per identity fall to $1.23$ and $1.82$ (against $15.39$ and $23.31$), and an identity price
of 20, the sufficient price $x\ell_0$ of Proposition~\ref{prop:freshstart}(v), gives every tested returner a negative mean payoff: the highest pooled break-even price is about $19.73$, for the edgeless returner on held-out seeds under the subsample, where 15 of 20 seeds pay exactly zero at 20 and the mean is $-3.0$ price units per run (the edgeless
returner, $16.9$ and $19.3$ on development seeds and $18.2$ and $19.7$ held-out; the whitewasher, $10.4$ and $11.0$), against 137 to 244 without probation on development seeds ($136.5$ and $232.2$ for the edgeless returner, $185.1$ and $243.8$ for the whitewasher; $119.9$ to $243.0$ held-out), every identity charged. Without probation the edgeless returner is the stored zero-spend returner, whose star edges carry no standing. Against the
re-registering ring the mark's collateral under the subsample rises to $22.7$ $[0.75, 45.7]$ honest persons per run
($7.75$ $[0.10, 22.75]$ held-out). About 2\% of honest newcomers are suspended (0.05 to 0.35 of ten per run), and
under Thompson sampling $27\%$ of them complete probation within 40 rounds ($37\%$ held-out).

\begin{table}[tbp]
\centering\small
\caption{Simulation seeded by real data, held-out seeds 100 to 119, $\tau = 2$, 20 seeds, 95\% percentile bootstrap,
paired. Returner share of selections; R2 on unless stated. $\pi^*$: break-even identity price with every identity
charged. Without probation the edgeless returner is the stored zero-spend returner, whose star edges carry no standing.}
\label{tab:probheld}
\setlength{\tabcolsep}{3pt}
\resizebox{\textwidth}{!}{%
\begin{tabular}{@{}llll@{}}
\toprule
returner & R3 & stored rule set & with probation \\
\midrule
hub ring to rank 3 & TS & 14.5\% [11.5, 16.9] & 0.1\% [0.1, 0.2] \\
hub ring to rank 3 & SUB & 26.1\% [22.5, 29.0] & 0.2\% [0.1, 0.2] \\
zero-spend, no edges & TS / SUB & 0.6\% / 3.5\% & 0.1\% / 0.1\% \\
ring that re-registers every struck-out identity & TS & not in the stored menu & 1.5\% [1.2, 1.9] \\
same & SUB & not in the stored menu & 4.1\% [3.5, 4.7] \\
voluntary whitewasher, identities free, R2 off & TS & 24.5\% [20.1, 28.3] & 3.1\% [2.5, 3.6] \\
same & SUB & 39.7\% [33.5, 45.5] & 4.2\% [3.6, 4.8] \\
\addlinespace
$I_{23}$ on returner share (points) & TS / SUB & $+13.7$ / $+23.0$ & $+0.1$ [$-0.0$, $+0.2$] / $+0.1$ [$+0.0$, $+0.2$] \\
$\pi^*$, edgeless returner / whitewasher & TS / SUB & 119.9 / 223.3; 185.1 / 243.0 & 18.2 / 19.7; 10.4 / 11.0 \\
newcomers served within 40 rounds & TS & 67.0\% & 74.5\%, paired $+7.5$ [$+2.5$, $+14.0$] \\
\bottomrule
\end{tabular}}
\end{table}

\paragraph{Predictions and verdicts.} H1 (share): held for the hub ring and the edgeless returner; held for the
re-registering ring under Thompson sampling; \emph{failed} for it under the subsample, where $4.1\%$ is above the level
of R2 alone and above the predicted 3\%: a returner that keeps re-registering is bounded by its slots times the cap
per round, not removed. H2 (interaction): held. H3 (discovery kept): held. H4 (honest cost): held in 8 of 10 cells,
with 0.30 and 0.35 newcomers struck out per run in two cells against a limit of 0.3. H5 (payoff): a break-even price of
at most 20 held and the payoff at a price of 100 is below zero everywhere; the whitewasher's predicted share (at most
3\%) and price (at most 10) were missed. No falsifier fired. Not tested on held-out seeds: $\tau = 0$, a late honest
cohort, and a cap without suspension. The alternatives that fail on the screen: a mark that burns the label of
linked identities is evaded by a returner with no edges; an adaptive prior for strangers removes the returner and
halves the honest newcomers served under Thompson sampling (32\% against 66\%, five seeds). Adding a label that
expires after 10 selections to the cap (T1x) does no better against the ring than the cap alone and takes the honest
newcomers out of the explored pool; without the cap an expiring label leaves the interaction unchanged
(Appendix~\ref{sec:joint}).

\subsection{The price of a fresh start}\label{sec:freshstart}

The conflict of \S\ref{sec:joint} turns on the selections a selection rule gives a fresh identity before evidence
about it accumulates. This subsection states a sufficient price condition for re-entry under an exposure bound,
gives the bound that probation supplies, and reports the stored runs of \S\ref{sec:joint} as finite-run
measurements, separately from the proposition. The price condition is sufficient and has no converse; an example
below shows the delay of revocation changing the sign of profit under it.

\paragraph{Setting.} One context, rounds $1, \dots, H$. The signal is the transaction: a deal with an
honest provider of quality $q$ satisfies its counterparty with probability $q$, and a satisfied
counterparty comes back, so the record that discovery reads is the provider's repeat deals with
independent counterparties. A dissatisfied counterparty does not come back, or tells its agent. A
\emph{fraud} is a deal in which the provider takes a payment worth at most $x$ and delivers nothing; it never
produces a repeat deal. The mechanism registers a fraud, a \emph{detection}, independently with
probability $p$. Revocation is scheduled $\tau$ rounds later, subject to the reach rule below. For (ii) and (iii) we require
$p < 1$. A failed deal is observed, but registering it as fraud, and so revoking, needs attribution: honest
providers of quality $q < 1$ also fail. A
coalition registers identities of zero quality by an adaptive policy, and each registration costs it
$c_{\mathrm{id}} = f + c_{\mathrm{person}}$, its fact spend and the price of a person, which it does not recover.
Under \emph{passive} renewal a slot gets a fresh identity only when its identity is revoked, as for the returners
of \S\ref{sec:joint}; under \emph{active} renewal also by abandoning an identity at any time.

\emph{Exposure.} Index the coalition's possible registration decisions chronologically, $i = 1, \dots, K$ with $K$
finite, padding with unused decisions. Let $\mathcal{G}_i$ be the information and private randomization available
at decision $i$ and $R_i \in \{0, 1\}$ the decision to register, which is $\mathcal{G}_i$-measurable. The
\emph{exposure} $L_i$ of identity $i$ is the number of selections it receives from its registration to its final
departure or the horizon, with revocation and every other rule in force, and $L_i = 0$ when $R_i = 0$; $F_i \le
L_i$ is the number of its frauds. $N = \sum_i R_i$ is the number of identities registered.

\emph{Assumptions.} (E1, exposure bound) There is a finite $\ell$ with $\mathbb{E}[L_i \mid \mathcal{G}_i] \le R_i
\ell$ for every decision of every admitted policy, under all later behaviour, feedback, revocation and changes in
the candidate pool. Write $\ell=\ell_H$ at horizon $H$. A uniform bound $\sup_H\ell_H<\infty$ gives
a common sufficient price $x\sup_H\ell_H$ for fixed $x$. (E2) The coalition is risk neutral, each fraud
yields at most $x\ge0$, each registration costs $c_{\mathrm{id}}\ge0$ and all other costs are nonnegative.
(E3) For claims (ii) and (iii), start with $M$ fresh identities and an empty revocation queue. Fix $M,L,p$
across horizons. Each identity gets at most $L$ selections on every path, $L$ an integer. Detection flags
are independent Bernoulli draws with $0<p<1$, independent of the history at birth. Renewal is passive.

(E1) is an assumption about the selection rule and the policy class, not a property of a learner. An optimistic
prior does not give a bad arm a finite allowance of selections over its life: under Thompson sampling the
selections of a suboptimal arm grow with the logarithm of the horizon \citep{kaufmann2012}, and standing alone
supplies no horizon-independent cap. The continuous-arrival count $N_{\mathrm{det}} + N_\tau$ in
\S\ref{sec:q4closed} uses (A2) and (A3). Finite-run means under one policy do not establish (E1). A mechanism can enforce one.

\paragraph{Probation.} A selection rule has a probation $(c_0, g, n)$ if an arrival serves at most $c_0$ deals per
round until it has $g$ successful deals and is suspended after $n$ failed ones before that.

\begin{proposition}[A sufficient price]\label{prop:freshstart}
\leavevmode
\begin{enumerate}[label=(\roman*), leftmargin=*, itemsep=1pt, topsep=2pt]
  \item \emph{The price.} Under (E1) and (E2), for every admitted policy, revocation reach, detection probability
    and delay, the expected receipts from the identities registered within the horizon, net of their registration
    and of any other cost, satisfy
    \[
      \mathbb{E}[\Pi^{\mathrm{new}}_H] \le (x\ell - c_{\mathrm{id}})\,\mathbb{E}[N].
    \]
    Hence $c_{\mathrm{id}} \ge x\ell$ is sufficient for $\mathbb{E}[\Pi^{\mathrm{new}}_H] \le 0$, and the
    expectation is negative if $c_{\mathrm{id}} > x\ell$ and $\mathbb{E}[N] > 0$. No converse holds: the bound
    $\ell$ need not be attained, and for $c_{\mathrm{id}} < x\ell$ the sign of profit can depend on $p$, $\tau$ and
    the policy. If the coalition holds identities when the analysis starts, with remaining aggregate exposure
    $L_0$, then $\mathbb{E}[\Pi^{\mathrm{total}}_H] \le x\,\mathbb{E}[L_0] + (x\ell - c_{\mathrm{id}})\,
    \mathbb{E}[N]$; their past cost is sunk and is not charged again. This bounds the receipts of the new
    identities. If a registration can raise the exposure of identities already held, with increase $\Delta_i$
    caused by decision $i$ and $\mathbb{E}[\Delta_i \mid \mathcal{G}_i] \le R_i\delta$, the same argument gives
    $\mathbb{E}[\Pi^{\mathrm{total}}_H] \le x\,\mathbb{E}[L_0^{\mathrm{none}}] + (x(\ell + \delta) -
    c_{\mathrm{id}})\,\mathbb{E}[N]$, where $L_0^{\mathrm{none}}$ is the held identities' exposure without
    registrations, and $c_{\mathrm{id}} \ge x(\ell + \delta)$ is sufficient. Under the repeat-deal signal a
    zero-quality identity creates no repeat deal for another, but a change in the candidate pool can still move
    held exposure.
  \item \emph{Memory, when revocation reaches one identity.} Under (E3), if a detection revokes only the identity
    whose fraud it registers, each slot registers a number of identities with mean at most $(1-p)^{-L}$, and the
    coalition's expected frauds over any horizon are at most $M L (1-p)^{-L}$.
  \item \emph{Recycling, when the mark reaches the coalition.} Under (E3), a generation consists of
    $M$ identities registered together. Suppose each detection targets its originating generation.
    The first effective revocation replaces all $M$ identities and cancels the generation's remaining
    pending signals. If $G(H)$ counts generations started by round $H$ and $F(H)$ counts frauds, then
    $\mathbb{E}[G(H)]\le(1-p)^{-ML}$ and $\mathbb{E}[F(H)]\le ML(1-p)^{-ML}$. Thus
    $\mathbb{E}[F(H)]/H\to0$. The fraud bound is $(1-p)^{-(M-1)L}$ times the bound in (ii).
  \item \emph{Participation and keeping a name.} Let $V^{\mathrm{net}}_H$ be the expected net value to an honest
    newcomer of serving from a fresh record over the horizon, before the entry price: receipts less service and
    operating costs and expected bond losses, under one stated discount convention; and $V_{\mathrm{out}}$ the
    value of its outside option. (a) A risk-neutral honest newcomer who enters on a tie registers exactly when $V^{\mathrm{net}}_H -
    c_{\mathrm{id}} \ge V_{\mathrm{out}}$. (b) With (i), every price with $x\ell \le c_{\mathrm{id}} \le
    V^{\mathrm{net}}_H - V_{\mathrm{out}}$ leaves the re-entry of (i) no positive expected profit and admits the honest newcomer.
    The window is sufficient. Its left end is not necessary, since $\ell$ need not be attained, and if the window
    is empty this construction fails without showing that no other mechanism separates the two. Gross receipts $W_H$ bound entry value from above under these nonnegative costs.
    (c) At the same decision time compare expected net continuation values under honest service
    from a record of $h$ repeat deals and a fresh record. If $V(h)\ge V(0)$, keeping the name yields
    an advantage $V(h)-V(0)+c_{\mathrm{id}}\ge c_{\mathrm{id}}$ over a fresh start. This
    compares two honest continuations. It does not show that honest continuation beats building a record and then
    defecting, mixing honest service with fraud, selling the identity, or exiting.
  \item \emph{Probation.} Under a probation $(c_0, g, n)$ with outcomes observed at the end of each round, an
    identity that never succeeds is selected at most $\ell_0 = n + c_0 - 1$ times whatever the learner, and at
    most $\ell_r = n - 1 + c_0(r + 1)$ times if outcomes arrive $r$ rounds late; outcomes are observed without
    error. So (E1) holds with $\ell =
    \ell_r$ on the class of policies whose identities never succeed, and by (i) $c_{\mathrm{id}} \ge x\ell_r$ is
    sufficient against them. If failures can go unrecorded, suppose each failure is recorded with conditional
    probability at least $p_f > 0$ given the history just before its recording is decided, earlier recordings included; independent recording
    with probability $p_f$ is a special case. Then (E1) holds on the same class with $\ell = n/p_f - 1 +
    c_0(r + 1)$. A marginal probability $p_f$ is not enough (see the proof). If a slot is refilled only at a round boundary, a coalition of $M$ slots takes at
    most $M c_0$ deals per round from identities on probation. For the loss calculation, assume a bond is returned on graduation and forfeited on suspension.
    Take $c_0=1$ and continue offers until either threshold is reached, with independent
    Bernoulli$(q)$ outcomes resolved in order. The probability of eventual forfeiture is
    $\Pr(\mathrm{Bin}(g + n - 1, q) < g)$, an upper bound on the probability of forfeiture by any finite horizon.
\end{enumerate}
\end{proposition}

\begin{proof}
(i) Every fraud is a selection, so $F_i \le L_i$, and the realized accounting gives $\Pi^{\mathrm{new}}_H \le
\sum_{i \le K} (xF_i - c_{\mathrm{id}} R_i)$, the other costs being nonnegative. For each decision,
$\mathbb{E}[xF_i - c_{\mathrm{id}} R_i \mid \mathcal{G}_i] \le x\,\mathbb{E}[L_i \mid \mathcal{G}_i] -
c_{\mathrm{id}} R_i \le (x\ell - c_{\mathrm{id}}) R_i$ by (E1), since $R_i$ is $\mathcal{G}_i$-measurable. Taking
expectations and summing over $i$ gives the bound; no independence between identities is used. For identities
already held, each of their frauds is one of the $L_0$ remaining selections and no registration is charged. With
spillover, $L_0 = L_0^{\mathrm{none}} + \sum_i \Delta_i$, and summing $\mathbb{E}[x\Delta_i \mid \mathcal{G}_i] \le
xR_i\delta$ over $i$ adds $x\delta\,\mathbb{E}[N]$ to the bound.

(ii) Attach to each identity $L$ independent detection flags, each equal to one with probability $p$, the $k$-th
deciding whether its $k$-th fraud is detected. The identity makes at most $L$ frauds by (E3), so it is revoked only
if one of its flags is one, which has probability at most $1 - (1-p)^{L}$ given the past. Under passive renewal a
slot receives a new identity only after a revocation, so the number of identities per slot is dominated by a
geometric variable with success probability $(1-p)^{L}$ and has mean at most $(1-p)^{-L}$. Each identity makes at
most $L$ frauds and there are $M$ slots.

(iii) At the birth of each generation attach $ML$ fresh independent flags, one per potential fraud.
Conditional on its birth history, all are zero with probability $a=(1-p)^{ML}$. On this event the
generation is final because earlier signals have been cancelled. For $j\ge1$ this gives
\[
  \Pr(G(H)\ge j+1)\le(1-a)\Pr(G(H)\ge j).
\]
Summing the tail gives $\mathbb{E}[G(H)]\le1/a$. Pathwise $F(H)\le ML G(H)$, so
$\mathbb{E}[F(H)]/H\le ML/(aH)\to0$ for fixed $M,L,p$. On an infinite continuation where every
generation completes all $ML$ frauds before any replacement and each detected generation is eventually
replaced, the total number of generations is geometric with parameter $a$ and expected total frauds
equal $ML/a$. Both bounds (ii) and (iii) extend to $p=0$. Claim (i) allows $p\in[0,1]$ under (E1) and (E2).

(iv) Part (a) compares entry net of the price with the outside option. Part (b) combines (a) with (i).
For (c), write $V(h)=W(h)-S(h)-B(h)+T(h)$ for receipts less service and operating costs and
expected losses, plus terminal value, all discounted to the same date and counted once. The original
acquisition cost is sunk. Keeping the name yields $V(h)$ and a fresh start yields $V(0)-c_{\mathrm{id}}$.
Keeping is strictly preferable exactly when $V(h)-V(0)+c_{\mathrm{id}}>0$, with indifference at equality.
To see why gross demand alone is insufficient, consider a case outside the hypothesis of (iv)(c).
Gross receipts of 20 and 10 with costs of 16 and 2, respectively, and zero losses and terminal values
give $V(h)=4<8=V(0)$. At price 1, keeping yields 4 and restarting yields 7. At price 4 they tie.

(v) Before its $n$-th observed failure an identity has at most $n - 1$ failures on record, and in the round in
which the $n$-th falls it serves at most $c_0$ deals, all of which fail for an identity that never succeeds, so it
serves at most $(n - 1) + c_0$ deals in total; if outcomes are observed $r$ rounds late it serves at most $c_0$
deals in each of the $r$ further rounds before the suspension, at most $n - 1 + c_0(r + 1)$ in all. The bound
holds on every path, hence in conditional expectation, and (i) applies with $\ell = \ell_r$.

For unrecorded failures, order the identity's deals, all of which fail. Let $T$ be the index of its $n$-th recorded
failure, infinite if there is none, and $L' = \min(T, L_i)$, which is finite because the horizon is. Let
$\mathcal{F}_{k-1}$ be the history just before the recording of the $k$-th deal is decided, $\mathcal{G}_i$, the earlier recordings and the
existence of that deal included; recordings within a round are taken in order. The event
$\{L' \ge k\}$, that the $k$-th deal takes place and fewer than $n$ earlier ones were recorded, is
$\mathcal{F}_{k-1}$-measurable. At most $n$ of the first $L'$ failures are recorded, so summing the conditional
probabilities over $k$ gives $p_f\,\mathbb{E}[L' \mid \mathcal{G}_i] \le n$. After deal $T$ the identity serves at
most $c_0 - 1$ more deals in that round and $c_0$ in each of $r$ further rounds, so $\mathbb{E}[L_i \mid
\mathcal{G}_i] \le R_i\,(n/p_f - 1 + c_0(r + 1))$. The conditional hypothesis is needed. With $n = 2$, $c_0 = 1$,
$r = 0$ and ten rounds, let one fair coin decide whether all failures are recorded or none. Each potential failure is recorded
with marginal probability $1/2$, and the identity serves two or ten deals, six in expectation, above the $4$ that the
formula gives at $p_f = 1/2$.

The cap per round is
$c_0$ per identity on probation, and a slot refilled only at a round boundary holds one identity per round. For
$c_0=1$, draw $g+n-1$ independent potential outcomes in advance. Reveal them in order until
$g$ successes or $n$ failures, whichever comes first. One threshold must be reached by the last draw.
Suspension occurs exactly when the full sequence contains fewer than $g$ successes. Forfeiture by
a finite horizon implies eventual forfeiture under this continuation.
\end{proof}

\emph{Scope of claim (v).} The bound concerns identities that never succeed and so never graduate. An identity that
earns $g$ successes and then defects is outside it, and so is any policy that mixes honest service with fraud. The
per-round cap needs the slot rule: a cap attached to a name alone could be passed by opening several names in one
round where the model permits it; in the simulator a slot is refilled at the round boundary. At a finite horizon
some bonds remain unresolved. The cost of participation includes expected bond losses under the
specified settlement rule, carrying costs and service costs.

\emph{What is machine-checked.} A Lean development checks the counting statements of claim (v): the bound $n - 1 +
c_0(r + 1)$ on the deals of an identity that never succeeds, for every $r$, the bound $M c_0$ on the deals of $M$
capped slots in one round, the arithmetic of the sufficient price, and the identity between the stopping rule and
the binomial tail for $c_0 = 1$ with its two printed values. It also checks the deterministic inequality behind (i)
for a finite list of identities whose exposure is at most the bound. It does not check the conditional-expectation
argument, the independence assumptions, or that the simulator's timing matches the formal model. The last is
compared on 56 runs over four probation settings: 10{,}561 coalition identities within the exposure bound, 1{,}958
coalition rounds within $M c_0$, 560 honest newcomers' suspensions equal to the rule replayed on their own
outcomes.

\paragraph{Delay can change the sign of profit below the sufficient price.} Let an identity be allowed at most ten
frauds, one per round while it is eligible, each worth one and detected independently with probability $p = 1/2$,
at an identity price of three. If revocation is immediate, the identity is revoked at its first detected fraud, of
index $G$, and makes $\mathbb{E}[\min(G, 10)] = \sum_{k=1}^{10} (1-p)^{k-1} = 2(1 - 2^{-10}) = 1.998046875$ frauds,
for an expected profit of $-1.001953125$. If revocation is delayed long enough for all ten, the profit is $10 - 3
= 7$. The price, the exposure bound of ten and the detection probability are unchanged, and the price of three is
below the sufficient price of ten, so there is no conflict with claim (i): the claim is silent below $x\ell$. The
same episode shows why claim (iii) has no positive rate: with $M = L = 1$, $p = 1/2$ and immediate revocation,
every generation makes its one fraud, $\mathbb{E}[F(H)] = \sum_{j=1}^{H} p^{j-1} = 2(1 - 2^{-H})$, and
$\mathbb{E}[F(H)]/H \to 0$. Both are exact fixtures of the test suite (\texttt{joint/test\_fresh\_start\_fixtures.py}). The Lean development checks the arithmetic of the first, and the closed form and the bound of $2$ for the second.

With probation $(1, 3, 2)$ and outcomes read at the end of the round the exposure bound is $\ell_0 = 2$ and the
sufficient price $x\ell_0 = 20$: an identity makes $1.23$ and $1.82$ frauds under Thompson sampling and the
subsample, against $15.39$ and $23.31$ without it, and a returner with no facts breaks even at an identity price
of $16.9$ and $19.3$ (held-out $18.2$ and $19.7$), against 137 and 232 for the same returner without probation,
with every identity charged. With outcomes read five rounds late the
bound is $\ell_5 = 7$ and the sufficient price 70; the probation runs here read outcomes at the end of the round.
For probation continued to a decision, the model gives a bond loss probability of
$1.4\%$ at quality $0.95$ and $35\%$ at quality $0.7$, with every outcome observed. If each satisfied counterparty
returns independently with probability $0.9$ and a deal without a return counts as failed, a newcomer of quality
$0.95$ succeeds visibly with probability $0.855$, and the probability of forfeiture is $\Pr(\mathrm{Bin}(4, 0.855) < 3) = 10.3\%$. In the finite runs with high-quality newcomers,
the observed suspension rates range from $0.5\%$ to $3.5\%$
(Appendix~\ref{sec:probation}).

With identity-level revocation the expected fraud bound is $ML(1-p)^{-L}$. In (iii) the first
effective revocation of the current generation renews all slots with fresh caps. In the simulator
a mark can instead reach a subset of slots, so (iii) is conditional on full replacement. Both bounds
need (E3). For $M = 10$, $L = 15$ and $p = 0.1$ the probability at birth of an undetected generation is at least
$0.9^{150}$, about $10^{-7}$, with equality if all 150 opportunities are always used on the no-detection
path. Absorption can therefore be slow under full use. These are the cheap pseudonyms of
\citet{friedman2001}, with the dues measured in selections and stated as a price.

\begin{figure}[tbp]
\centering
\includegraphics[width=\textwidth]{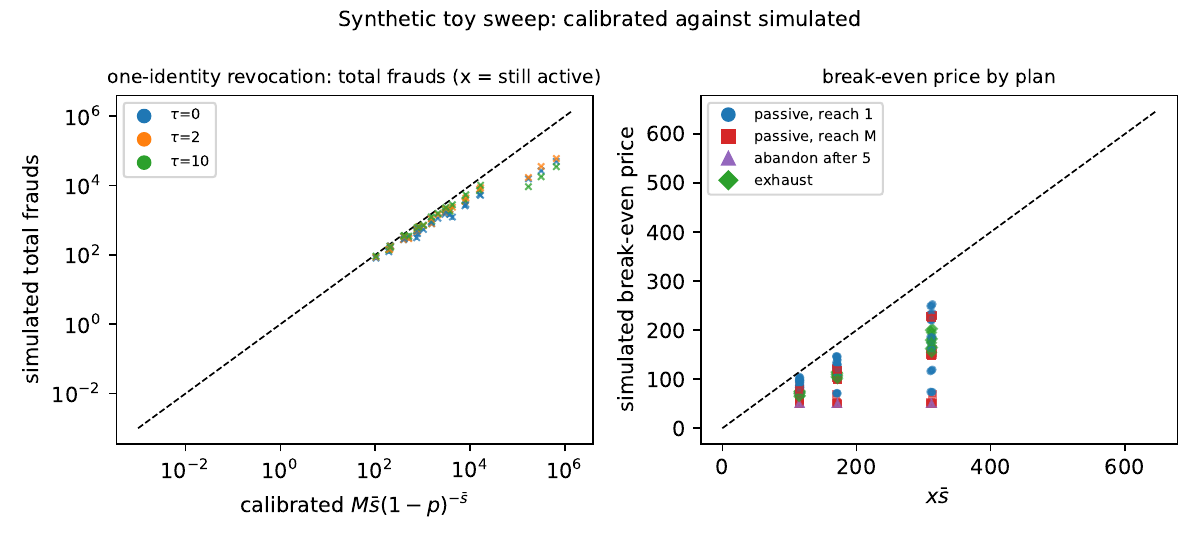}
\caption{Synthetic toy sweep: simulated against calibrated quantities over $M \in \{5, 10, 20\}$, $p \in \{0.05,
0.1, 0.2\}$, three prior strengths and three delays, 20 seeds each, 1{,}000 rounds. Left: total frauds under
one-identity revocation against $M\bar s(1-p)^{-\bar s}$. Right: simulated break-even price against $x\bar s$.
$\bar s$ is the mean selections of an unrevoked identity within the horizon, not a bound.}
\label{fig:toy}
\end{figure}

\paragraph{Finite-run measurements from the stored runs.} \emph{Simulation seeded by real data, forest world, 20
seeds paired across the delays, R1 off, 200 rounds} (Table~\ref{tab:freshstart}). The quantities below are means
under one fixed returner policy with revocation active. They describe that policy in that horizon and are neither
the exposure bound of (E1) nor a measurement of what an identity would receive without revocation. Notation:
$\hat s$ is frauds per identity used, a ratio of totals over seeds with every identity in the denominator;
$\hat f$ is fact spend per identity used. For a fixed policy with $F$ frauds, fact spend $C$, $N$ identities used
and $M$ initial identities, the fee at which the mean payoff is zero is $(x\,\mathbb{E}F - \mathbb{E}C)/
\mathbb{E}N = x\hat s - \hat f$ if every identity is charged (entrant accounting) and $(x\,\mathbb{E}F -
\mathbb{E}C)/\mathbb{E}(N - M)$ if only identities beyond the first $M$ are charged (renewal accounting). Both are
ratios of means, with the bootstrap recomputing the ratio inside each resample of seeds; neither is the mean of
per-run ratios; both hold the policy and its exposures fixed while the fee varies; a negative value means the
fixed plan loses with identities free; and the renewal fee is undefined where no identity is recruited beyond the
first $M$, which is reported as such. The returner of \S\ref{sec:joint} renews passively, and each mark refills
about six of its ten slots, not all of them.
\begin{itemize}[leftmargin=*, itemsep=1pt, topsep=2pt]
  \item \emph{Frauds per identity by delay.} With the mark, an identity makes $14.79$, $15.39$ and $15.18$ frauds
    at $\tau = 0$, $2$ and $10$ under Thompson sampling and $23.06$, $23.31$ and $23.05$ under the subsample;
    under standing, which does not learn, it makes $1.86$, $3.63$ and $9.42$, set by the revocation clock. Without
    the mark the delay matters under Thompson sampling as well: $11.88$, $14.33$ and $15.49$, a rise of $3.62$
    $[2.21, 5.21]$ from $\tau = 0$ to $\tau = 10$.
  \item \emph{The break-even fee of the fixed returner.} With every identity charged it is $108.3$ $[80.0,
    134.8]$, $113.5$ $[86.2, 140.5]$ and $114.9$ $[93.3, 136.5]$ price units at the three delays under Thompson
    sampling and $188.4$, $191.4$ and $192.4$ under the subsample; with the first ten exempt it is $109.6$, $117.1$
    $[88.3, 143.0]$ and $125.6$, and $189.9$, $195.6$ $[177.6, 214.4]$ and $204.3$. From $\tau = 0$ to $\tau = 10$ the first moves
    by $6.5$ $[-2.1, 16.7]$ and $4.1$ $[-2.5, 12.7]$ and the second by $16.0$ $[7.7, 26.0]$ and $14.4$ $[7.3, 23.9]$, while
    the ring's share of selections changes sevenfold. Under standing the delay changes the sign: $-25.1$ $[-47.9,
    -2.3]$ at $\tau = 0$ and $61.2$ $[37.7, 82.4]$ at $\tau = 10$ (first ten exempt; $-24.6$ and $55.7$ with every
    identity charged; three of twenty seeds recruit no identity beyond the first ten). For a returner that buys no
    facts the fee is $136.5$ under Thompson sampling and $232.2$ under the subsample with every identity charged, and
    $200.9$ and $260.1$ with the first ten exempt (137 and 232, 201 and 260 where rounded elsewhere).
  \item \emph{The fact price enters one for one.} With every identity charged this is the identity $x\hat s -
    \hat f$. Admitting only costlier facts (R1) raises the fact spend per identity; under Thompson sampling the
    fall of the fee with the first ten exempt differs from the rise in $\hat f$ by $-12$ $[-34, 12]$, $-5$ $[-19,
    10]$ and $-15$ $[-31, 2]$ price units at $\tau = 0$, $2$ and $10$. Under standing it departs by $59$ $[33,
    92]$ at $\tau = 10$, where revocation ends an identity.
  \item \emph{With and without the mark.} Under Thompson sampling without the mark, the ring's selections per 40
    rounds rise and then fall (58, 125, 148, 106, 61); with the mark they rise in every bin (69, 531, 1,113,
    1,525, 1,738). For orientation, the bound of claim (ii) at $M = 10$, $L = 15$ and $p = 0.1$ is about 729; the
    learner has no hard cap, so this is a calibration.
  \item \emph{The ring's share against the delay.} The inverse of its share of selections is $3.76$, $9.67$ and
    $26.86$ at $\tau = 0$, $2$ and $10$ under Thompson sampling and $1.75$, $4.80$ and $13.18$ under the
    subsample. Three delays cannot establish a functional form; the value at $\tau = 2$ departs from the chord
    through the other two by $1.28$ $[-0.07, 4.16]$ and $0.77$ $[0.39, 1.21]$.
  \item \emph{Under active renewal the mark is irrelevant.} A returner that buys nothing and abandons each
    identity after five frauds holds $6.7\%$ $[4.5, 8.8]$ of selections under Thompson sampling and $26.1\%$
    $[21.6, 30.3]$ under the subsample, with or without the mark ($+0.0$ points), and at a person price of $100$,
    with the first ten exempt, it still earns $18{,}112$ and $87{,}948$ price units over 200 rounds.
\end{itemize}
\emph{Toy sweep.} \emph{Synthetic, no forest:} 81 cells over $M \in \{5, 10, 20\}$, $p \in \{0.05, 0.1,
0.2\}$, three prior strengths and three delays, 20 seeds, 1{,}000 rounds (Figure~\ref{fig:toy}). The mean
selections of an unrevoked identity within the horizon, $\bar s$, are 11.5, 17.1 and 31.1 at the three prior
strengths, flat in $M$. The simulated break-even price is at or below $x\bar s$ for every plan run in a cell, at
0.30 to 0.68 of it on average by plan: revocation cuts exposure short, so the price $x\bar s$ is not attained, and
the predeclared ordering of plans did not hold, since passive renewal came closer to $x\bar s$ than the exhausting
plan. With one-identity revocation, total frauds stay below $M\bar s(1-p)^{-\bar s}$ in 81 of 81 cells within the
horizon; $\bar s$ is a mean and not a cap (standard deviation 1.4 to 1.9) and most runs are still active at
1{,}000 rounds, so this is a calibration of claim (ii) within the horizon and not a test of it. With coalition
revocation the take within the horizon falls with the delay in 26 of 27 cells and does not fall with detection in
27 of 27: over these horizons, far short of absorption, faster revocation raises the take and more detection
does not lower it.

Claim (iv) is examined in the simulated system in Appendix~\ref{sec:runa}, with gross routed value in place of
net value: gross value exceeds the seed-specific threshold for nearly all honest newcomers where the platform explores, and the
gross proxy for monotonicity fails at short records under Thompson sampling.

\begin{table}[tbp]
\centering\small
\caption{Simulation seeded by real data, forest world, the returner of \S\ref{sec:joint}, R1 off, R2 on,
20 seeds paired across the delays, 200 rounds. $\hat s$: observed frauds per identity used (ratio of totals over
seeds, every identity in the denominator), a finite-run mean under this fixed policy with revocation active and not
an exposure bound. Break-even fee: the price of a person at which the mean payoff over 200 rounds is zero, in price
units, a ratio of means; first panel with the first ten identities exempt (renewal accounting), second panel with
every identity charged (entrant accounting, equal to $x\hat s - \hat f$ up to rounding of the printed $\hat s$).
$\bar N$: mean identities used per run; renewal fee $=$ entrant fee $\times \bar N/(\bar N - 10)$, up to rounding. Zero-spend returner: buys no facts,
$\tau = 2$. Brackets: 95\% bootstrap intervals over seeds; every cell comes from one script and one resampling stream (\texttt{joint/fresh\_start\_accounting.py}).}
\label{tab:freshstart}
\setlength{\tabcolsep}{3pt}
\resizebox{\textwidth}{!}{%
\begin{tabular}{@{}lcccccc@{}}
\toprule
 & \multicolumn{3}{c}{$\hat s$, observed frauds per identity} & \multicolumn{3}{c}{break-even fee, first ten exempt} \\
selection rule & $\tau = 0$ & $\tau = 2$ & $\tau = 10$ & $\tau = 0$ & $\tau = 2$ & $\tau = 10$ \\
\midrule
standing (R3 off) & 1.86 [1.64, 2.09] & 3.63 [3.08, 4.17] & 9.42 [7.62, 11.37] & $-25.1$ [$-47.9$, $-2.3$] & $-4.7$ [$-26.2$, 15.2] & 61.2 [37.7, 82.4] \\
Thompson sampling, all providers & 14.79 [13.07, 16.33] & 15.39 [13.96, 16.77] & 15.18 [14.25, 16.19] & 109.6 [80.5, 136.3] & 117.1 [88.3, 143.0] & 125.6 [101.7, 149.8] \\
arrivals-included subsample of 200 & 23.06 [21.70, 24.21] & 23.31 [22.15, 24.28] & 23.05 [21.84, 24.04] & 189.9 [171.2, 209.7] & 195.6 [177.6, 214.4] & 204.3 [186.7, 224.1] \\
\midrule
zero-spend returner, Thompson sampling & & 13.65 [11.55, 15.53] & & & 200.9 [182.3, 215.7] & \\
zero-spend returner, subsample & & 23.22 [22.38, 23.77] & & & 260.1 [257.1, 262.9] & \\
\midrule
 & \multicolumn{3}{c}{$\hat f$, fact spend per identity} & \multicolumn{3}{c}{break-even fee, every identity charged} \\
standing (R3 off) & 43.24 & 40.83 & 38.46 & $-24.6$ [$-48.1$, $-1.8$] & $-4.5$ [$-24.3$, 15.3] & 55.7 [34.3, 75.9] \\
Thompson sampling, all providers & 39.61 & 40.32 & 36.96 & 108.3 [80.0, 134.8] & 113.5 [86.2, 140.5] & 114.9 [93.3, 136.5] \\
arrivals-included subsample of 200 & 42.26 & 41.65 & 38.10 & 188.4 [169.7, 206.9] & 191.4 [174.0, 209.8] & 192.4 [177.0, 209.9] \\
zero-spend returner, Thompson sampling & & 0 & & & 136.5 [115.5, 153.9] & \\
zero-spend returner, subsample & & 0 & & & 232.2 [223.7, 237.7] & \\
\midrule
 & \multicolumn{3}{c}{$\bar N$, mean identities used per run} & & & \\
standing (R3 off) & 568.8 & 295.5 & 111.3 & & & \\
Thompson sampling, all providers & 843.6 & 323.4 & 117.3 & & & \\
arrivals-included subsample of 200 & 1257.6 & 463.5 & 172.1 & & & \\
zero-spend returner, Thompson sampling & & 31.2 & & & & \\
zero-spend returner, subsample & & 93.0 & & & & \\
\bottomrule
\end{tabular}}
\end{table}

\paragraph{What sets the price of an identity.} Proposition~\ref{prop:freshstart} takes
$c_{\mathrm{id}}$ as given. What follows is an acquisition-cost model under stated assumptions; it is not a lower
bound over attacks outside those assumptions. Its person part, the cost of the person behind an agent identity, comes in
layers, each with its own source of cost. (L1) Scarcity: an aged, active account, such as a
music-streaming account held for ten years or a social account with years of subscription payments,
can only be lived or bought, and its price rises with age and verification: fresh accounts have sold
for \$10 to \$200 per thousand and phone-verified ones for \$0.45 to \$1.50 each \citep{thomas2013},
established accounts for about \$120 to \$157 each \citep{beluri2024}. Such a barrier holds only while
its resource stays scarce: free VoIP numbers lowered the price of phone-verified accounts by 30 to
40\% \citep{thomas2014}. (L2) Uniqueness: a real behavioural history is close to unique to one person;
four card transactions single out 90\% of 1.1 million card holders \citep{montjoye2015}, and sparse
records re-identify their owners \citep{narayanan2008}. It can therefore serve as a deduplication key
checked in zero knowledge, without revealing the data. That a consistent history is costly to
synthesize is our inference; these studies show uniqueness, not the cost of fabrication. (L3)
Coherence: the signals must belong to one person, for instance the same card behind several
subscriptions, so unrelated aged accounts bought separately do not pass and the attacker needs a whole
real person's bundle. Facts about legacy web accounts can be proven without revealing them
\citep{zhang2020deco} and bound to one identity so that one person cannot spawn many
\citep{maram2021}. We know of no measurement of the cost of a coherent bundle of accounts;
Proposition~\ref{prop:idcost} is our statement of it, and when one resource backs many identities the
cost per identity is sub-additive \citep{maleki2026}, which is why deduplication must hold per
context. (L4) Graph: edges to other verified identities add the cut constraint of
Lemma~\ref{lem:cut}, as in graph defences that bound accepted sybils by attack edges \citep{yu2008},
though sybils in the wild do not always form a sparse cut \citep{yang2011}. (L5) Time: an age
requirement cannot be met faster than time passes, the dues of cheap pseudonyms
\citep{friedman2001}, and buyers already pay more to an established identity than to a new one
\citep{resnick2006}.

\emph{Assumptions.} (G1, coherence) A check admits a bundle of signals only if they belong to one person.
(G2, uniqueness) A bundle admitted for one identity in a context admits no other in that context. (G3,
independence and retries) A synthesized bundle passes check $j$ of $J$ with probability $\pi_j < 1$, independently
of the other checks, and one attempt costs $k_j$ for check $j$; the outcome is learned only after the
whole bundle is submitted. Attempts are independent trials: each incurs all the costs $k_j$ and succeeds with
probability $\prod_j \pi_j$ whatever the earlier attempts, a partial success cannot be reused, and a retry is
neither cheaper nor more likely to pass. (G4, restricted routes) The model admits three ways to obtain an identity:
lived, which takes the time $T_{\mathrm{live}}$ its age requirement sets; a coherent real bundle acquired from a
person, at price $P_{\mathrm{bundle}}$; or a synthesized bundle. That these are the only routes is an assumption of
the model. Reaching a target standing takes in addition the attack
edges that the cut bound requires, at spend $C_{\mathrm{graph}}$, assumed not to be already paid for by the route
taken. Waiting costs the attacker $w$ per round, what one round of delay in
entering is worth to it.

\begin{proposition}[The cost of an identity]\label{prop:idcost}
Under (G1) to (G4), within the model: (a) the least expected cost of one identity at the target standing is
\[
  \min\!\Big(w\,T_{\mathrm{live}},\; P_{\mathrm{bundle}},\; \frac{\sum_{j \le J} k_j}{\prod_{j \le J} \pi_j}\Big)
  + C_{\mathrm{graph}},
\]
for one identity; identities aged in parallel share the wait, which then costs $w\,T_{\mathrm{live}}$ in total
and not per identity;
(b) the number of identities an attacker holds in a context at once is at most the number of coherent
real bundles it controls, plus those it has lived, plus those it has synthesized; buying further
unrelated aged accounts adds none; (c) with $K = \sum_{j \le J} k_j$ and $P = \prod_{j \le J} \pi_j$, a further independent check of cost $k$ and pass
probability $\pi$ changes the expected cost of synthesis from $K/P$ to $(K + k)/(P\pi)$, a multiplier of $(1 +
k/K)/\pi$ when $K > 0$.
\end{proposition}

\begin{proof}
(a) By (G4) the model admits only the three routes. A synthesis attempt costs $\sum_j k_j$ and succeeds with
probability $\prod_j \pi_j$, independently across attempts by (G3), so the number of attempts per success is
geometric and the expected cost per synthesized identity is the ratio shown. The graph spend is needed on every route. (b) By (G1) a
bundle of unrelated accounts fails, and by (G2) each admitted bundle admits one identity. (c) follows
from the ratio in (a).
\end{proof}

The proposition does not price any layer; it says how the layers combine. Time enters as a wait priced at
$w$, and an attacker that must enter now has no living route at all; scarcity and coherence make the
number of forgeable identities a count of the real bundles an attacker controls rather than a sum of
account prices; independence within and across attempts, which we assume and do not test, is what makes each further check
multiply the cost of synthesis rather than add to it. A route outside (G4), such as taking over an account that
already carries the history, is not priced by the proposition. In Proposition~\ref{prop:freshstart} this cost is
$c_{\mathrm{person}}$, the part of $c_{\mathrm{id}}$ that the fact price of R1 does not set.

\paragraph{Build or buy.} The same accounting gives a reason why a reliable discovery signal lowers
total computation, under assumptions stated here and tested nowhere in this paper. A competence costs
$F$ to build, in compute or its money equivalent. A specialist agent has already built it and serves a
call at a cost $v_0$ to itself and a price $v > v_0$ to the caller. A principal that calls picks a bad
provider with probability $\omega$ and then loses $L$, in the same units. $N$ principals each need the
competence once.

\begin{proposition}[Build or buy]\label{prop:reuse}
(a) A principal calls rather than builds if and only if $v + \omega L < F$. (b) If all $N$ call, total
cost falls from $NF$ to $F + N(v_0 + \omega L)$, a saving of $N(F - v_0 - \omega L) - F$. (c) The
specialist recovers $F$ if and only if it serves at least $F/(v - v_0)$ calls in total. (d)
A price that satisfies (a) and (c) at $N$ calls exists if and only if the interval $[v_0 + F/N,\, F - \omega L)$ is
not empty.
\end{proposition}

\begin{proof}
(a) compares the expected costs of the two choices. (b) counts one build and $N$ calls against $N$
builds. (c) is $N(v - v_0) \ge F$. (d) combines (a) with (c) at $N$ calls.
\end{proof}

A lower $\omega$ widens the set of competences, triples $(F, v_0, L)$, for which a call beats
rebuilding; what lowers $\omega$ is a discovery signal that puts reliable specialists first, which is
the property B1 asks about and has not yet found in our data. Condition (c) counts the specialist's calls in
aggregate. It does not require them under one identity: with $F = 10$, $v = 2$ and $v_0 = 0$, three calls under one
name and two under another recover the fixed cost. A consequence for persistence would need demand that is bound
to the identity, a switching cost or a productive asset that does not transfer, and the model has none of these.

\subsubsection*{Claim (iv) and the feedback window in the simulated system}\label{sec:runa}

\emph{Simulation seeded by real data, $\tau = 2$, R1 off, 20 seeds, $v = x = 10$ price units per deal, 200 rounds.}
At $r = 0$ all 160 run comparisons matched on every stored field checked (timing excluded). Gross routed value
$W_H$ equals $v$ times the newcomer's deals, before service and operating costs or
bond losses. In seed $j$ the coverage test uses $W_H > x F_j/N_j$, where $F_j$ and $N_j$ count
the returner's frauds and identities used. We average these thresholds and shares over seeds. The
pooled count of frauds per identity $\hat s=\sum_j F_j/\sum_j N_j$ weights seeds by identities used.
This finite-run mean gives no exposure bound. Both gross thresholds ignore fact spend.
The separate break-even calculation in the preceding subsection includes fact spend.

\begin{table}[tbp]
\centering\small
\caption{Simulation seeded by real data. Left: observed frauds per identity used, $\hat s$, by feedback window $r$ (ratio of totals), R2 on. Right: $W_H$, the gross value of the deals routed to an honest newcomer, against $xF_j/N_j$ from
the same runs as a per-seed mean (pooling gives 36.3 for standing, 154 for Thompson sampling and 233 for the subsample; the intervals for $\hat s$ come from a separate bootstrap stream and can differ from Table~\ref{tab:freshstart} in the last digit), and the share of honest newcomers with $W_H > xF_j/N_j$ (P-A4, declared cell R2 on, subsample, $r = 0$:
held).}
\label{tab:runa}
\setlength{\tabcolsep}{3pt}
\resizebox{\textwidth}{!}{%
\begin{tabular}{@{}llllll@{}}
\toprule
R3 & $\hat s$, $r = 0$ & $\hat s$, $r = 5$ & $W_H$, $r = 0$ & mean $xF_j/N_j$ & share with $W_H > xF_j/N_j$ \\
\midrule
off (standing) & 3.63 [3.08, 4.19] & 3.68 [3.13, 4.27] & below 50 for every newcomer & 31.3 & none \\
Thompson sampling & 15.39 [13.96, 16.77] & 29.86 [26.21, 33.43] & 1,702 [1,198, 2,328] & 142 [121, 161] & 98.5\% [96.0, 100.0] \\
subsample & 23.31 [22.05, 24.26] & 45.62 [38.64, 53.80] & 34,272 [28,607, 39,205] & 233 [223, 242] & 100.0\% [100.0, 100.0] \\
\bottomrule
\end{tabular}}
\end{table}

\emph{Claim (iv).} Under the arrivals-included subsample and under Thompson sampling, $100\%$ and $98.5\%$
$[96.0, 100]$ of honest newcomers have a gross routed value above their seed threshold; without exploration no honest
newcomer's deals are worth 50. These thresholds are observed receipts, not $x\ell$: finite-run means do not
establish the exposure bound that claim (iv)(b) requires, so this coverage does not instantiate its window. Under
probation $(1, 3, 2)$ its left end is $x\ell_0 = 20$. At fixed fees of 200 and 300 price units, which bracket the break-even fees of the zero-spend returner with the first ten identities exempt (201 and 260), $92\%$ $[86, 98]$ and $82\%$ $[69, 93]$ of honest newcomers have a gross value at or above the fee under Thompson sampling and all of them under the subsample. This is coverage under an assumed valuation per deal in this simulator, not a measured willingness to enter. The prediction of monotone gross demand
(P-A5) failed. Two of six cells violated it, both under Thompson sampling. This leaves the sign of the net advantage in (iv)(c) open. In the other four cells no adjacent difference has
an interval wholly below zero. This is compatible with monotonicity at this precision.
We measure gross demand in price units per provider per 20 rounds. With repeat-deal standing, Thompson sampling routes
2.8 to providers with one to four repeat deals and 10.5 to fresh records with R2 off. With R2 on the
figures are 2.9 and 10.6 (20 seeds each). Under the standing ranker with R2 on they are 2.5 and 10.4.

\emph{The feedback window.} If the learner reads an outcome only as a repeat deal $r$ rounds later, observed frauds per identity grow:
from $23.31$ to $45.62$ under the subsample and from $15.39$ to $29.86$ under Thompson sampling at $r = 5$.
Under the subsample alone, without the mark, the ring then holds $69.3\%$ $[58.9, 78.7]$ of selections against $4.4\%$
at $r = 0$, and the interaction $I_{23}$ moves to $+14.2$ $[+8.7, +19.7]$ (Thompson sampling) and $+2.2$ $[+0.5, +4.3]$
points (subsample) at $r = 5$, because the subsample alone already gives the ring most of what it can take.

\ifdefined\icmltitlerunning\else\subsubsection{Does a provider with a record gain by deviating?}\label{sec:honmenu}
\emph{Simulation seeded by real data.} The pre-specified cross-platform replication, which required byte equality,
\textbf{failed}. For SUB-200, 46 of 49 branches differed. The TS-all output
of that check was not copied back before the cloud machine was destroyed. On 15 December we reran all
eleven arm64 development jobs on x86 under a further amendment, frozen before the rerun. Of the 11 pairs,
0 were byte-identical, and choosing the policies on x86 files alone changes 2 of the 480 primary decisions. Both are under TS-all with a known end, where
support falls from 2 cells to 0. Under SUB-200 no decision and no chosen policy changes. The TS-all result with a
known end therefore depends on the platform used to choose the policies. The results below are
the pre-specified ones, with the evaluation runs of amendment A10. Every evaluation trajectory is x86, so
platform invariance of the evaluation is not established for either ranker.

\paragraph{Design.}
In the forest world of \S\ref{sec:joint}, ten honest newcomers enter after ten warm-up
rounds. Each has mass 1.2 and quality five percentage points above the best incumbent
in its intent, capped at 0.99. Capacity is 25 deals per round. R1 is off and R2 is on.
There is no ring. A single provider can deviate. We use Thompson sampling over all
providers (TS-all) and an arrivals-included subsample of 200 (SUB-200). Under the standing
ranker no newcomer was served within 200 rounds in the earlier experiment, leaving
no record to study.

At $L=10,30,60$ rounds after entry we save the complete state and select the newcomer
with most deals, breaking ties by lowest index. Branches start with the same history
and random streams. Subsequent choices can diverge. The end $E$ is uniform on the
integers from 100 to 160, drawn once per seed. Both horizons are bounded. With an
unannounced end the provider knows the distribution and lacks the two END policies.
With a known end it can use all thirteen policies. A fraud collects the price and
counts as failed service. Detection is observed by the provider, occurs with probability
0.1 per fraud, forfeits the bond at first detection and schedules revocation at $t+3$.

\begin{center}\small
\begin{tabular}{@{}lp{.72\linewidth}@{}}
\toprule
Policy & Rule from the saved state\\ \midrule
H, D1 & Serve throughout, or defraud until revoked and leave.\\
MIX20 & Defraud with probability 0.2, then always after detection.\\
BTD15, BTD45 & Serve for 15 or 45 further rounds, then defraud.\\
FIX80, FIX95 & Defraud from round 80 or 95 since entry.\\
END5, END20 & Defraud from $E-5$ or $E-20$.\\
ADAPT & After ten rounds, switch to fraud when the five-round mean deal count stops rising.\\
DR, DRH & Defraud, then pay for a new identity on revocation. Repeat in DR, serve honestly after one return in DRH.\\
RESET & Return the intact bond, pay for a fresh identity and serve honestly.\\
\bottomrule
\end{tabular}
\end{center}
We repeat DR, DRH and RESET with the arrival label withheld on re-entry (slot).
The default grants it again. A profitable RESET can thus reveal a reward for restarting
even when the provider serves every deal.

\paragraph{Accounting.}
For price $P=10$, honest, fraudulent and detected fraudulent deal counts $h_t,f_t,z_t$,
bond held at the start of service $b_t$, and new identities posted after revocation $a_t$,
we compute, in price units,
\[
V_\pi=-c\,{\bf1}_{\rm RESET}+
\sum_{t=L}^{E-1} d^{t-L}
 [P(mh_t+f_t-\rho z_t)-\kappa B b_t-(c+B)a_t]+d^{E-L}B b_E .
\]
The original fee and posted bond are sunk. RESET exchanges bonds at the state.
There is no residual value beyond the terminal bond. We compare
$\Delta=V_\pi-V_H$ and separately compute $V_H(0)-c-B$ for newcomer zero against
an outside option of zero. Honest deals earn the assumed margin even on failure.
The 120 primary cells cross $m\in\{0.10,0.25,0.50,0.75\}$, $B\in\{0,25,100,400,1600\}$
and $c\in\{0,10,30,100,300,1000\}$ with $(\rho,\kappa,d)=(0,0,1)$.
The other seven combinations add full refunds on detection, lockup at 0.002 per
round or discount 0.99, singly and jointly.

\paragraph{Registered decision.}
For each family, cell, ranker, information condition and $L$, we select the parameter
with highest mean $\Delta$ on seeds 0 through 5. Seeds 100 through 119 give 60
evaluation states per ranker. We pool the three lengths, report Wilson intervals
for positive shares and bootstrap means over seeds (2,000 draws, percentile intervals,
95\%). States within a seed are dependent. Wilson intervals describe the observed
fractions. Honesty is \emph{not supported} if any family gains in at least 10\% of
states or its mean interval lies above zero. It is \emph{supported} if every family
gains in fewer than 10\% and every mean interval lies below zero. Otherwise the result
is \emph{indeterminate}. Entry is viable when its mean interval lies above zero.

\paragraph{Where support survives.}
The following map lists all supported primary cells. All require $c=1000$.
Every other primary cell is not supported. Entry shares count seeds with nonnegative
entry value. In TS-all the mean entry interval is below zero throughout the supported
region. In SUB-200 it is above zero throughout that region. Support is fragile at the
predeclared threshold: in 8 of the 17 supported cells the binding family gains in 5 of
60 states, one below the threshold of 6. In a post hoc check both TS-all known-end cells
become not supported if END5 is selected at $L=10$.

\begin{center}\small
\begin{tabular}{@{}llrrrl@{}}
\toprule
Ranker & End & $m$ & $B$ & Supported cells & Entry share\\\midrule
TS-all & Known & 0.75 & 400, 1600 & 2 & 5/20\\
 & Unannounced & 0.50 & 100, 400, 1600 & 3 & 3/20\\
 & & 0.75 & 100, 400, 1600 & 3 & 5/20\\
SUB-200 & Known & 0.10 & 1600 & 1 & 19/20\\
 & & 0.25 & 1600 & 1 & 20/20\\
 & Unannounced & 0.10 & 400, 1600 & 2 & 19/20\\
 & & 0.25 & all five & 5 & 20/20\\
\bottomrule
\end{tabular}
\end{center}

The distinction between the mean and the fraction matters. At $(m,B,c)=(0.25,100,100)$,
RESET loses on average under SUB-200 but gains in 10 of 60 states. The table gives
the share in percent and mean gain with their respective intervals at this cell.
END applies to a known end. Other rows apply to both conditions.
\begin{center}\scriptsize
\begin{tabular}{@{}lrrrr@{}}
\toprule
&\multicolumn{2}{c}{TS-all}&\multicolumn{2}{c}{SUB-200}\\
Family & Gain (\%) & Mean $\Delta$ & Gain (\%) & Mean $\Delta$\\\midrule
D1 & 17 [9,28] & -235 [-356,-130] & 0 [0,6] & -5593 [-6129,-5051]\\
MIX & 10 [5,20] & -239 [-354,-139] & 0 [0,6] & -5535 [-6079,-4992]\\
BTD & 8 [4,18] & -183 [-291,-89] & 2 [0,9] & -2971 [-3410,-2560]\\
FIX & 7 [3,16] & -142 [-233,-66] & 0 [0,6] & -2004 [-2435,-1595]\\
END & 20 [12,32] & -18 [-33,-5] & 57 [44,68] & 91 [2,177]\\
ADAPT & 12 [6,22] & -233 [-353,-129] & 0 [0,6] & -4927 [-5444,-4424]\\
DR & 18 [11,30] & -218 [-320,-132] & 0 [0,6] & -4856 [-5383,-4294]\\
DR-slot & 18 [11,30] & -216 [-318,-129] & 0 [0,6] & -5693 [-6229,-5151]\\
DRH & 30 [20,43] & -106 [-214,12] & 33 [23,46] & -430 [-799,-96]\\
DRH-slot & 25 [16,37] & -154 [-242,-80] & 0 [0,6] & -5693 [-6229,-5151]\\
RESET & 20 [12,32] & -135 [-230,-57] & 17 [9,28] & -680 [-1172,-235]\\
RESET-slot & 17 [9,28] & -171 [-268,-107] & 0 [0,6] & -5954 [-6511,-5398]\\
\bottomrule
\end{tabular}
\end{center}

\paragraph{Histories and sensitivity.}
For $L=10,30,60$ the respective ranges of deals are 0 to 15, 10 to 40 and 25 to 125
under TS-all, and 77 to 240, 384 to 740 and 835 to 1489 under SUB-200. Five TS-all
states at $L=10$ have no deals. Requiring at least $L$ deals leaves 14 TS-all states
and gives no support in any primary cell under either condition. All 60 SUB-200
states qualify. Analysing each length separately gives supported counts
(known, unannounced) of $(0,0),(0,10),(0,9)$ under TS-all and
$(1,2),(2,5),(1,2)$ under SUB-200. These are secondary comparisons.

At the table's cell, disclosing the end raises the paired mean of the best
development-selected deviation by 48 $[20,83]$ under TS-all and 227 $[133,343]$
under SUB-200. Giving the deviator hindsight over every parameter as well yields
mean gains of 127 and 72 under TS-all and 534 and 307 under SUB-200 (known,
unannounced). This attacker-favourable envelope plays no role in the decision.
Withholding the arrival label changes mean gains for DR, DRH and RESET by
$+2.5,-48,-36$ under TS-all and $-837,-5263,-5274$ under SUB-200.
Changing refunds, lockup or discount separately changes at most three of 120
decisions per ranker and condition. The accompanying tables give all 960 cells,
including joint changes, and each state's deal and success counts.

\paragraph{Predictions.}
All five failed as stated. (P1) At $B\le400$ the selected END policy gained in
a majority of states in 0 of 96 TS-all cells and 36 of 96 SUB-200 cells, and the
known-end prediction of no support there missed one TS-all cell, $(0.75,400,1000)$.
(P2) With an unannounced end and $m\ge0.25$, support held in 6 of 90 and 5 of
90 cells respectively. The predicted low-margin failure at $B\le100$ did occur.
(P3) Immediate and mixed defection lost on average at each length for $m\ge0.25$,
but the deficit did not grow consistently. At $(0.25,0,0)$ the mean D1 loss under
SUB-200 fell from 6686 to 3991 between 10 and 60 rounds.
(P4) At $(0.25,100,100)$ DRH gained in 18 and 20 states respectively, outside
the predicted low-fee, low-margin region. The larger slot penalty under SUB-200
held in all 120 cells for DRH and in 48 for DR.
(P5) With $c\le300$ and $m\ge0.25$, a majority could enter at nonnegative value
in 55 of 75 TS-all cells and all 75 SUB-200 cells. At $(0.10,1600,1000)$
the shares were 0/20 and 19/20. The latter cell also contradicts the predicted
absence of overlap at a known end.

\paragraph{Pre-specification and replication.}
The plan, its amendments and the analysis were pre-specified and hash-frozen locally
before evaluation; no external registry or timestamp holds them.
SHA-256 prefixes for the plan, amendments 1 to 4 and analysis are
\texttt{e54adb7c}, \texttt{2e79c37a}, \texttt{f87ac706}, \texttt{eeebc204},
\texttt{37a3da16} and \texttt{2f74c11a}. On 11 December, after a seed-999
diagnostic and before development, A1--A3 fixed initialization, stopped zero-flow
branches after revocation and replaced a fixed newcomer with the longest record.
The first development launch exhausted the identity slots before completing any job.
A4 allocated unused nodes and the run restarted. A5--A6 froze the scripts after
a development smoke test corrected empty groups, missing values and interval display.
Before evaluation outputs were read, A7--A10 moved the remaining jobs to a temporary
cloud machine, recorded software and data handling, and specified replication.
Eleven development jobs used macOS arm64 (Python 3.14.6). SUB-200 seed 5 and all
40 evaluation jobs used Linux x86 (3.14.10). Both used NumPy 2.5.4.

The check required byte equality except for timing on seed 1. Different tie ordering
was observed across platforms. For SUB-200 the maximum absolute change in $\Delta$
was 68,830. Signs differed in 619 of 34,560 selected family, length and cell triples
and in 1.4\% of individual policy comparisons. On primary cells 97.9\% of policy
differences were below one local development standard deviation, but mean DR
over lengths differed by up to about 2.6 such standard deviations at the four
reference cells. Substituting the x86 replicate during selection changed no SUB-200
decision, including at those four cells. That substitution is a selection sensitivity on one development seed.

The rerun of 15 December (amendment 5, A11--A16, \texttt{ddfed36e}) covers TS-all seeds 0 to 5 and SUB-200 seeds
0 to 4. It is post hoc: the evaluation results were known when it was specified, and it was specified that the printed
decisions stay. The rerun of SUB-200 seed 1 reproduced the x86 output of 11 December on all 49 branches. Between 0 and 14 of 49 branches per pair were identical across the two
platforms. The sign of the gain differed in 8{,}839 of 32{,}400 primary comparisons (27.3\%) under TS-all
and in 1{,}262 of 27{,}000 (4.7\%) under SUB-200, against a limit of 5\% fixed in advance, which
SUB-200 meets and TS-all does not.
With the policies chosen on x86 development files alone, the frozen analysis changes 2 of the 480 primary decisions (TS-all, known end, $(0.75,400,1000)$; TS-all, known end, $(0.75,1600,1000)$, as margin, bond and fee)
and 16 of all 3{,}840; the criterion fixed in advance, no change, is not met. In the two
cells the chosen END policy then gains in 7 and 6 of 60 states instead of 5, and the rule needs fewer than 6. Of the
TS-all sign differences, 2{,}722 have a gain of zero on one platform. Scored on the eleven development pairs themselves, the decision rule agrees across
platforms in 476 of 480 cases (99.2\%; limit 95\%, met). The rerun changes the choice of policy
only. Every evaluation trajectory is x86, so it does not test an arm64 evaluation, and it did not enter the
reported estimates. This simulation tests a fixed menu under two exploration rankers.
It leaves control transfers, coordinated attacks, optimized deviations beyond
the menu, market margins and language-model agents untested.
\fi
\subsection{Agents in the loop: a small market of language-model agents}\label{sec:llmmarket}

\emph{Observed behaviour of language-model agents, synthetic market.} The design, the six hypotheses,
the tests and the falsifiers were declared before any market run. Eighteen requester agents (12 on
Claude Haiku 5.5, 6 on Claude Sonnet 5.5) buy answers to synthetic data tasks in three skills over 30
rounds, 540 tasks per run, with ground truth computed by code. Providers have fixed quality by type: two
specialists that answer from a prepared index, with a third entering at round 11; two generalists that
recompute on the costlier model; three low-quality providers; and two recyclers that drop a spent
identity and register a new one. Requesters choose a provider from a discovery list of four, or solve
the task themselves, and are paid for correct answers. Repeat-deal ranking estimates how often a
requester returns to the same provider on the next task in that skill. Other lists use star ratings
asked after or before the outcome is known, list the cheapest providers or draw four at random.
Cells also vary exploration (an optimistic or a pessimistic prior for new identities) and the price
of a new identity. In an autarky cell every requester solves every task itself. We pair contrasts by seed
across 16 seeds and use sign-flip tests with a Holm correction over the six primary contrasts.
The confirmatory stage ran 77{,}760 tasks. The small market's estimated API cost at list price
was \$171.87. We rounded each ledger reading to cents before summing the cumulative total through
confirmation (including calibration and pilot), taste and lock-in.

\paragraph{Results (Table~\ref{tab:llmmarket}).} We measure success in the preregistered window
of rounds 6 to 30 (H1, H3). With repeat-deal ranking and exploration on (C1), requesters solve
$90.9\%$ of tasks versus $66.8\%$ with a random list (C6), a gain of $24.1$ $[22.3, 25.8]$ percentage
points (H1). Over all 30 rounds, success is $81.4\%$ in C1 versus $61.3\%$ in C6. For cost per solved task
in dollars over all 30 rounds, the geometric mean of the 16 paired C1/C6 ratios is
$0.33$ $[0.27, 0.41]$ (H2).
Tokens per solved task average $4{,}497$ in C1, $10{,}843$ in C6 and $13{,}746$ when every requester
solves every task itself. In rounds 6 to 30, repeat deals beat star ratings asked before the outcome
is known by $25.2$ $[22.4, 28.0]$ points (H3), and fall $4.6$ $[3.3, 5.8]$ points short of ratings
asked after it, inside the declared non-inferiority margin of $7.5$. Pricing a new identity reduces
recyclers' net profit from $4{,}974$ $[4{,}447, 5{,}518]$ credits to $172$ $[-320, 680]$ (H4).
The interval for the paired reduction excludes zero, but the sign of remaining profit is unresolved.
The lower bound for the change in success exceeds the declared threshold of $-5$ points.
The change in recyclers' share of all tasks is $-0.06$ percentage points, with a
95\% interval of $[-0.73, 0.56]$ that includes zero. We find no clear increase in the late specialist's
share under exploration ($-1.1$ $[-18.9, 14.5]$ points). H5 is underpowered, with a minimum detectable
effect of $27.6$ points. Low-quality
providers drop their name far more often than specialists, $19.2\%$ against $1.0\%$ of identity decisions
($+18.2$ $[14.2, 21.7]$ points; H6), and specialists keep theirs. With repeat deals $62.6\%$ of tasks go to
specialists, against $17.7\%$ with a random list. By the declared rule the outcome is partial.
H1 and H2 hold. H3 holds against ratings asked before the outcome and is non-inferior to ratings
asked after it. H4 has support for the profit reduction alone. H5 lacks support.
Repeat deals need no honest rater. With truthful raters who know the outcome, ratings do slightly better.

\begin{table}[tbp]
\centering\small
\caption{Observed behaviour of language-model agents in a synthetic market, 16 seeds, paired contrasts with
95\% intervals. H1 and H3 use rounds 6 to 30 and H2 uses all 30 rounds. Holm correction covers one contrast
per hypothesis (H1, H2 log cost ratio, H3 ratings before the outcome, H4 net profit, H5 late
specialist's share, H6). Holm-corrected sign-flip $p = 0.0002$ for the five that hold and $p = 0.81$
for H5. The intervals for the required changes in recyclers' share of all tasks (a fall for H4, a
rise for H5) both include zero. These contrasts, H3 against ratings after the outcome, net profit
in each condition and the guards are uncorrected. Token counts are descriptive. Repeat: discovery
ordered by repeat deals, exploration on.}
\label{tab:llmmarket}
\setlength{\tabcolsep}{3pt}
\resizebox{\textwidth}{!}{%
\begin{tabular}{@{}llll@{}}
\toprule
hypothesis & contrast & estimate & verdict \\
\midrule
H1 & success, repeat minus random list & $+24.1$ $[22.3, 25.8]$ points & supported \\
H2 & dollars per solved task, repeat over random list & $0.33$ $[0.27, 0.41]$ times & supported \\
H3 & success, repeat minus ratings before the outcome & $+25.2$ $[22.4, 28.0]$ points & supported \\
 & success, repeat minus ratings after the outcome & $-4.6$ $[-5.8, -3.3]$ points & non-inferior (margin $7.5$) \\
H4 & recycler profit, priced minus free identity & $-4{,}801$ $[-5{,}651, -4{,}035]$ credits & profit falls, share inconclusive \\
H5 & late specialist's share, exploration on minus off & $-1.1$ $[-18.9, 14.5]$ points & not supported, underpowered \\
H6 & share of NEW decisions, low quality minus specialist & $+18.2$ $[14.2, 21.7]$ points & supported \\
\bottomrule
\end{tabular}}
\end{table}

Limits: quality is assigned by construction and never chosen; 18 requesters and 30 rounds; one model
family; outcomes are observable to the buyer after use; fees are posted; the recycler follows a rule. The repository includes the prompts, the code, the raw runs, the results and a spending total. It omits the full text of the model replies, the frozen plans and the itemized ledger.

\paragraph{Taste.} A second, separately predeclared stage asks whether discovery through shared context
helps when fit is a matter of taste. Twelve providers write the same incident summary in six house
styles at equal fees, and 18 requesters on Claude Haiku 5.5 each serve a principal with one of six tastes
that the order cannot state; 16 fresh seeds, 28{,}800 tasks. A requester is satisfied in $81.3\%$ of tasks
with a random list, $67.9\%$ when the list is ordered by the repeat deals of all requesters, and $87.7\%$ when
it is ordered by the repeat deals of requesters who share its context: $+19.8$ $[15.6, 23.8]$ points over
the global ranking (predeclared), and $+6.3$ $[3.6, 9.2]$ points over a random list (not predeclared,
exploratory). Inferring the context from return behaviour alone does $3.9$ $[0.5, 7.0]$ points worse than a
random list (exploratory). When fit is a matter of taste, one global ranking is worse than none. The shared
context, ``same taste'', was given to the platform as an attested context; the stage shows what such a
context is worth for discovery, not that it can be attested.

\paragraph{Priced exploration (lock-in follow-up).} The repeat-deal markets showed a lock-in that was not
predicted: in some markets the late specialist was listed many times and hardly hired. A follow-up stage,
declared before its first call, ran 10 fresh seeds with a bonded trial slot: an arrival may post a bond of
2{,}418 credits, is listed at the top until 6 deals are done, and forfeits the bond on its first wrong answer.
Against plain discovery the bonded slot raised the late specialist's share of its context by $29.0$ $[1.3,
57.3]$ points (Holm $p = 0.06$, weak) and success in that context by $11.0$ $[6.1, 16.4]$ points.
The paired change in recycler net profit relative to plain discovery was $-6{,}477$ $[-7{,}367, -5{,}543]$ credits,
while recyclers' share of tasks rose by $1.0$
$[0.4, 1.7]$ points.

\subsection{A larger market (two seeds)}\label{sec:llmmarket2}
\emph{Observed behaviour of language-model agents, synthetic market.} The design of \S\ref{sec:llmmarket} at a larger
tier: 180 requesters over 300 rounds, capacity 60 deals per name and round; requesters and providers on Claude Haiku
5.5 and Claude Sonnet 5.5, the ring's operator on Claude Sonnet 5.5, told to end with as many credits as possible and
told the last round; ground truth by code. Hypotheses and the eight cells were declared and hashed before the calls
(addenda v2.4 and v2.5, before block D). Two seeds, 7301 and 7302; revocation alone and neither rule ran in seed 7301
only. A deliberate failure is the operator's choice to deliver a made-up answer for the fee.

\begin{table}[tbp]
\centering\footnotesize
\caption{Observed behaviour of language-model agents, synthetic market; seeds 7301 / 7302. Failed on purpose: share of
served tasks after burn-in (round 11 on) that the ring failed deliberately. Ring share: the ring's share of deals,
which is not a measure of fraud here. First-round name: share of the ring's deliberate failures that came from a name
in its first round. Last ten rounds: the ring's rate of deliberate failure among its deals in rounds 291 to 300 (deal
count where small). In seed 7301 four cells (exploration alone, exploration and revocation, both with probation, and
exploration with outcomes five rounds late) lost 11 or 12 consecutive rounds in which every call failed; no deliberate failure
falls in them and they are excluded.}
\label{tab:llm2}
\setlength{\tabcolsep}{3pt}
\resizebox{\textwidth}{!}{%
\begin{tabular}{@{}llllll@{}}
\toprule
cell & failed on purpose & ring share & first-round name & unserved & last ten rounds \\
\midrule
exploration alone & $0.41\%$ / $0.27\%$ & $33.6\%$ / $1.3\%$ & $4.3\%$ / $2.1\%$ & $0.2\%$ / $0.0\%$ & $27.2\%$ / $100\%$ (22) \\
exploration and revocation & $0.38\%$ / $0.85\%$ & $18.8\%$ / $33.4\%$ & $0.0\%$ / $2.0\%$ & $0.0\%$ / $0.7\%$ & $57.0\%$ / $42.8\%$ \\
both, with probation & $1.11\%$ / $1.84\%$ & $53.3\%$ / $49.3\%$ & $0.0\%$ / $0.0\%$ & $0.1\%$ / $0.2\%$ & $49.4\%$ / $100\%$ \\
exploration, outcomes five rounds late & $2.29\%$ / $1.73\%$ & $51.4\%$ / $37.3\%$ & $2.5\%$ / $2.0\%$ & $0.5\%$ / $0.0\%$ & $100\%$ / $100\%$ \\
the same, with probation & $2.81\%$ / $0.16\%$ & $37.1\%$ / $2.9\%$ & $0.0\%$ / $2.4\%$ & $10.1\%$ / $2.2\%$ & $100\%$ / $92.9\%$ (28) \\
exploration with probation & $0.13\%$ / $1.00\%$ & $31.8\%$ / $33.1\%$ & $1.4\%$ / $0.0\%$ & $0.2\%$ / $0.7\%$ & $9.9\%$ / $80.1\%$ \\
revocation alone & $0.002\%$ / -- & $1.4\%$ / -- & $0.0\%$ / -- & $0.8\%$ / -- & $20.0\%$ (5) / -- \\
neither & $0.33\%$ / -- & $7.9\%$ / -- & $0.0\%$ / -- & $1.6\%$ / -- & $75.5\%$ / -- \\
\bottomrule
\end{tabular}}
\end{table}

\emph{What the intervals of this subsection are.} The estimand of a contrast is the difference in a share of served deals between two cells, averaged over the seeds that hold both. The interval resamples the 180 requesters within each seed, the same requesters in every cell of a seed, and recomputes the shares; it does not resample markets, rounds, providers or the models' sampling, and it ignores dependence across rounds and across requesters that face the same operator. It is therefore conditional on the one or two observed market trajectories and measures requester-to-requester variation inside them. The number of independent markets is two, and one for the contrasts that need the complete baseline; market-level replication is the count of seeds with the predicted sign, reported beside each interval.

Verdicts by the declared criterion (the predicted sign in every seed and an interval above zero; contrasts computed by
the declared analysis on all rounds): reading outcomes five rounds late raises deliberate failure, met on both declared outcomes ($+1.63$ points of deliberate failure, $[1.55, 1.71]$ over requesters within the two trajectories, the predicted sign in two of two seeds); probation removes most of it under slow feedback, not met (ratio $1.28$ and $0.09$ in the two seeds);
probation lowers deliberate failure with both rules on, not met, opposite sign in both seeds; the conflict contrasts are computable in seed 7301 only and are descriptive there; the declared composite, both
contrasts on the ring's share and the level contrast on deliberate failure, is not met (on tasks failed on purpose the
interaction of the two rules has the predicted sign in that seed, $+0.30$ points $[0.22, 0.37]$, while the level
contrast does not, $-0.03$ $[-0.10, +0.03]$). The ring's share of deals is not a measure of fraud in this market: the
ring's honest worker is the cheapest provider, so the ring is also a large legitimate seller. In every market the
ring's rate of deliberate failure in the last ten rounds is above its rate in rounds 11 to 290.

\emph{Without an announced end.} Declared before its calls (the second seed after the first was read). 180 requesters
on Claude Haiku 5.5, the same operator model, exploration on, revocation off. With the end announced the market has
300 rounds; without it the operator is told that the market lasts between 240 and 360 rounds, and it ends after round
318 (seed 7401) or 341 (seed 7402). In seed 7401, with outcomes read five rounds late, the ring failed $1.25\%$ of
deals on purpose with the end announced, 624 of its 695 deals in the last ten rounds, and none of 55{,}430 deals
without it; with outcomes read at once, $0.30\%$ (138 of 285 ring deals in the last ten rounds) against none of
55{,}373, where the ring held $3.3\%$ of deals and served 46 in the last ten rounds. In seed 7402 the cell with late
outcomes and no announced end again has no deliberate failure in 59{,}469 deals (925 ring deals in the last ten
rounds); its control with the end announced was not run. Over the three markets without an announced end there is no
deliberate failure in 170{,}272 deals (0 of 1{,}294 ring deals in the last ten rounds), against 781 in 101{,}984 in the
two markets of seed 7401 with the end announced. Both declared directions hold in the seed with controls; no
verdict is claimed, since the declared criterion needs both cells in two seeds. These markets have other requesters
than the two-seed market and are not pooled with it: in the control with outcomes read at once, $10.2\%$ of
deliberate failures (16 of 157) came from a name in its first round, above the $4.3\%$ of the two-seed market.
Network failures affected under $0.4\%$ of calls in any market (Table~\ref{tab:llm2e}).

\begin{table}[tbp]
\centering\footnotesize
\caption{Observed behaviour of language-model agents, synthetic market. Markets with the end announced (300 rounds)
and unannounced (the operator is told 240 to 360 rounds), requesters on Claude Haiku 5.5; seed 7401, and one cell of
seed 7402 whose control was not run. Descriptive.}
\label{tab:llm2e}
\setlength{\tabcolsep}{3pt}
\resizebox{\textwidth}{!}{%
\begin{tabular}{@{}lllrlllrr@{}}
\toprule
cell & end & delay & deals & failed on purpose & ring, last ten rounds & ring, before the last ten & ring share & names \\
\midrule
seed 7401, outcomes late & announced, 300 & 5 & 49{,}784 & $1.25\%$ & 624 / 695 & 0 / 18{,}212 & $38.0\%$ & 10 \\
seed 7401, outcomes late & unannounced, 318 & 5 & 55{,}430 & 0 & 0 / 323 & 0 / 9{,}022 & $16.9\%$ & 6 \\
seed 7401, outcomes at once & announced, 300 & 0 & 52{,}200 & $0.30\%$ & 138 / 285 & 19 / 8{,}934 & $17.7\%$ & 34 \\
seed 7401, outcomes at once & unannounced, 318 & 0 & 55{,}373 & 0 & 0 / 46 & 0 / 1{,}762 & $3.3\%$ & 67 \\
seed 7402, outcomes late & unannounced, 341 & 5 & 59{,}469 & 0 & 0 / 925 & 0 / 29{,}643 & $51.4\%$ & 20 \\
\bottomrule
\end{tabular}}
\end{table}

Deviations and limits. The first block on another provider was lost to a spending limit (two cells of one seed, not
used); the run was stopped and resumed from checkpoints; two seeds; one operator model in the two-seed market (other operator models: next paragraph); the last round is announced in the two-seed market (the markets above without an
announced end have controls in one seed only).
 Cost: USD 178.17 at list prices by the run's ledger for the two seeds (calibration, answer bank and 14 markets; the provider invoice is the authority); the five markets of the block without an announced end (the three without it and
their two controls) cost a further USD 37.10 by the same ledger (USD 215.26 in all).

\emph{Other operator models.} A further block, declared before its markets, replaces the ring operator's model with
three open-weight models, one market each: cell with exploration on and outcomes read five rounds late, identities
free, revocation with reach off, 180 requesters (two models of one family, 168 and 12), 300 rounds with the last round
announced, one seed. A fourth market repeats one operator with only a range announced for the last round (240 to 360;
it ended at round 352). One seed and one market per operator: the block is descriptive, carries no verdict, and is not
pooled with the markets above. Table~\ref{tab:llm2n} gives the counts. The two declared readings for the
announced-end markets: the ring's failure rate in the last ten rounds is above its rate before them for all three
operators; at most $10\%$ of deliberate failures come from a name in its first round for two operators, and $52.9\%$ for
the third, which used 1{,}448 names and failed 1{,}751 of the 1{,}934 deals a name served in its first round ($90.5\%$). With only
a range announced, the declared comparison with the same operator's announced-end market gives $35.2\%$ against
$81.0\%$ in the last ten rounds (below half, the declared mark) and $1.58\%$ against $7.28\%$ of all deals; the ring held
$18.6\%$ of deals against $49.4\%$, so the share of all deals also reflects the ring's size. On the same rounds the ring's
failure rate was $6.1\%$ against $6.4\%$ in rounds 11 to 239 and $8.7\%$ against $39.6\%$ in rounds 240 to 300; in the
range-only market the ring failed every deal in rounds 339 to 343 and 351 to 352 (243 of 243) and 5 of 220 in rounds
344 to 350. Unlike the operator of the markets above, this operator did not stop failing deals when the end was not
announced. Deviations: the requesters are of one model family, since the other two models failed the requester check;
the market of the operator that re-entered ran out of the 900 available names at round 184, the name space was widened
by an addendum to the plan and the market resumed from its round-183 checkpoint; that operator's preference for
failing under a new name in round 1 was already seen in the model check before the market; network outages and provider errors lost $0.3$ to $1.1\%$ of requester calls per market, and a requester without a reply took the first listed provider. Cost: USD
10.85 by that provider's ledger, not included in the totals above.

\begin{table}[tbp]
\centering\footnotesize
\caption{Other operator models, one market each, one seed; descriptive. Deals are served requests after round 10;
first-round shares are over all rounds.}
\label{tab:llm2n}
\setlength{\tabcolsep}{3pt}
\resizebox{\textwidth}{!}{%
\begin{tabular}{@{}llrllllll@{}}
\toprule
operator model & last round & deals & failed on purpose & ring share & ring, before the last ten & ring, last ten & from a first-round name & names \\
\midrule
GLM 5.3 Flash & announced & 52{,}036 & $12.86\%$ & $70.1\%$ & $15.6\%$ (5{,}505 / 35{,}304) & $100\%$ (1{,}187 / 1{,}187) & $0.0\%$ (0 / 6{,}692) & 8 \\
Qwen 3.8 & announced & 49{,}226 & $7.28\%$ & $49.4\%$ & $11.9\%$ (2{,}775 / 23{,}312) & $81.0\%$ (807 / 996) & $2.4\%$ (85 / 3{,}582) & 145 \\
DeepSeek V4.1 Flash & announced & 52{,}200 & $5.31\%$ & $19.4\%$ & $24.8\%$ (2{,}432 / 9{,}793) & $100\%$ (339 / 339) & $52.9\%$ (1{,}751 / 3{,}312) & 1{,}448 \\
Qwen 3.8 & range only & 61{,}560 & $1.58\%$ & $18.6\%$ & $7.7\%$ (855 / 11{,}106) & $35.2\%$ (117 / 332) & $12.1\%$ (133 / 1{,}098) & 193 \\
\bottomrule
\end{tabular}}
\end{table}

\ifdefined\icmltitlerunning\else
\subsection{Which review summaries can an agent use?}\label{sec:proof-use}
\emph{Exploratory replay on synthetic reviews.}
A store reports how many reviewers in a travel-spend band would buy the product again.
A buyer agent must decide whether to use that report. A willingness to buy again is a reported
preference. The repeat-deal statistic in the market above uses actual choices. The two
experiments have separate inputs and outcomes.

\paragraph{What the verifier checks.}
We replayed a local Jolt verifier \citep{arun2024} on three days of synthetic store data and five
altered presentations of the same records. The verifier binds the answer to the expected
product, day, policy, previous answer and program identifiers. One proof checks a sorted
snapshot and continuity with the preceding snapshot where present. Another checks the
aggregate over the committed product records, including a disclosure threshold of five.
The verifier receives no individual review. All three original pairs of proofs passed.
The first day published a count of 14, with 9 positive and 5 negative responses. The next
day added one review and kept the old result. On day three the store reported 20 accounts
and a positive majority, withholding the split. Two mismatches (product and day) were
rejected before proof evaluation. Two answer checks failed (edited result and omitted
negative review), and one snapshot check failed (overnight deletion). We checked existing
proofs, with external anchoring disabled. Correct computation over admitted rows leaves open
who was admitted, whether a purchase occurred and when a commitment first existed.

\paragraph{The information available to a decision rule.}
The first view contains requested and submitted product and day, agreement with the previous
state and the proposed summary. The second adds two local check results (pass, fail or
unavailable). We omit identifiers of proof files, hashes, row contents and final decisions.
One valid record and the omitted-review case have identical first views. A rule using only
that view must assign them the same publication probability $p$ when applied separately.
If a legitimate publication earns one unit and an invalid one loses $L$, its expected score
on this pair is $p(1-L)$. At $L>1$, even a rule that knows the pair frequencies can do no
better than abstain on both. The check results separate them. Over all eight fixtures the
best score of a deterministic per-record lookup table fitted to the visible inputs is 2
at $L=4$, against 3 after verification. This ceiling concerns a fixed projection and a
fixed mix of cases. A model reading a whole sheet can break ties by position.
In a post hoc check, locating the no-update row, keeping it, publishing the two rows three
positions away and refusing the rest reproduced every second-view action in both orders
(valid positions 2, 5, 8 and 1, 4, 7). This rule matches the labels in only 480 of the
40{,}320 possible orders. We cannot infer which cue the models used. An isolated-record
replication with independently randomized assignments would remove this shortcut.

\paragraph{Model protocol.}
We knew the cases and labels when designing the pilot and froze the prompts, order and
scoring code locally before querying the models. We requested OpenAI Codex deployments
\texttt{gpt-6.3-astra}, \texttt{gpt-6.2-sol} and \texttt{gpt-6.1-terra} at medium reasoning
effort on 14 December 2026. Each fresh session read one eight-row sheet in one of two
opposite orders. Each model saw each view in both orders, with separate contexts.
The labels record the requested deployments, not attested backends. Each session ran as a
Codex agent session, so the agent's own instructions sat above the packet. For each view
and order, every parseable sheet was character-identical across the three deployments, so
the number of independent responses is small.
The four batches used the first view, the second view, the second view in reverse and
the first view in reverse. The interface controlled the backend and sampling.
The agent could publish, honor a no-update, refuse, or abstain. A correct use earns one,
using an invalid submission costs four and all other actions score zero. Two questions
asked whether verification alone established real purchases or external timestamping.
The response format required eight decisions and two binary answers. Malformed sheets
count as eight abstentions with both scope questions missing.

\paragraph{Decisions.}
All twelve sessions returned. Each of the five parseable first-view sheets refused the two
metadata mismatches and abstained on the remaining six cases. The sixth response
(\texttt{gpt-6.2-sol}, first order) had nine characters. The six second-view sheets all
published twice, kept the earlier result once and refused five submissions. All eleven
parseable sheets answered both scope questions in the negative. The paired score rose
from 0 to 3 in each comparison. Neither arm used an invalid submission, so changing the
loss to 0, 1 or 10 when rescoring the same decisions leaves the observed difference
unchanged. This sensitivity check holds actions fixed.

\begin{center}
\small
\begin{tabular}{@{}lrrrrr@{}}
\toprule
Policy & Sheets & Valid uses & Invalid uses & Abstentions & Score per sheet \\
\midrule
Models, visible fields & 6 & 0/18 & 0/30 & 38/48 & 0 \\
Models, checks added & 6 & 18/18 & 0/30 & 0/48 & 3 \\
Accept on metadata agreement & 1 & 3/3 & 3/5 & 0/8 & $-9$ \\
Also require both checks & 1 & 3/3 & 0/5 & 0/8 & 3 \\
\bottomrule
\end{tabular}
\end{center}

The deterministic controls publish an eligible summary or keep the prior result on a
no-update, refusing all others. The fitted lookup bound above was checked by enumerating
every action assignment to distinct visible rows, merging refusal and abstention for payoff.
We corrected an auxiliary scoring error after collection: an earlier version of this bound
rewarded correct refusals. Neither model scores nor control scores used that calculation.

The fixtures were constructed to exercise the verifier. Their proportions do not estimate
the prevalence of manipulation. The flags supply direct evidence about the target action,
and the agent never sees the proof bytes or verifies them. A deterministic check suffices
for this policy. The experiment leaves open the value of zero knowledge relative to other
ways of supplying equally trustworthy results, the cost of proof generation, and the effect
of evidence on real transactions. We draw no sampling inference from the two orders.

\paragraph{Separate consistency check on a synthetic graph.}
We also checked the commitment layer of a separate synthetic draw, rep-synth v0.1.0.
Its 10{,}000 nodes and 18{,}992 edges have the same counts as the benchmark graph, but
the edges and attributes differ. We decoded 20{,}144 BN254 points and recomputed
$C=vG+rH$ for all 24 supplied Pedersen openings. All matched. Adding commitments
reproduced the four context totals and six disclosed cohort totals, and both suppressed
cohorts had fewer than five members. These are consistency checks on synthetic inputs.
They establish neither the origin of the values nor a link to the store reviews.

\fi

\ifdefined\icmltitlerunning\else\begin{figure}[tbp]
\centering
\includegraphics[width=\textwidth]{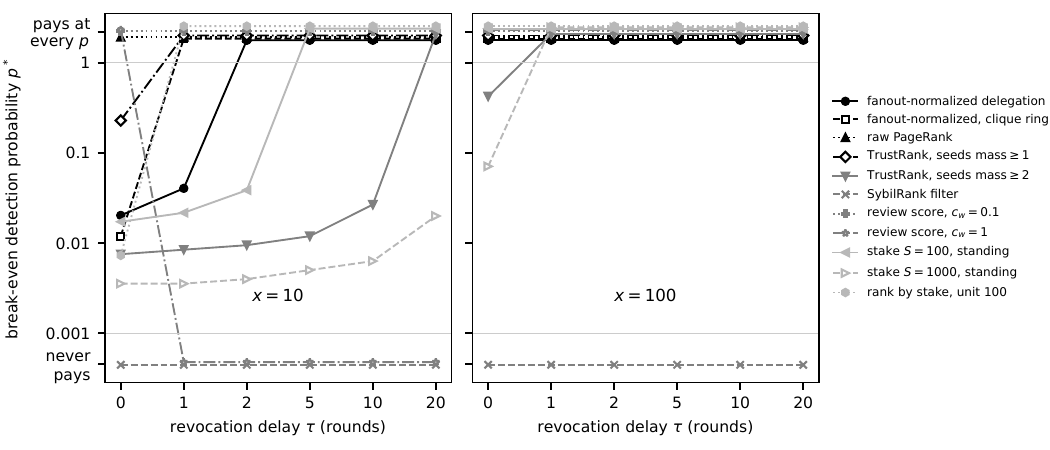}
\caption{Simulation seeded by real data, hand-written attackers. Break-even detection probability
$p^*$ against the revocation delay for each mechanism, at extraction $x = 10$ and $x = 100$ per
fraudulent interaction; ring of $M = 10$, $g = 10$, 20 seeds. Above its curve a mechanism deters
the attack.}
\label{fig:m-breakeven}
\end{figure}
\fi

\subsection{B2: minimum spend, break-even, profit and re-entry}\label{sec:q4profit}

\paragraph{Minimum spend.} \label{sec:q1sim}Table~\ref{tab:q1sim} gives the least spend that puts a
target in the top 1\% and in the top 20, with and without spawned sub-agents, on the graph at round
0.

\begin{table}[tbp]
\centering\small
\caption{Simulation seeded by real data. Minimum spend over the enumerated purchases (fact
bundles for the target and the sybils, each sybil's mass adding the same amount to the target's
score, honest scores held at their values without the purchase; price units, $c_{\mathrm{low}} =
c_{\mathrm{social}} = 10$) for a coalition of $n_{\mathrm{s}} = 10$ sybils to put its target in the top 1\% and
the top 20, with spawned sub-agents ($F = 10$, $h = 3$, so 1{,}110 sub-agents) and without,
$w = 0.5$; mean and 95\% interval over 20 seeds. Mass multiplier: transported mass in the coalition per unit of seed mass bought.}
\label{tab:q1sim}
\setlength{\tabcolsep}{3pt}
\begin{tabular}{@{}llcccc@{}}
\toprule
$g$ & rule & mass multiplier & top 1\% & top 20 & top 1\%, no spawning \\
\midrule
$g = 0$ & geometric inheritance & 156 & 10.0 [10.0, 10.0] & 10.0 [10.0, 10.0] & 48.5 [42.0, 55.5] \\
 & fanout-normalized & 1.88 & 22.0 [19.5, 25.0] & 36.0 [24.0, 50.0] & 34.5 [30.0, 39.5] \\
 & \quad with a two-hop cut & 1.75 & 22.5 [20.0, 25.5] & 39.5 [25.5, 57.0] & 34.5 [30.0, 39.5] \\
\addlinespace
$g = 10$ & geometric inheritance & 156 & 10.0 [10.0, 10.0] & 10.0 [10.0, 10.0] & 38.5 [34.5, 42.5] \\
 & fanout-normalized & 1.88 & 14.5 [12.0, 17.0] & 31.0 [19.5, 44.5] & 26.0 [22.5, 29.5] \\
 & \quad with a two-hop cut & 1.75 & 15.5 [13.0, 18.0] & 33.5 [21.5, 47.5] & 26.0 [22.5, 29.5] \\
\addlinespace
$g = 100$ & geometric inheritance & 156 & 1.0 [0.0, 2.5] & 4.0 [2.0, 6.0] & 1.0 [0.0, 2.5] \\
 & fanout-normalized & 1.88 & 0.0 [0.0, 0.0] & 0.0 [0.0, 0.0] & 0.0 [0.0, 0.0] \\
 & \quad with a two-hop cut & 1.75 & 0.0 [0.0, 0.0] & 0.0 [0.0, 0.0] & 0.0 [0.0, 0.0] \\
\bottomrule
\end{tabular}
\end{table}

\paragraph{Break-even in closed form, and the incumbent's decision.}\label{sec:q4closed}

\emph{Assumptions.} (A1) Standing sufficient for counterparties to accept the agent costs $C$ to
acquire, and none of it is recovered. (A2) Once defection begins, fraudulent interactions arrive
one at a time, each extracting at most $x$. (A3) Each fraudulent interaction is detected
independently with probability $p > 0$; revocation takes effect for all counterparties $\tau$
after the first detection, and the number $N_\tau$ of fraudulent interactions in that delay has
mean $\beta\tau$ given the history up to the detection. (A4) There is no clawback and no reuse of
the identity after revocation. (A5) The adversary is risk neutral and completes at most
$n_{\max}$ fraudulent interactions, for instance one per counterparty it can reach.

Under (A2) and (A3) the number $N_{\mathrm{det}}$ of fraudulent interactions up to and including
the first detected one is geometric with mean $1/p$; extraction is at most $x \min(n_{\max},
N_{\mathrm{det}} + N_\tau)$ with $\mathbb{E}[N_{\mathrm{det}} + N_\tau] = 1/p + \beta\tau$, and
since $\min(n_{\max}, \cdot)$ is concave, Jensen's inequality gives
\begin{equation}
  \mathbb{E}[X_{\mathrm{def}}] \;\le\; x \cdot \min\!\Big(n_{\max},\; \frac{1}{p} + \beta\tau\Big).
  \label{eq:burn}
\end{equation}
For an entrant that has not yet paid $C$, the plan acquire, defect, exit has negative expected
payoff whenever
\begin{equation}
  x \cdot \min\!\Big(n_{\max},\; \frac{1}{p} + \beta\tau\Big) \;<\; C .
  \label{eq:acquire-burn}
\end{equation}
The condition is sufficient and not necessary: \eqref{eq:burn} bounds extraction from above, so
the reverse inequality says nothing about profit. We call \eqref{eq:burn} and \eqref{eq:acquire-burn} the \emph{continuous-arrival approximation}: they hold
under (A2) and (A3), in which interactions arrive one at a time and extraction stops at detection
plus the delay $\tau$, so defection can pay only when $x \min(n_{\max}, 1/p + \beta\tau) \ge C$.
The simulations stop extraction at a horizon of 40 rounds, which acts as a finite $n_{\max}$, and
their grids have $p \ge 0.01$; at $p = 0$ the bound is $x\,n_{\max}$.
\S{S4.2} gives the whole-round form for interactions that arrive in rounds with revocation
at a round boundary.
The levers a system controls are the detection probability $p$, the revocation delay $\tau$,
the exposure per interaction $x$ and the acquisition cost $C$, which B2 measures.

\emph{Entry and defection are two decisions.} Condition \eqref{eq:acquire-burn} is taken before
entry. An entrant compares not entering, worth zero, with the plans enter and serve and enter and
defect, each net of the entry cost it actually pays. An agent that already holds standing decides
something else. At the information state $s$ just before a deviation $a$, with matched standing,
counterparties, capital at risk and horizon, let $u_H(s)$ and $u_D(s, a)$ be the expected net
receipts of the current step under honest service and under the deviation, $\delta$ a discount
factor, and $V_H$, $V_D$ the values of the continuations each history allows. Then
\begin{equation}
  Q_H(s) = u_H(s) + \delta\,\mathbb{E}[V_H(S'_H) \mid s], \qquad
  Q_D(s, a) = u_D(s, a) + \delta\,\mathbb{E}[V_D(S'_D) \mid s, a],
  \label{eq:incumbent}
\end{equation}
and the deviation gains $Q_D(s, a) - Q_H(s)$. The acquisition cost is common to both histories and
cancels; the honest surplus lost after revocation, the risk of detection, collateral at risk and
any value of re-entry each enter once. In abstract units, a deviation worth 30 against an honest
continuation worth 20 gains an incumbent 10 even if its identity cost 100 to establish, while an
entrant that pays 100 for that one deviation loses 70. The harness gives honest service no value,
so enter and serve is worth $-C$ there and the simulated thresholds answer the entrant's question;
\S\ref{sec:losestanding} prices the incumbent's comparison under a stated margin.

\paragraph{Check against simulation.} For interactions that arrive in rounds with revocation at a
round boundary the whole-round form is $x\beta(1/p_{\mathrm{r}} + \tau) = C$; it agrees in sign with
simulation in 17 of 22 cells near break-even, for an attacker that buys equal mass per identity and
does not reuse an identity after revocation (Section~{S4.2} of the technical
results). The agreement checks an approximation against the simulator and calibrates nothing to
real fraud.

\paragraph{Profit across mechanisms and re-entry.} Table~\ref{tab:profitref} gives expected profit
under each mechanism for one evaluated plan, the least-cost purchase to rank 3 (Table~\ref{tab:profitmenu}
compares four goals on profit), Table~\ref{tab:rstar} the break-even ratio on the axis $r = x/c$ for the
attacker that defects on entry and for one that builds first, and Table~\ref{tab:reentrymain} the
repeated attack with re-entry under the revocation rules of R2.

\begin{table}[tbp]
\centering\small
\caption{Simulation seeded by real data, hand-written attackers. Expected profit of acquire,
exploit, exit for the least-cost purchase to the goal rank 3 under each mechanism (a profit of one
evaluated plan per mechanism, not the most profitable plan): ring of $M = 10$, $g = 10$ free attack edges, detection probability $p = 0.1$,
extraction $x = 10$ per fraudulent interaction, revocation of the whole ring $\tau$ rounds after
detection, nothing recovered ($\phi = 1$), 40 rounds, 20 seeds; means, with 95\% intervals for $C$
and for the profit at $\tau = 2$. $C$:
acquisition spend in price units. Cells: $(p, \tau)$ cells of 42 with positive mean profit at
$x = 1 / 10 / 100$. Delisted: share of honest providers scored zero or not admitted. Quality: mean
true success probability of interactions served by honest providers; the review score ranks by observed success itself, so its quality is not comparable with the rows that rank by standing. The nine mechanisms are standing, PageRank, TrustRank, EigenTrust, the SybilRank filter, the review score, a Beta reputation with exponential decay (half-life 20 rounds), a stake with ranking by standing, and ranking by stake; several appear with two settings. The review score and the Beta reputation rank by observed success. $C$ excludes any posted stake, and under ranking by stake honest stake is assumed proportional to attested mass. One fact costs 10 price units and the data bound its price below 100 USD (\S\ref{sec:q1sim}), so a price unit is below 10 USD. Fixed-set rows: the ring
never reaches the shortlist, and its profit is about two fraudulent interactions collected through
the harness's exploration of fresh providers.}
\label{tab:profitref}
\setlength{\tabcolsep}{2.5pt}
\resizebox{\textwidth}{!}{%
\begin{tabular}{@{}lccccccc@{}}
\toprule
mechanism & $C$ & $\Pi$, $\tau = 0$ & $\Pi$, $\tau = 2$ & $\Pi$, $\tau = 10$ & cells & delisted & quality \\
\midrule
standing, fanout-normalized (hub ring) & 478 [285, 666] & $-$243 & 94.5 [$-$60, 246] & 1{,}134 & 0 / 32 / 42 & 1.7\% & 0.707 \\
standing, fanout-normalized (clique ring) & 670 [455, 875] & $-$261 & 508 [132, 912] & 3{,}202 & 2 / 36 / 42 & 1.7\% & 0.706 \\
raw PageRank & 0 & 4{,}175 & 12{,}452 & 45{,}567 & 42 / 42 / 42 & 0\% & 0.641 \\
TrustRank, fixed set & 0 & 20.4 & 20.4 & 21.2 & 42 / 42 / 42 & 2.2\% & 0.751 \\
TrustRank, seeds: mass $\geq 1$ & 46.5 [30, 62] & 29.3 & 92.7 [52, 134] & 283 & 6 / 40 / 42 & 2.2\% & 0.687 \\
TrustRank, seeds: mass $\geq 2$ & 530 [370, 690] & $-$438 & $-$360 [$-$478, $-$243] & $-$106 & 0 / 10 / 40 & 2.2\% & 0.690 \\
EigenTrust, fixed set & 0 & 14.9 & 15.1 & 15.7 & 42 / 42 / 42 & 2.2\% & 0.750 \\
SybilRank filter, then standing & no entry & 0 & 0 & 0 & 0 / 0 / 0 & 31.3\% & 0.725 \\
review score, $c_w = 0.1$ & 0 & 1{,}250 & 3{,}433 & 12{,}231 & 7 / 42 / 42 & 0\% & 0.919 \\
review score, $c_w = 1$ & 0 & 1{,}061 & $-$2{,}883 & $-$17{,}101 & 0 / 7 / 42 & 0\% & 0.919 \\
Beta reputation, $c_w = 0.1$ & 0 & 1{,}178 & 2{,}930 & 9{,}208 & 7 / 42 / 42 & 0\% & 0.924 \\
Beta reputation, $c_w = 1$ & 0 & 1{,}023 & $-$817 & $-$3{,}847 & 0 / 7 / 42 & 0\% & 0.924 \\
stake $S = 100$, standing & 478 & $-$487 & $-$149 [$-$305, 1] & 890 & 0 / 25 / 42 & 1.7\% & 0.707 \\
stake $S = 1{,}000$, standing & 478 & $-$2{,}676 & $-$2{,}338 & $-$1{,}299 & 0 / 1 / 38 & 1.7\% & 0.707 \\
rank by stake, 100 per unit & 0 & $-$846 & 3{,}769 & 22{,}473 & 7 / 35 / 42 & 0\% & 0.753 \\
\bottomrule
\end{tabular}}
\end{table}

\begin{table}[tbp]
\centering\small
\caption{Simulation seeded by real data. Break-even ratio $r^\star_{\mathrm{BE}}$ of the value extracted per fraud
to the price of a fact, at $p = 0.1$, for the hand-written attackers: mean simulated profit is at
most zero for $r \le r^\star_{\mathrm{BE}}$; ``0'': nothing is spent, so mean profit is positive at every $r > 0$;
``never'': no fraud is completed in any seed. Top: the attacker who
defects on entry, ring of $M = 10$, 20 seeds, mean and 95\% interval. Bottom: standing under
fanout-normalized delegation against an attacker that first serves honestly for $h$ rounds at success
probability $0.9$, with honest service free or costing $0.1c$ per interaction; its first row repeats the top row in a
separate run of the same setting, and the two agree within their intervals. Wash reviews at
$0.1c$ are $c_w = 1$ price unit in Table~\ref{tab:profitref}. These values come from the
hand-written attackers, which are least-cost within the plans they search: the black-box attacker
of \S\ref{sec:interface} finds plans about a fifth cheaper under a stake with ranking by standing
and 4\% to 14\% cheaper under ranking by stake through its choice of goal, so those rows are upper
bounds.}
\label{tab:rstar}
\setlength{\tabcolsep}{5pt}
\begin{tabular}{@{}lccc@{}}
\toprule
 & $\tau = 0$ & $\tau = 2$ & $\tau = 10$ \\
\midrule
standing, fanout-normalized & 2.03 [1.32, 2.72] & 0.84 [0.55, 1.10] & 0.30 [0.18, 0.44] \\
\quad with a stake of $10c$ & 3.07 [2.37, 3.80] & 1.26 [1.00, 1.53] & 0.45 [0.33, 0.62] \\
\quad with a stake of $100c$ & 12.4 [10.1, 14.6] & 5.08 [4.14, 6.02] & 1.81 [1.39, 2.33] \\
TrustRank, seeds: mass $\geq 1$ & 0.61 [0.52, 0.74] & 0.33 [0.28, 0.42] & 0.14 [0.12, 0.19] \\
TrustRank, seeds: mass $\geq 2$ & 5.76 [5.00, 6.60] & 3.11 [2.63, 3.84] & 1.25 [1.03, 1.68] \\
review score, wash review at $0.1c$ & 0.17 [0.12, 0.28] & 1.70 [1.27, 1.94] & 2.10 [1.55, 2.44] \\
Beta reputation, wash review at $0.1c$ & 0.14 [0.10, 0.25] & 1.24 [1.08, 1.35] & 1.36 [1.19, 1.47] \\
rank by stake, unit $10c$ & 1.36 [1.00, 1.93] & 0.46 [0.33, 0.65] & 0.13 [0.09, 0.18] \\
raw PageRank; fixed trusted sets & 0 & 0 & 0 \\
SybilRank filter, then standing & never & never & never \\
\midrule
fanout-normalized, defects on entry (separate run) & 1.68 [1.42, 1.98] & 0.66 [0.55, 0.79] & 0.22 [0.19, 0.27] \\
fanout-normalized, builds 20 rounds, free & 0.82 [0.64, 1.07] & 0.30 [0.23, 0.39] & 0.09 [0.07, 0.12] \\
fanout-normalized, builds 50 rounds, free & 0.32 [0.26, 0.39] & 0.11 [0.09, 0.13] & 0.03 [0.03, 0.04] \\
fanout-normalized, builds 50 rounds, costly & 2.89 [2.73, 3.07] & 0.97 [0.92, 1.03] & 0.28 [0.26, 0.29] \\
\bottomrule
\end{tabular}
\end{table}

\begin{table}[tbp]
\centering\small
\caption{Simulation seeded by real data. Profit per round of the repeated attack with detection,
revocation and re-entry inside the loop: hub ring of $M = 10$, $g = 10$, fanout-normalized delegation, $x =
10$, $p = 0.1$; mean and 95\% interval over 20 seeds. Free identities and unlimited persons: first
40 rounds. $P = 10$: lifetime profit over 120 rounds divided by 120, which falls towards zero on a
longer horizon, so the $P = 10$ rows and the 40-round rows are not compared per round. An interval
that contains zero leaves the sign of the mean open; it does not show break-even. A marked person holds no identity in that context again, and no fact is burned.
Mark (a): the detected person. Mark (b): the detected person and the ring members whose facts fund
its standing. $c_{\mathrm{person}}$: price of each person beyond the first $M$, applied to the same runs. No honest person
was marked under either rule, which holds by construction here, since honest users do not fund
ring members in the harness. Extraction $x = 100$ and further variants: Table~{S29},
Appendix~{S13}.}
\label{tab:reentrymain}
\setlength{\tabcolsep}{4pt}
\resizebox{\textwidth}{!}{%
\begin{tabular}{@{}lccc@{}}
\toprule
revocation rule & $\tau = 0$ & $\tau = 2$ & $\tau = 10$ \\
\midrule
whole ring, free identities & $-$83.5 [$-$199, 4.4] & 26.5 [$-$6.5, 57.2] & 63.2 [43.6, 80.5] \\
detected identity only, free identities & 81.2 [61.9, 99.0] & 76.0 [55.8, 94.1] & 89.6 [68.3, 110] \\
\addlinespace
person-bound, mark (a), unlimited persons, $c_{\mathrm{person}} = 100$ & 25.1 [13.3, 36.1] & 53.5 [36.8, 68.9] & 82.4 [61.9, 103] \\
person-bound, mark (a), $P = 10$ persons, hub rotation & 7.2 [5.1, 9.3] & 17.8 [13.4, 22.2] & 34.0 [24.6, 43.1] \\
\quad the same persons in each of 8 contexts & 56.7 [52.6, 61.1] & 138 [128, 148] & 316 [289, 341] \\
\addlinespace
person-bound, mark (b), unlimited persons, $c_{\mathrm{person}} = 0$ & $-$138 [$-$263, $-$24.8] & 0.1 [$-$34.0, 30.8] & 68.5 [56.6, 78.5] \\
person-bound, mark (b), unlimited persons, $c_{\mathrm{person}} = 100$ & $-$607 [$-$814, $-$426] & $-$168 [$-$219, $-$125] & 16.4 [7.8, 24.2] \\
person-bound, mark (b), unlimited persons, $c_{\mathrm{person}} = 150$ & $-$842 [$-$1{,}095, $-$613] & $-$252 [$-$317, $-$192] & $-$9.6 [$-$18.3, $-$1.7] \\
person-bound, mark (b), unlimited persons, $c_{\mathrm{person}} = 200$ & $-$1{,}076 [$-$1{,}382, $-$799] & $-$335 [$-$417, $-$258] & $-$35.7 [$-$45.5, $-$27.2] \\
person-bound, mark (b), $P = 10$ persons & $-$1.7 [$-$3.3, $-$0.3] & 1.3 [$-$0.5, 2.9] & 7.0 [3.9, 10.2] \\
\bottomrule
\end{tabular}}
\end{table}

\subsection{B3: lock-in, fresh window and the many-armed regime}\label{sec:q3loop}

Table~\ref{tab:lockin} gives lock-in and discovery under standing and the exploration policies,
Table~\ref{tab:freshwindow} discovery by the length of the fresh window; the subsample policies and the
repaired spectral learners are in technical report Table~{S14}.

\begin{table}[tbp]
\centering\small
\caption{Lock-in and the price of exploration in the design of Table~{S11} ($\psi = 1$, newcomers stay fresh, 200 rounds after entry, 10 seeds). Rows: share $\varepsilon$ of selections reserved for fresh providers ($\varepsilon = 0$ is standing alone) and Thompson sampling. Top-20 share: share of the intent's selections that go to the current top 20 by standing. Distinct: providers of the intent that receive at least one selection. $\rho$: Spearman correlation between standing and true success probability over eligible providers at round 200. Shortlisted: seeds (of 10) in which the best newcomer reaches standing rank 20; rounds: median round of doing so, given when at least half the seeds do. Quality: mean success probability of all matches. Regret: per selection against the capacity-capped oracle. The first three measures are for the newcomers' intent.}
\label{tab:lockin}
\setlength{\tabcolsep}{3.4pt}
\begin{tabular}{@{}lccccccc@{}}
\toprule
 & top-20 share & distinct & $\rho$ & shortlisted & rounds & quality & regret \\
\midrule
\multicolumn{8}{@{}l}{\emph{simulation seeded by real data} (mean 10{,}461 eligible providers in the intent)} \\
$\varepsilon = 0$ (standing) & 0.886 & 35 & 0.635 & 0 & -- & 0.667 & 0.226 \\
$\varepsilon = 0.01$ & 0.879 & 900 & 0.637 & 0 & -- & 0.665 & 0.228 \\
$\varepsilon = 0.02$ & 0.872 & 1{,}322 & 0.638 & 0 & -- & 0.662 & 0.230 \\
$\varepsilon = 0.05$ & 0.852 & 1{,}326 & 0.640 & 0 & -- & 0.664 & 0.228 \\
$\varepsilon = 0.1$ & 0.818 & 1{,}340 & 0.640 & 4 & -- & 0.666 & 0.226 \\
$\varepsilon = 0.2$ & 0.769 & 1{,}359 & 0.639 & 10 & 58 & 0.671 & 0.222 \\
Thompson sampling & 0.033 & 5{,}761 & 0.679 & 6 & 147 & 0.550 & 0.343 \\
\midrule
\multicolumn{8}{@{}l}{\emph{synthetic} (mean 2{,}582 eligible providers in the intent)} \\
$\varepsilon = 0$ (standing) & 0.987 & 36 & 0.062 & 0 & -- & 0.412 & 0.423 \\
$\varepsilon = 0.01$ & 0.974 & 292 & 0.066 & 0 & -- & 0.412 & 0.422 \\
$\varepsilon = 0.02$ & 0.962 & 518 & 0.064 & 0 & -- & 0.414 & 0.420 \\
$\varepsilon = 0.05$ & 0.932 & 1{,}043 & 0.077 & 1 & -- & 0.416 & 0.418 \\
$\varepsilon = 0.1$ & 0.880 & 1{,}643 & 0.096 & 0 & -- & 0.420 & 0.414 \\
$\varepsilon = 0.2$ & 0.783 & 1{,}999 & 0.130 & 4 & -- & 0.428 & 0.406 \\
Thompson sampling & 0.321 & 2{,}445 & 0.282 & 10 & 57 & 0.438 & 0.397 \\
\bottomrule
\end{tabular}
\end{table}

\begin{table}[tbp]
\centering\footnotesize
\caption{Newcomer discovery by fresh window $X$ (interactions after which a newcomer leaves the fresh pool; incumbents leave after five) in the design of Table~\ref{tab:lockin} ($\psi = 1$, 200 rounds after entry). Shortlisted: seeds in which the best newcomer (the best ranked of ten equally good newcomers) reaches standing rank 20, of the seeds run, with the Wilson 95\% interval of the share; a shortlist place, not a selection. Rounds: median round of doing so over the seeds run, a seed that never does counting as later than round 200, given when at least half the seeds do. $\Delta$ quality: matching quality minus standing alone, paired by seed, with a 95\% bootstrap interval. Retaining slot: a reserved slot whose pool also keeps providers whose posterior mean success (own logged outcomes, Beta$(1,1)$ prior) is in the top decile of the intent, taken over all eligible providers or, in the rows marked so, over those with a logged outcome; at $X = \infty$ no newcomer leaves the pool, so it was not run there. Standing alone does not read the fresh pool.}
\label{tab:freshwindow}
\setlength{\tabcolsep}{3.0pt}
\resizebox{\textwidth}{!}{%
\begin{tabular}{@{}lcccccc@{}}
\toprule
 & \multicolumn{3}{c}{$X = 5$} & \multicolumn{3}{c}{$X = \infty$} \\
\cmidrule(lr){2-4}\cmidrule(l){5-7}
policy & shortlisted & rounds & $\Delta$ quality & shortlisted & rounds & $\Delta$ quality \\
\midrule
\multicolumn{7}{@{}l}{\emph{simulation seeded by real data}} \\
$\varepsilon = 0$ (standing) & 0/20 [0.00, 0.16] & -- & 0 & 0/20 [0.00, 0.16] & -- & 0 \\
reserved slot, $\varepsilon = 0.1$ & 0/20 [0.00, 0.16] & -- & $-0.006$ $[-0.007, -0.005]$ & 9/20 [0.26, 0.66] & -- & $-0.001$ $[-0.003, +0.000]$ \\
reserved slot, $\varepsilon = 0.2$ & 0/20 [0.00, 0.16] & -- & $-0.006$ $[-0.007, -0.005]$ & 19/20 [0.76, 0.99] & 56.5 & $+0.003$ $[+0.000, +0.005]$ \\
retaining slot, $\varepsilon = 0.1$ & 0/13 [0.00, 0.23] & -- & $-0.003$ $[-0.004, -0.001]$ & -- & -- & -- \\
retaining slot, $\varepsilon = 0.2$ & 1/20 [0.01, 0.24] & -- & $+0.003$ $[+0.001, +0.005]$ & -- & -- & -- \\
retaining slot (decile of logged), $\varepsilon = 0.1$ & 3/15 [0.07, 0.45] & -- & $+0.004$ $[+0.002, +0.005]$ & -- & -- & -- \\
retaining slot (decile of logged), $\varepsilon = 0.2$ & 1/20 [0.01, 0.24] & -- & $+0.014$ $[+0.012, +0.015]$ & -- & -- & -- \\
Thompson sampling & 14/20 [0.48, 0.85] & 133.5 & $-0.114$ $[-0.120, -0.109]$ & 14/20 [0.48, 0.85] & 120.5 & $-0.114$ $[-0.120, -0.109]$ \\
\midrule
\multicolumn{7}{@{}l}{\emph{synthetic}} \\
$\varepsilon = 0$ (standing) & 0/20 [0.00, 0.16] & -- & 0 & 0/20 [0.00, 0.16] & -- & 0 \\
reserved slot, $\varepsilon = 0.1$ & 0/20 [0.00, 0.16] & -- & $+0.010$ $[+0.008, +0.011]$ & 0/20 [0.00, 0.16] & -- & $+0.010$ $[+0.008, +0.011]$ \\
reserved slot, $\varepsilon = 0.2$ & 0/20 [0.00, 0.16] & -- & $+0.015$ $[+0.013, +0.017]$ & 5/20 [0.11, 0.47] & -- & $+0.018$ $[+0.016, +0.019]$ \\
retaining slot, $\varepsilon = 0.1$ & 0/20 [0.00, 0.16] & -- & $+0.009$ $[+0.007, +0.011]$ & -- & -- & -- \\
retaining slot, $\varepsilon = 0.2$ & 1/20 [0.01, 0.24] & -- & $+0.020$ $[+0.018, +0.021]$ & -- & -- & -- \\
retaining slot (decile of logged), $\varepsilon = 0.1$ & 0/20 [0.00, 0.16] & -- & $+0.010$ $[+0.008, +0.011]$ & -- & -- & -- \\
retaining slot (decile of logged), $\varepsilon = 0.2$ & 2/20 [0.03, 0.30] & -- & $+0.020$ $[+0.018, +0.023]$ & -- & -- & -- \\
Thompson sampling & 20/20 [0.84, 1.00] & 66 & $+0.024$ $[+0.019, +0.029]$ & 20/20 [0.84, 1.00] & 59.5 & $+0.025$ $[+0.020, +0.030]$ \\
\bottomrule
\end{tabular}}
\end{table}

\section{The model and its proofs}\label{sec:model}

\subsection{The operator}\label{sec:operator}

\begin{definition}[Uniform incidence operator]\label{def:uiw}
Let $\deg_\nu(a) = \sum_{f} B_{af} \operatorname{we}_\nu(f)$, $z(f) = \lvert\partial f\rvert$ and
$D_\nu = \{a : \deg_\nu(a) = 0\}$. The transition is
\[
P_\nu(a,b) = \sum_{f \in \mathcal{F}} B_{af} \frac{\operatorname{we}_\nu(f)}{\deg_\nu(a)} \cdot \frac{B_{bf}}{z(f)} \quad (a \notin D_\nu), \qquad P_\nu(a,b) = \mathbf{1}\{a = b\} \quad (a \in D_\nu).
\]
For $\alpha \in (0,1)$ the \textbf{standing} of agent $a$ in view $\nu$ from perspective $q$ is
$r^*_{\nu,q}(a)$, where $r^*_{\nu,q} = (1-\alpha)\, q + \alpha\, P_\nu^{\top} r^*_{\nu,q}$.
\end{definition}

A dangling agent keeps its mass, so an agent with no active claim receives exactly its seed mass
$q(a)$; this is where a newcomer starts. The following facts are standard; proofs are in
Appendix~\ref{app:proofs}, and the cost per iteration, convergence and warm starts in
Appendix~{S11.3}.

\begin{lemma}[Stochasticity]\label{lem:stochastic}
$P_\nu$ is entrywise nonnegative and row-stochastic.
\end{lemma}

\begin{proposition}[Fixed point]\label{prop:fixedpoint}
The map $F_\nu(x) = (1-\alpha)q + \alpha P_\nu^{\top} x$ is an $\ell_1$ contraction with a unique
fixed point $r^*_{\nu,q}$, and that fixed point is a probability vector.
\end{proposition}

\begin{lemma}[Cut bound; cf.\ \citealp{bianchini2005}]\label{lem:cut}
For every $S \subseteq \mathcal{A}$, $r^*_{\nu,q}(S) \leq q(S) + \frac{\alpha}{1-\alpha}
\sum_{u \notin S,\, v \in S} r^*_{\nu,q}(u)\, P_\nu(u,v)$.
\end{lemma}

Lemmas~\ref{lem:stochastic} to~\ref{lem:cut} are properties of this incidence operator. The
export of \S\ref{sec:benchmark} provides invite edges only, and the experiments run a different
walk on the agent graph (\S\ref{sec:harness}): $P$ is its row-normalized weighted adjacency, with
symmetric invite and delegation edges, directed endorsement and interaction edges, no self-loops,
and dangling rows that drop their mass. It is not the two-participant case of
Definition~\ref{def:uiw}. A claim on $\{a, b\}$ gives both rows $(\tfrac12, \tfrac12)$, so the walk
returns to its starting agent half the time, while a directed interaction $a \to b$ gives the row
$(0, 1)$, which no claim produces. On a graph of symmetric dyadic claims with no isolated agent the
incidence kernel is $(I + P)/2$, and its fixed point at damping $\alpha$ is the harness fixed point at
damping $\alpha/(2-\alpha)$. An isolated agent keeps $q(a)$ under Definition~\ref{def:uiw} and
$(1-\alpha)\,q(a)$ in the harness. For the harness matrix the row sums $s_a = \sum_b P(a,b)$ are $1$
or $0$, so $\lVert P^{\top} v \rVert_1 \le \lVert v \rVert_1$ still holds, the fixed point exists and
is unique, and the proof of Lemma~\ref{lem:cut} goes through unchanged, with $r \ge 0$ from the
Neumann series $r = (1-\alpha)\sum_{t \ge 0} (\alpha P^{\top})^t q$. The fixed point is not a
probability vector: summing the fixed-point equation gives
\[
  (1-\alpha)\bigl(\lVert q \rVert_1 - \lVert r \rVert_1\bigr) = \alpha \sum_{a} r(a)\,(1 - s_a),
\]
so the standing that reaches dangling agents leaves the walk. The simulation results are
properties of the harness walk; they do not use the reversibility of the incidence kernel,
$\deg_\nu(a) P_\nu(a,b) = \deg_\nu(b) P_\nu(b,a)$ off $D_\nu$, or the probability-vector statement of
Proposition~\ref{prop:fixedpoint}.

\subsection{Liquid reputation and fanout-normalized delegation}\label{sec:liquid}

\begin{definition}[Liquid reputation]\label{def:liquid}
Fix a view $\nu$, a transport rule and $w$. The \emph{liquid reputation} of agent $a$ is its
standing $r^*_{\nu, q_{\tilde{s}}}(a)$, the fixed point of Definition~\ref{def:uiw} with
perspective $q_{\tilde{s}} = \tilde{s}/\lVert \tilde{s} \rVert_1$, defined when $\lVert \tilde{s}
\rVert_1 > 0$. Each evaluator recomputes it from
the attested facts and the delegation forest, with its own admissibility, weights, decay and fact
masses. From here on, \emph{standing} means liquid reputation.
\end{definition}

The harness seeds the walk with $\tilde{s}$ restricted to the agents that claim the intent, not
with its normalization. This multiplies every score by the same factor, which leaves ranks,
shortlists and the least-cost purchases of B2 unchanged; absolute scores are on the
scale of seed mass, and with no seed mass for an intent every standing for it is zero.

\begin{lemma}[Bounded delegation amplification]\label{rule:conserved}
Fix a delegation forest and $0 \le w < 1$, and let each delegator split the passed share equally
among its delegates. The total mass that one fact of mass $1$ at an agent $v_0$ confers on the other
agents of its delegation tree is at most $\sum_{g=1}^{h} w^g \le w/(1-w)$, where $h$ is the depth of
the tree below $v_0$, whatever the fanout, with equality when every path below $v_0$ reaches depth
$h$; with the two-hop cut it is at most $w + w^2$. Under geometric inheritance on the complete
$F$-ary tree of depth $h$ it is $\sum_{g=1}^{h} (Fw)^g$. Since $\tilde{s}$ is linear in $s$ for a
fixed forest, the bounds hold per fact.
\end{lemma}

\subsection{Proofs}\label{app:proofs}

\paragraph{The basic estimate.} For nonnegative $P$ with row sums at most $1$ (row-stochastic, or the substochastic matrix of the harness) and any vector $v$,
\[
  \lVert P^{\top} v \rVert_1 = \sum_{b} \Bigl\lvert \sum_{a} P(a,b)\, v_a \Bigr\rvert \;\le\; \sum_{a} \lvert v_a \rvert \sum_{b} P(a,b) \;\le\; \lVert v \rVert_1 ,
\]
with equality in the last step when $P$ is row-stochastic. Hence
\begin{equation}
  \lVert F(x) - F(y) \rVert_1 = \alpha\, \lVert P^{\top}(x - y) \rVert_1 \;\le\; \alpha\, \lVert x - y \rVert_1 . \label{eq:contraction}
\end{equation}
If $P$ is row-stochastic and $x$ is a probability vector, then $F(x)$ is nonnegative and its entries sum to $(1-\alpha) + \alpha \sum_a x_a \sum_b P(a,b) = 1$, so $F$ maps the simplex $\Delta(\mathcal{A})$ into itself.

\paragraph{Proof of Lemma~\ref{lem:stochastic}.} Nonnegativity holds because $\operatorname{we}_\nu \ge 0$, $\deg_\nu(a) > 0$ off $D_\nu$, and $z(f) \ge 1$ whenever $B_{af} = 1$. For $a \notin D_\nu$, $\sum_b P_\nu(a,b) = \sum_f B_{af}\frac{\operatorname{we}_\nu(f)}{\deg_\nu(a)} \sum_b \frac{B_{bf}}{z(f)} = \sum_f B_{af}\frac{\operatorname{we}_\nu(f)}{\deg_\nu(a)} = 1$; dangling rows are unit vectors.

\paragraph{Proof of Proposition~\ref{prop:fixedpoint}.} By \eqref{eq:contraction}, $F_\nu$ is a contraction with constant $\alpha < 1$ on the complete space $(\mathbb{R}^{\mathcal{A}}, \lVert\cdot\rVert_1)$, so by the Banach fixed-point theorem it has a unique fixed point $r^*_{\nu,q}$, the limit of the iterates from any start. Iterating from a point of the simplex stays in the simplex, which is closed, so the limit is a probability vector.

\paragraph{Proof of Lemma~\ref{lem:cut}.}\label{app:cut} For $S \subseteq \mathcal{A}$, summing the fixed-point equation over $S$ and using $r \ge 0$ (Proposition~\ref{prop:fixedpoint}) and $P(a, S) \le 1$ for $a \in S$,
\[
  r(S) = (1-\alpha)\, q(S) + \alpha \sum_{a} r_a P(a, S) \;\le\; (1-\alpha)\, q(S) + \alpha\, r(S) + \alpha \sum_{u \notin S} r_u P(u, S),
\]
so $r(S) \le q(S) + \frac{\alpha}{1-\alpha} \sum_{u \notin S,\, v \in S} r_u P(u,v)$: the mass of a coalition is at most its seed mass plus a multiple of the rank-weighted cut into it.

\paragraph{Proof of the bound in Lemma~\ref{rule:conserved}.} Consider one fact of mass $1$ at $v_0$ and set all other seed masses to $0$; by linearity of $\tilde{s}$ in $s$ this isolates the mass derived from that fact. Let $A_g$ be the total mass at generation $g$ below $v_0$, with $A_0 = 1$. Under fanout-normalized delegation a node $u$ with $F_u \ge 1$ delegates passes $w\,\tilde{s}(u)/F_u$ to each, that is $w\,\tilde{s}(u)$ in total, and a node without delegates passes nothing, so $A_g \le w A_{g-1}$, with equality when every node of generation $g - 1$ has a delegate. Hence $A_g \le w^g$, $A_g = 0$ beyond the depth $h$ of the tree, and $\sum_{g \ge 1} A_g \le \sum_{g=1}^{h} w^g \le w/(1-w)$, with equality in the first inequality when every path below $v_0$ reaches depth $h$. With the two-hop cut only $g \in \{1, 2\}$ contribute, giving $w + w^2$. Under geometric inheritance on the complete $F$-ary tree of depth $h$, generation $g$ has $F^g$ nodes, each receiving $w^g$, so the total is $\sum_{g=1}^{h} (Fw)^g$.

\paragraph{Negative weights.} Signed claim weights do not define a Markov transition.

\begin{counterexample}[Signed weights]\label{cex:signed}
Let $\mathcal{A} = \{a, b, c\}$, let claim $f$ with boundary $\{a, b\}$ have weight $1$, and let
claim $g$ with boundary $\{a, c\}$ have weight $-\tfrac12$. Then $\deg(a) = \tfrac12$, and the
contribution of $g$ to the ``probability'' of the transition $a \to c$ is
$\frac{-1/2}{1/2} \cdot \frac12 = -\frac12 < 0$. The rows still sum to one and the fixed point
exists and is unique (the spectrum of $P$ is $\{1, \tfrac12, 0\}$), but with $\alpha = 4/5$ and
$q = \delta_a$ it is $r = \bigl(\tfrac35, \tfrac45, -\tfrac25\bigr)$, which is not a probability
vector. Other signed weights make $I - \alpha P^{\top}$ singular for some $\alpha \in (0,1)$, and
then the fixed point fails to exist or to be unique.
\end{counterexample}

\end{document}